\documentclass[a4paper,fleqn]{cas-sc}

\usepackage{amsmath}
\usepackage{amsfonts}
\usepackage{amsthm}
\usepackage{booktabs}
\usepackage{graphicx}
\usepackage{subcaption}
\usepackage{float}
\usepackage{array}
\usepackage{longtable}
\usepackage{enumerate}
\usepackage{xcolor}
\usepackage[authoryear]{natbib}
\usepackage{lastpage}
\makeatletter
\AtBeginDocument{}
\makeatother
\ExplSyntaxOn
\bool_gset_true:N \g_stm_nologo_bool
\ExplSyntaxOff

\floatstyle{ruled}
\newfloat{algorithm}{htbp}{loa}[section]
\floatname{algorithm}{Algorithm}
\theoremstyle{plain}

\theoremstyle{definition}

\DeclareMathOperator*{\Cov}{\mathbb{C}ov}

\newcommand{\vy}{\boldsymbol{y}}
\newcommand{\vY}{\boldsymbol{Y}}
\newcommand{\vf}{\boldsymbol{f}}
\newcommand{\ve}{\boldsymbol{e}}
\newcommand{\vsigma}{\boldsymbol{\sigma}}
\newcommand{\vtheta}{\boldsymbol{\theta}}
\newcommand{\vtau}{\boldsymbol{\tau}}
\newcommand{\vpsi}{\boldsymbol{\psi}}

\newcommand{\mY}{\mathbf{Y}} 
\newcommand{\mF}{\mathbf{F}} 
\newcommand{\mE}{\mathbf{E}} 
\newcommand{\mI}{\mathbf{I}} 
\newcommand{\mR}{\mathbf{R}} 
\newcommand{\mB}{\mathbf{B}} 

\newcommand{\mLambda}{\boldsymbol{\Lambda}}
\newcommand{\mSigma}{\boldsymbol{\Sigma}}
\newcommand{\mPsi}{\boldsymbol{\Psi}}

\begin{document}
\let\WriteBookmarks\relax
\shorttitle{On Structural Constraints and Sparsity-Inducing Priors in Bayesian Factor Models with Irrelevant Variables}
\shortauthors{Bilkhu and Jeganathan}
\title[mode=title]{On Structural Constraints and Sparsity-Inducing Priors in Bayesian Factor Models with Irrelevant Variables}
\author[1]{Simranjeet Bilkhu}
\author[1, 2]{Pratheepa Jeganathan}[orcid=0000-0002-6467-0180]
\cormark[1]
\affiliation[1]{
	organization={Department of Mathematics and Statistics, McMaster University},
	city={Hamilton},
	state={Ontario},
	country={Canada}
}

\affiliation[2]{
	organization={School of Computational Science and Engineering, McMaster University},
	city={Hamilton},
	state={Ontario},
	country={Canada}
}

\cortext[1]{Corresponding author}

\ead{jeganp1@mcmaster.ca}

\begin{abstract}
In Bayesian factor models, structural constraints and sparsity-inducing priors both introduce zeros into the loading matrix, but these zeros serve different purposes. We investigate how they interact, particularly when some observed variables are irrelevant to the factor structure. We compare a non-sparse positive lower triangular (PLT) model, a sparse PLT model, and a sparse unordered generalized lower triangular (UGLT) model. The PLT constraint fixes the pivot entries on the main diagonal, whereas the UGLT constraint allows the pivot rows to occupy any distinct positions. To compare the three models under a common sampling scheme, we develop a parameter expansion step based on the generalized inverse Gaussian distribution that applies to all three samplers. Simulation studies examine recovery of the number of active factors in over-specified models, dense loading structures, and the presence of irrelevant variables. The sparse UGLT model removed more redundant factors than the sparse PLT model, although both overestimated the number of factors, and both sparse models more accurately recovered the proportion of variance attributable to the factors when irrelevant variables were present. In a microbiome application, the estimated loading matrices illustrate how the location of the structural zeros determines which features can be identified as irrelevant, and parameter expansion improved sampling efficiency approximately eight-fold.
\end{abstract}

\maketitle


\section{Introduction}
\label{sec:intro}

A factor analytic model aims to summarize a large set of $v$ observed variables in terms of a smaller number of $q$ latent factors. These common factors are
assumed to describe the dependence structure among a subset of relevant
variables within the $v$ observed variables. Let $\vY_i  \in \mathbb{R}^v$ denote the random vector of observed variables for observation $i$, $\vf_i \in \mathbb{R}^q$ denote the vector of latent factors, and $\ve_i \in \mathbb{R}^v$ the vector of idiosyncratic errors. 

For $N$ observations, define
\begin{equation}
	\label{eq:defineVar} 
	\mY= \left(\vY_1, \ldots, \vY_N\right) \in \mathbb{R}^{v \times N}, \qquad
\mF = (\vf_1,\ldots,\vf_N) \in \mathbb{R}^{q \times N}, \quad \mE = (\ve_1,\ldots,\ve_N) \in \mathbb{R}^{v \times N}.
\end{equation}
The factor analytic model can then be expressed as
\begin{equation}
\label{eq:genfactmodel}
	\vY_i = \mLambda \vf_i +\ve_i, \quad \left(i=1, \ldots, N \right),
\end{equation}
where $\mLambda \in \mathbb{R}^{v \times q}$ is the factor loading matrix. We assume that, for $i=1,\ldots,N$, $\vf_i \sim \mathcal{N}_{q}(0,\mI_{q})$ and $\ve_i \sim \mathcal{N}_{v}(0,\mSigma)$ are mutually independent, where $\mSigma = \operatorname{diag}(\sigma_1^2, \ldots, \sigma_v^2)$. Under these assumptions, the covariance of $\vY_i$ decomposes as
\begin{equation}
	\label{eq:cov_decomp}
	\Cov(\vY_i)
	=
	\mLambda\mLambda^{\top}
	+ \mSigma,
\end{equation}
providing a parsimonious representation of the dependence structure among
the $v$ observed variables.

A fundamental challenge in factor analysis is identification \citep{anderson1956}, which involves two distinct issues: variance identification and rotational identification \citep{fruhwirth2023counts}. Variance identification concerns whether $\mLambda\mLambda^\top$ and $\mSigma$ are uniquely determined by $\Cov(\vY_i)$ in Eq.~\eqref{eq:cov_decomp}, whereas rotational identification concerns whether $\mLambda$ is uniquely determined by $\mLambda\mLambda^\top$. For any $q \times q$ orthogonal matrix $\mR$, $\widetilde{\mLambda} = \mLambda\mR$ satisfies $\widetilde{\mLambda}\widetilde{\mLambda}^\top = \mLambda\mLambda^\top$, so the marginal likelihood of the observed data $\left(\vy_1, \ldots, \vy_N\right)$ is invariant to orthogonal rotations of the loading matrix \citep{anderson1956}. Thus, additional restrictions are required to identify the loading matrix. Since $\mR$ has $q(q-1)/2$ free elements, $q(q-1)/2$ restrictions are needed to remove this rotational indeterminacy \citep{anderson1956}. A common approach is to impose zeros on selected elements of $\mLambda$, for example by constraining the upper $q \times q$ block of $\mLambda$ to be lower triangular \citep{anderson1956, geweke1996measuring, ghosh2009default}. We refer to zeros imposed by such constraints as structural zeros. Such restrictions resolve the rotational ambiguity up to the sign of each column, which is fixed by requiring the diagonal (pivot) entries to be positive. However, this constraint makes the identification depend on the ordering of the variables \citep{fruhwirth2023counts}.

In Bayesian factor models (BFMs), zeros in the loading matrix can also be induced through sparsity-inducing priors. Spike-and-slab priors with a point mass at zero assign positive prior probability to individual loadings being exactly zero \citep{west2003bayesian, fruhwirth2025sparse}, whereas continuous shrinkage priors, such as the multiplicative gamma process prior and the Dirichlet--Laplace prior, shrink loadings towards zero \citep{dunson2026tutorial}. These priors encourage individual loadings to be zero or close to zero when an observed variable is unrelated to a particular factor. In particular, an entire row of zero loadings indicates that the corresponding observed variable is irrelevant to the latent factor structure \citep{kaufmann2017identifying}. In this paper, a model is called sparse when its prior places positive probability on zero loadings beyond the structural zeros.

The most widely used structural constraint in BFMs is the positive lower triangular (PLT) structure \citep{fruhwirth2023counts}, which requires zero entries above the main diagonal and positive diagonal entries. \citet{geweke1996measuring} employed this structure for Markov chain Monte Carlo (MCMC) estimation with a fixed number of factors, while \citet{lopes2004bayesian} used it for Bayesian inference on an unknown number of factors through reversible-jump MCMC (RJMCMC). However, under the PLT constraint the first $q$ variables must provide the pivots, so the ordering of the variables is an important modelling decision that is typically not known in advance \citep{fruhwirth2023counts}.

\citet{fruhwirth2023counts} introduced the generalized lower triangular (GLT) structure, which relaxes the requirement that the pivots lie on the main diagonal while retaining an ordering of the pivot rows, $l_1<\cdots<l_q$, where the pivot row $l_j$ is the row of the first nonzero loading in column $j$. They showed that any loading matrix with full column rank can be rotated into a unique GLT structure, so that, unlike the PLT constraint, the GLT constraint does not restrict the class of factor models. They further introduced unordered GLT (UGLT) structures, which allow the pivot rows to occupy any distinct positions. Provided that variance identification holds, a UGLT loading matrix is identified up to signed permutations of its columns, and full identification is obtained by ordering the columns by their pivot rows and requiring positive pivot entries \citep{fruhwirth2023counts}. \citet{fruhwirth2025sparse} embedded the UGLT structure in sparse BFMs with an unknown number of factors.

To establish variance identification, \citet[Theorem 5.1]{anderson1956} introduced the row-deletion property as a sufficient condition for uniquely determining $\mLambda\mLambda^\top$ and $\mSigma$ from $\Cov(\vY_i)$. This property requires that, after deleting any row of $\mLambda$, the remaining rows contain two disjoint submatrices of rank $q$, which in particular requires $v \geq 2q+1$. Although this condition applies to general loading matrices, verifying it requires deleting each row in turn and examining the remaining matrix, which becomes inefficient in high-dimensional settings \citep{fruhwirth2023counts}. This motivates the use of simpler conditions for verifying variance identification. The 3579 counting rule of \citet{sato1992} requires every subset of $h$ columns of $\mLambda$ to contain at least $2h+1$ nonzero rows, for $h=1,\ldots,q$. \citet{fruhwirth2023counts} showed that, for GLT and UGLT loading matrices, this rule applied to the sparsity pattern of $\mLambda$ is sufficient for variance identification, except for a set of measure zero. Thus, the 3579 rule provides a way to verify variance identification from the sparsity pattern of the loading matrix.

The distinction between fixed and flexible pivot locations is particularly relevant in BFMs. Under the PLT constraint, the first $q$ variables are required to provide the pivots, whereas under the UGLT constraint the pivot locations are allowed to vary. At the same time, sparsity-inducing priors encourage zeros in the loading matrix, allowing the data to inform which loadings are nonzero. Consequently, identification restrictions and sparsity-inducing priors act simultaneously on the structure of the loading matrix, and zeros induced by the prior can affect identification \citep{conti2014bayesian}. Although structural zeros and zeros induced by sparsity-inducing priors serve different purposes, both contribute to the zero rows of the loading matrix that correspond to irrelevant variables. For example, under the PLT constraint, none of the first $q$ variables can be irrelevant, because each provides a pivot that is constrained to be nonzero, whereas under the UGLT constraint any variable that is not a pivot can be irrelevant. For this reason, \citet{kaufmann2017identifying} do not impose zero restrictions on specific loadings a priori when identifying irrelevant variables, and instead resolve identification by post-processing the posterior draws.

Determining the number of factors is another important challenge in BFMs. \citet{lopes2004bayesian} inferred the number of factors under the PLT structure without sparsity-inducing priors using RJMCMC. More recently, \citet{fruhwirth2025sparse} embedded the UGLT structure in overfitting sparse BFMs with spike-and-slab priors, using an RJMCMC sampler that moves between UGLT loading matrices of varying factor dimension, and estimated the number of factors by post-processing the posterior draws. In this study, we apply this overfitting and post-processing strategy to both the sparse PLT and sparse UGLT models, which allows us to compare how fixed and flexible pivot locations affect the recovery of the number of active factors.

Parameter expansion (PX) provides another approach to improving posterior computation in Bayesian factor models. Building on the parameter-expanded data augmentation framework of \citet{parmater_expansion}, \citet{ghosh2009default} proposed a PX approach for BFMs under a PLT structure. Their approach introduces factor-specific scaling parameters through the covariance matrix of the latent factors in an overparameterized model. By assigning normal priors to the working factor loadings and gamma priors to the factor precisions, they obtain conditionally conjugate Gibbs updates and show that the resulting marginal priors for the original factor loadings follow Student's $t$ and folded-$t$ distributions. \citet{conti2014bayesian} employed marginal data augmentation to facilitate posterior sampling of the factor correlation matrix by introducing auxiliary factor variances and sampling the expanded factor covariance matrix from an inverse-Wishart full conditional distribution. More recently, \citet{fruhwirth2025sparse} employed marginal data augmentation and the ancillarity-sufficiency interweaving strategy in sparse BFMs under the UGLT structure, using factor-specific scaling transformations that preserve the sparsity pattern of the loading matrix. Under fractional priors for the loadings, the auxiliary scaling parameters have inverse-gamma full conditional distributions, whereas under hierarchical Gaussian priors, the column-specific shrinkage parameters serve as the scaling parameters \citep[Appendix~H]{fruhwirth2025sparse}. These updates depend on the form of the loading prior; in particular, neither applies to normal loading priors with a fixed variance, such as that of the non-sparse PLT model. To compare the three models under a common sampling scheme, we introduce factor-specific auxiliary scaling parameters with inverse-gamma working priors, while retaining the column-specific shrinkage parameters in the loading priors of the sparse models. Under normal loading priors, with either a fixed variance or a column-specific shrinkage parameter, we derive generalized inverse-Gaussian full conditional distributions for these parameters, which are discarded after transforming the posterior draws back to the original parameterization. The same PX step is therefore incorporated into the non-sparse PLT, sparse PLT, and sparse UGLT samplers, so that differences among the models reflect the structural constraints and sparsity-inducing priors rather than the sampling schemes.

\citet[Section~5.1]{fruhwirth2025sparse} showed that, even with the number of factors fixed at its true value, sparse BFMs under the PLT constraint recover the sparsity pattern less accurately than under the UGLT constraint. However, their comparison did not consider irrelevant variables, which were raised in the discussion of that paper as an open issue \citep[rejoinder, pp.~334--335]{fruhwirth2025sparse}, or the recovery of the number of factors under the PLT constraint. Together, these developments raise the question of how structural zeros and zeros induced by sparsity-inducing priors jointly shape inference in BFMs, particularly when some observed variables are irrelevant. We investigate this interaction by comparing PLT and UGLT constraints under different loading structures and in settings where a subset of the observed variables is irrelevant to the latent factor structure. 

Our paper makes two contributions. First, we compare a non-sparse PLT model, a sparse PLT model, and a sparse UGLT model in a design that separates the roles of structural zeros and zeros induced by the prior. The non-sparse and sparse PLT models share the same structural constraint and differ in whether the loading prior places positive probability on zero loadings beyond the structural zeros, whereas the sparse PLT and sparse UGLT models share the same spike-and-slab prior and differ in whether the pivot locations are fixed or random. Second, we develop a GIG-based parameter expansion step that is common to all three samplers, namely a Gibbs sampler for the non-sparse PLT model and the partially collapsed Gibbs sampler of \citet{fruhwirth2025sparse} for the sparse PLT and UGLT models.

The remainder of the paper is organized as follows.
Section~\ref{sec:model} describes the three Bayesian factor models, their
identification constraints, and the post-processing procedure. Section~\ref{sec:mcmc} presents the MCMC
algorithms. Section~\ref{sec:simulations} reports simulation studies on the recovery of the number of active factors, the loading structure, and the proportion of variance attributable to the factors, with and without irrelevant variables.
Section~\ref{sec:realdata} applies the three models to microbiome data and assesses the effect of parameter expansion on sampling efficiency.
Section~\ref{sec:discussion} concludes with a discussion.

\section{Bayesian Factor Models}
\label{sec:model}

\subsection{Identification of the Factor Model}
\label{sec:identification}

We describe the structural constraints considered in this paper using illustrative loading matrices.

The positive lower triangular (PLT) structure requires zero entries above the main diagonal and positive diagonal entries \citep{geweke1996measuring,lopes2004bayesian}. For example, a $5 \times 3$ PLT loading matrix has the form
\begin{equation}\label{eq:plt_examp}
	\boldsymbol{\Lambda} =
	\begin{pmatrix}
		\lambda_{11} & 0 & 0 \\
		\lambda_{21} & \lambda_{22} & 0 \\
		\lambda_{31} & \lambda_{32} & \lambda_{33} \\
		\lambda_{41} & \lambda_{42} & \lambda_{43} \\
		\lambda_{51} & \lambda_{52} & \lambda_{53}
	\end{pmatrix},
	\qquad
	\lambda_{11},\lambda_{22},\lambda_{33}>0.
\end{equation}

The generalized lower triangular (GLT) structure allows the pivot rows to occur outside the main diagonal while retaining their ordering \citep{fruhwirth2023counts}. Let $l_j$ denote the row index of the pivot in column $j$. Under GLT, $l_1<l_2<\cdots<l_q$. For example, a $6 \times 3$ GLT loading matrix with pivot rows $(1,4,6)$ has the form
\begin{equation}\label{eq:glt_examp}
	\boldsymbol{\Lambda} =
	\begin{pmatrix}
		\lambda_{11} & 0 & 0 \\
		\lambda_{21} & 0 & 0 \\
		\lambda_{31} & 0 & 0 \\
		\lambda_{41} & \lambda_{42} & 0 \\
		\lambda_{51} & \lambda_{52} & 0 \\
		\lambda_{61} & \lambda_{62} & \lambda_{63}
	\end{pmatrix},
	\qquad
	\lambda_{11},\lambda_{42},\lambda_{63}>0.
\end{equation}

The unordered generalized lower triangular (UGLT) structure removes the ordering requirement on the pivot rows, requiring only that $l_1,\ldots,l_q$ be distinct \citep{fruhwirth2025sparse}. For example, a $6 \times 3$ UGLT loading matrix with pivot rows $(4,1,6)$ has the form
\begin{equation}\label{eq:uglt_examp}
	\boldsymbol{\Lambda} =
	\begin{pmatrix}
		0 & \lambda_{12} & 0 \\
		0 & \lambda_{22} & 0 \\
		0 & \lambda_{32} & 0 \\
		\lambda_{41} & \lambda_{42} & 0 \\
		\lambda_{51} & \lambda_{52} & 0 \\
		\lambda_{61} & \lambda_{62} & \lambda_{63}
	\end{pmatrix},
	\qquad
	\lambda_{41},\lambda_{12},\lambda_{63}>0.
\end{equation}

A PLT loading matrix is a special case of GLT, while a UGLT loading matrix can be transformed into a GLT structure by permuting its columns. Under the UGLT constraint, together with variance identification and positive pivot entries, the loading matrix is identified up to signed column permutations \citep{fruhwirth2025sparse}. The resulting posterior draws can then be post-processed by permuting their columns to obtain the corresponding GLT structure.

\subsection{Prior Specification}
\label{sec:priors}

We consider three Bayesian factor models: a non-sparse PLT model, a sparse PLT model, and a sparse UGLT model. In all three models, the idiosyncratic variances are assigned independent inverse-gamma priors
\begin{equation}
	\label{eq:sigma_prior}
	\sigma_k^2 \overset{\mathrm{iid}}{\sim}
	\mathcal{G}^{-1}(a_\sigma,b_\sigma),
	\qquad k=1,\ldots,v.
\end{equation}
Here, $\sigma_k^2$ denotes the idiosyncratic variance of the $k$th observed variable, and $\mathcal{G}^{-1}(a,b)$ denotes the inverse-gamma distribution with shape parameter $a$ and scale parameter $b$.

\subsubsection{Non-sparse PLT model}

Following \citet{lopes2004bayesian}, we impose the lower triangular structure through the prior and sample only the unconstrained entries in each row:
\begin{equation}
	\label{eq:plt_prior}
	\tilde{\Lambda}_k \sim
	\mathcal{N}_{\min(k,q)}
	\left(\mathbf{0},c_0\mathbf{I}\right), \qquad k=1,\ldots,v,
\end{equation}
where the vectors $\tilde{\Lambda}_k$ are independent, $\tilde{\Lambda}_k = \left(\lambda_{k1},\ldots,\lambda_{k,\min(k,q)}\right)^\top$ denotes the vector of unconstrained entries in row $k$ of the loading matrix $\mLambda\in\mathbb{R}^{v\times q}$, $\mathcal{N}_d(\boldsymbol{\mu},\mathbf{V})$ denotes the $d$-dimensional normal distribution with mean $\boldsymbol{\mu}$ and covariance matrix $\mathbf{V}$, and $c_0>0$ denotes the common prior variance of the unconstrained factor loadings. The remaining entries are fixed to zero to enforce the lower triangular structure. For full identification, the diagonal entries are constrained to be positive through post-processing of the posterior draws.

\subsubsection{Sparse PLT and UGLT models}

The sparse PLT and sparse UGLT models use a column-wise spike-and-slab prior
on the factor loadings. Let
$\delta=(\delta_{kj})\in\{0,1\}^{v\times q}$ denote the binary
sparsity indicator matrix, where $\delta_{kj}=1$ indicates that
$\lambda_{kj}$ is nonzero. Conditional on $\delta_{kj}$, $\sigma_k^2$, and $\theta_j$, the prior for $\lambda_{kj}$ is
\begin{equation}
	\label{eq:slab_prior}
	\lambda_{kj}\mid\delta_{kj},\sigma_k^2,\theta_j
	\sim
	(1-\delta_{kj})\Delta_0
	+\delta_{kj}\mathcal{N}(0,\sigma_k^2\theta_j),
\end{equation}
where $\Delta_0$ denotes a point mass at zero and $\theta_j$ is a column-specific shrinkage parameter for the factor loadings. We assign
\begin{equation}
	\label{eq:theta_prior}
	\theta_j \overset{\mathrm{iid}}{\sim}
	\mathcal{G}^{-1}(a_\theta,b_\theta),
	\qquad j=1,\ldots,q.
\end{equation}
The two sparse models differ in the specification of the pivot locations and the corresponding structural restrictions on the sparsity indicators $\delta_{kj}$.

\paragraph{Sparse PLT model.}

Under the sparse PLT model, the pivot of column $j$ is fixed at row $j$.
The prior for the sparsity indicators is
\begin{equation}
	\label{eq:plt_delta_prior}
	\Pr(\delta_{kj}=1\mid\tau_j)
	=
	\begin{cases}
		0,      & k<j,\\
		1,      & k=j,\\
		\tau_j, & k>j,
	\end{cases}
\end{equation}
where
\begin{equation}
	\label{eq:tau_prior}
	\tau_j \overset{\mathrm{iid}}{\sim}
	\mathcal{B}(a_\tau,b_\tau),
	\qquad j=1,\ldots,q.
\end{equation}
Here, $\mathcal{B}(a,b)$ denotes the beta distribution with shape parameters $a$ and $b$. Thus, entries above the pivot are fixed to zero, the pivot entry is constrained
to be nonzero, and the entries below the pivot are subject to the
spike-and-slab prior. Let $\vtau=(\tau_1,\ldots,\tau_q)^\top$
denote the vector of sparsity probabilities. 

\paragraph{Sparse UGLT model.}

Under the sparse UGLT model, the pivot rows $l_1,\ldots,l_q$ are unknown
and are treated as random. Conditional on the remaining pivot rows
$\ell_{-j}$, the prior for $l_j$ is uniform over the rows not occupied by
another pivot:
\begin{equation}
	\label{eq:pivot_prior}
	p(l_j\mid\ell_{-j})
	=
	\frac{1}{v-q+1}
	\mathbf{1}_{[l_j\in\mathcal{L}(\ell_{-j})]},
\end{equation}
where $\ell_{-j}=(l_1,\ldots,l_{j-1},l_{j+1},\ldots,l_q)$ denotes the pivot rows of all columns except column $j$, and $\mathcal{L}(\ell_{-j})$ denotes the set of row indices not contained
in $\ell_{-j}$. Conditional on $l_j$, the prior for the sparsity indicators
is
\begin{equation}
	\label{eq:uglt_delta_prior}
	\Pr(\delta_{kj}=1\mid l_j,\tau_j)
	=
	\begin{cases}
		0,      & k<l_j,\\
		1,      & k=l_j,\\
		\tau_j, & k>l_j.
	\end{cases}
\end{equation}
Hence, as in the sparse PLT model, entries above the pivot are fixed to zero,
the pivot entry is constrained to be nonzero, and entries below the pivot
are subject to the spike-and-slab prior. Unlike the sparse PLT model, however, the pivot locations are unknown and assigned a prior distribution. The prior specifications for the three models are summarized in
Table~\ref{tab:priors}.

\begin{table}[pos=htbp]
	\caption{Prior specifications for the three Bayesian factor models. Here
		$\Delta_0$ denotes a point mass at zero and $l_j$ denotes the pivot row
		of column $j$.}
	\label{tab:priors}
	\centering
	\begin{tabular}{llll}
		\toprule
		Parameter & Non-sparse PLT & Sparse PLT & Sparse UGLT \\
		\midrule
		Factor loadings
		& Eq.~\eqref{eq:plt_prior}
		& Eq.~\eqref{eq:slab_prior}
		& Eq.~\eqref{eq:slab_prior} \\
		
		$\delta_{kj}$
		& ---
		& Eq.~\eqref{eq:plt_delta_prior}
		& Eq.~\eqref{eq:uglt_delta_prior} \\
		
		$\tau_j$
		& ---
		& $\mathcal{B}(a_\tau,b_\tau)$
		& $\mathcal{B}(a_\tau,b_\tau)$ \\
		
		$\theta_j$
		& ---
		& $\mathcal{G}^{-1}(a_\theta,b_\theta)$
		& $\mathcal{G}^{-1}(a_\theta,b_\theta)$ \\
		
		$\sigma_k^2$
		& $\mathcal{G}^{-1}(a_\sigma,b_\sigma)$
		& $\mathcal{G}^{-1}(a_\sigma,b_\sigma)$
		& $\mathcal{G}^{-1}(a_\sigma,b_\sigma)$ \\
		
		Pivot row $l_j$
		& $j$
		& $j$
		& Eq.~\eqref{eq:pivot_prior} \\
		\bottomrule
	\end{tabular}
\end{table}

\subsection{Post-processing and Estimation}
\label{sec:spurious}

A column of the loading matrix with at most one nonzero entry does not describe shared variation among the observed variables. A column containing no nonzero entries corresponds to an inactive factor and can be removed directly. A column containing exactly one nonzero entry can be absorbed into the idiosyncratic variance of the corresponding observed variable.

To see this, suppose that column $j$ of $\mLambda$ contains exactly one nonzero entry $\lambda_{kj}$. The factor model can be written as
\begin{equation}
	\vY_i
	=
\mLambda\vf_i+\ve_i,
	\qquad
	\boldsymbol{e}_i
	\sim
	\mathcal{N}_v\left(
	\mathbf{0},
	\operatorname{diag}(\sigma_1^2,\ldots,\sigma_v^2)
	\right).
\end{equation}
Since the $j$th factor contributes only $\lambda_{kj}^2$ to the variance of
the $k$th observed variable, the model can be reparameterized as
\begin{equation}
	\label{eq:reparam}
	\vY_i
	=
	\mLambda_{-j}\boldsymbol{f}_{-j,i}
	+\boldsymbol{e}_i',
	\qquad
	\boldsymbol{e}_i'
	\sim
	\mathcal{N}_v\left(
	\mathbf{0},
	\operatorname{diag}
	(\sigma_1^2,\ldots,\sigma_k^2+\lambda_{kj}^2,\ldots,\sigma_v^2)
	\right),
\end{equation}
where $\mLambda_{-j}$ denotes $\mLambda$ with column $j$ removed and
$\vf_{-j,i}$ denotes the latent factor vector with the $j$th
factor removed. This reparameterization leaves the marginal distribution of
$\vY_i$ unchanged. We therefore refer to a factor whose
corresponding loading column contains at most one nonzero entry as a
redundant factor.

After running the MCMC chain, we post-process the posterior draws
$\delta^{(1)},\ldots,\delta^{(R)}$ of the sparsity matrix $\delta$.
For each posterior draw $\delta^{(s)}$, $s=1,\ldots,R$, columns containing
at most one nonzero entry are classified as redundant and removed, with the contribution of each column containing exactly one nonzero entry added to the corresponding idiosyncratic variance, according to Eq.~\eqref{eq:reparam}. The number of
remaining columns in each transformed draw provides a posterior draw of the
number of active factors. We estimate the number of active factors by the
posterior mode of this quantity. This post-processing procedure allows redundant factors to be removed from an over-specified sparse Bayesian factor model. 

Following the removal of redundant factors, posterior draws are filtered according to the identification conditions. For the sparse PLT model, we retain draws satisfying the necessary dimension condition, whereas for the sparse UGLT model, we retain draws satisfying the 3579 counting rule \citep{sato1992, fruhwirth2023counts}, verified using the algorithm of \citet{hosszejni2025cover} implemented in the R package \texttt{sparvaride}. The columns of the retained loading matrices are then ordered by their pivot rows. Finally, the signs of the loading columns and corresponding latent factors are adjusted so that all pivot entries are positive. This post-processing yields loading matrices with ordered pivot rows and positive pivot entries.
\section{MCMC Algorithms}
\label{sec:mcmc}

We describe the MCMC algorithms for the non-sparse PLT, sparse PLT, and
sparse UGLT models.

\subsection{Gibbs Sampler for the Non-sparse PLT Model}
\label{sec:plt_sampler}

For the non-sparse PLT model, posterior sampling is performed using a Gibbs
sampler with a parameter expansion step at the end of each iteration. Following the parameter-expanded data augmentation framework of \citet{parmater_expansion}, we introduce an auxiliary scaling step to improve the mixing of the Gibbs sampler. The proposed expansion jointly rescales the latent factors and factor loadings while preserving their product. Placing this step at the end of each iteration allows
the subsequent factor update to proceed from the rescaled parameterization. We use singular value decomposition (SVD) to obtain initial values for $\mLambda$, $\mF$ and $\vsigma^2 =  \left(\sigma_{1}^{2}, \ldots, \sigma_{v}^{2} \right)$. Each iteration
proceeds according to Algorithm~\ref{alg:plt_gibbs}. The parameter expansion
step is described in Section~\ref{sec:px}.

\begin{algorithm}
\caption{Gibbs Sampler for the Non-sparse PLT Model}
\label{alg:plt_gibbs}
\begin{enumerate}
\item \textbf{Sample factors.} For $i = 1, \ldots, N$, independently sample
  \[
    \vf_i \mid \mLambda, \vsigma^2, \mY \sim
    \mathcal{N}_q\!\left(
      \bigl(\mLambda^\top\mSigma^{-1}\mLambda + \mI_q\bigr)^{-1}
      \mLambda^\top\mSigma^{-1}\vy_i,\;
      \bigl(\mLambda^\top\mSigma^{-1}\mLambda + \mI_q\bigr)^{-1}
    \right).
  \]
\item \textbf{Sample loadings.} For $k = 1, \ldots, v$, let $d_k=\min(k,q)$, $\mathbf{F}^k$ be the
  first $d_k$ columns of $\mF^\top$, and 
  $\tilde{\vy}_k$ be row $k$ of $\mY$. Define
  $$\Xi_k = (\sigma_k^2)^{-1}{{\mF}^{k}}^{\top} \mF^{k} + c_0^{-1}\mI_{d_{k}}, \quad \zeta_k = \Xi_k^{-1}(\sigma_k^2)^{-1}
  (\mF^k)^\top\tilde{\vy}_k.$$
  
  Sample independently:
  \[
    \tilde{\Lambda}_k \mid \mF, \vsigma^2, \mY
    \sim \mathcal{N}_{d_k}(\zeta_k,\Xi_k^{-1}).
  \]
where $\tilde{\Lambda}_k$ denotes the first $\min(k, q)$ entries in row $k$ of $\mLambda$ (i.e. the unconstrained entries in row $k$ of $\mLambda$).

\item \textbf{Sample idiosyncratic variances.} For $k=1,\ldots,v$, let $\Lambda_k$ denote row $k$ of $\mLambda$. Define
  $$\mathrm{RSS}_k =
  (\tilde{\vy}_k - \mF^\top\Lambda_k)^\top
  (\tilde{\vy}_k - \mF^\top\Lambda_k).$$
  
  Sample independently:
  \[
    \sigma_k^2 \mid \mF, \mLambda, \mY \sim
    \mathcal{G}^{-1}\!\left(a_\sigma + \tfrac{N}{2},\;
      b_\sigma + \tfrac{1}{2}\mathrm{RSS}_k\right).
  \]
\item \textbf{Apply parameter expansion} (see Section~\ref{sec:px}).
\end{enumerate}
After the chain completes, flip column signs so that all diagonal entries
of $\mLambda$ are positive. Derivations of the full conditional posterior distributions are provided in Appendix~\ref{subsection:derive_pos_plt}.
\end{algorithm}

\subsection{Partially Collapsed Gibbs Sampler for the UGLT Model}
\label{sec:uglt_sampler}
We follow the partially collapsed Gibbs sampler of \citet{fruhwirth2025sparse}, with two
modifications. First, we incorporate the generalized inverse Gaussian (GIG)-based parameter expansion
described in Section~\ref{sec:px}. Second, we do not use the reversible-jump step for spurious columns of \citet{fruhwirth2025sparse}; instead, the number of columns is fixed at $q$, and the number of active factors is determined using the post-processing procedure described in Section~\ref{sec:spurious}. Each iteration proceeds according to
Algorithm~\ref{alg:uglt_pcgs}.

\begin{algorithm}
	\small
	\caption{Partially Collapsed Gibbs Sampler for the UGLT Model}
	\label{alg:uglt_pcgs}
	\begin{enumerate}
		\item \textbf{Sample sparsity probabilities.}
		For $j = 1, \ldots, q$, let $d^j = \sum_{k \geq l_j} \delta_{kj}$ denote
		the number of nonzero loadings in column $j$ of $\mLambda$, including the
		pivot (equivalently, the number of ones in column $j$ of $\delta$).
		Sample
		\[
		\tau_j \mid \delta, l_j \sim \mathcal{B}\!\left(
		a_\tau + d^j -1,\; b_\tau + v - l_j - d^j +1\right).
		\]
		
		\item \textbf{Sample sparsity indicators.}
		Loop over columns $j=1,\ldots,q$ of $\delta$ in a random order.
		For each column $j$, sample the indicators $\delta_{kj}$, $k>l_j$,
		from their conditional posterior distributions with $\mLambda$ and
		$\vsigma^2$ marginalized out, using the marginal likelihood
		\begin{equation}
			p(\tilde{\vy}_k \mid \mF, \delta_{k,\cdot}, \vtheta)
			=
			\left(\frac{|\mathrm{L}_{kN}|}{|\mathrm{L}_{k0}|}\right)^{1/2}
			(2\pi)^{-N/2}
			\frac{b_\sigma^{a_\sigma}}{\Gamma(a_\sigma)}
			\frac{\Gamma(a_\sigma+N/2)}
			{\left[
				b_\sigma+\frac{1}{2}
				\left(
				\tilde{\vy}_k^\top\tilde{\vy}_k
				-
				\mathrm{M}_k^\top
				\mathrm{L}_{kN}^{-1}
				\mathrm{M}_k
				\right)
				\right]^{a_\sigma+N/2}},
		\end{equation}
		where $\mathrm{X}_k^\delta$ is the submatrix of $\mathbf{F}^\top$
		formed by the columns corresponding to
		$\{t:\delta_{kt}=1\}$, 
		$\mathrm{L}_{k0}
		=
		\operatorname{diag}(\theta_t:t\in\{s:\delta_{ks}=1\})$,
		$\mathrm{L}_{kN}
		=
		\left(
		{\mathrm{X}_k^\delta}^{\top}\mathrm{X}_k^\delta
		+
		\mathrm{L}_{k0}^{-1}
		\right)^{-1}$, and
		$\mathrm{M}_k
		=
		\mathrm{L}_{kN}{\mathrm{X}_k^\delta}^{\top}
		\tilde{\vy}_k$.

		 For each $k>l_j$, let $\delta_{k,\cdot}^{(1)}$ and
		 $\delta_{k,\cdot}^{(0)}$ denote the $k$th row of $\delta$ with
		 $\delta_{kj}$ set to $1$ and $0$, respectively. Writing
		 \[
		 m_k(\delta_{k,\cdot})
		 =
		 p(\tilde{\vy}_k
		 \mid \mF,\delta_{k,\cdot},\vtheta)
		 \]
		 for the marginal likelihood above, the conditional posterior probability
		 of an active loading is
		 \begin{equation}
		 	\Pr(\delta_{kj}=1\mid \delta_{k,-j},\mF,\vtheta,
		 	\tau_j,\mY)
		 	=
		 	\frac{
		 		\tau_j\,m_k(\delta_{k,\cdot}^{(1)})
		 	}{
		 	\tau_j\,m_k(\delta_{k,\cdot}^{(1)})
		 		+
		 		(1-\tau_j)\,m_k(\delta_{k,\cdot}^{(0)})
		 	}.
		 \end{equation}
		 The indicator $\delta_{kj}$ is then sampled from a Bernoulli
		 distribution with this probability.

		\item \textbf{Sample pivot rows.}
		For each column $j$, in a random order, update the pivot row $l_j$
		using the shift, switch, and add/delete Metropolis--Hastings moves of
		\citet[Appendix G]{fruhwirth2025sparse}, with $\mLambda$, $\vsigma^2$, and $\vtau$
		marginalized out. The acceptance probabilities combine the
		row-wise marginal likelihood ratios from Step~2 with the
		beta-binomial prior ratio obtained by integrating out $\tau_j$.
		
		\item \textbf{Sample loadings and idiosyncratic variances.}
		For $k=1,\ldots,v$, let
		$d_k=\sum_{j=1}^q\delta_{kj}$ denote the number of nonzero loadings
		in row $k$.
		
		If $d_k=0$, sample
		\begin{equation}
			\sigma_k^2 \mid \mF,\delta,\mY
			\sim
			\mathcal{G}^{-1}\!\left(
			a_\sigma+\frac{N}{2},\;
			b_\sigma+\frac{1}{2}
			\tilde{\vy}_k^\top\tilde{\vy}_k
			\right).
		\end{equation}
		
		If $d_k>0$, sample
		\begin{align*}
			\sigma_k^2 \mid \mF,\delta,\vtheta,\mY
			&\sim
			\mathcal{G}^{-1}\!\left(
			a_\sigma+\frac{N}{2},\;
			b_\sigma+\frac{1}{2}
			\left(
			\tilde{\vy}_k^\top\tilde{\vy}_k
			-
			\mathrm{M}_k^\top
			\mathrm{L}_{kN}^{-1}
			\mathrm{M}_k
			\right)
			\right),\\
			\Lambda_k^\delta \mid
			\sigma_k^2,\vtheta,\mF,\delta,\mY
			&\sim
			\mathcal{N}_{d_k}\!\left(
			\mathrm{M}_k,\,
			\mathrm{L}_{kN}\sigma_k^2
			\right).
		\end{align*}
	    Here, $\Lambda_k^\delta$ denotes the vector of nonzero
	    loadings in row $k$ of $\mLambda$.
		
		\item \textbf{Sample factors.}
		For $i = 1, \ldots, N$, independently sample
		\[
		\vf_i \mid \mLambda, \vsigma^2, \mY \sim
		\mathcal{N}_q\!\left(
		\bigl(\mLambda^\top\mSigma^{-1}\mLambda + \mI_q\bigr)^{-1}
		\mLambda^\top\mSigma^{-1}\vy_i,\;
		\bigl(\mLambda^\top\mSigma^{-1}\mLambda + \mI_q\bigr)^{-1}
		\right).
		\]

		\item \textbf{Sample column shrinkage parameters.}
		For $j=1,\ldots,q$, let
		$\mB_j=\operatorname{diag}(\sigma_k^2:\delta_{kj}=1)$ and let $\Lambda_{\cdot,j}^\delta$ denote the vector of nonzero loadings in column $j$ of $\mLambda$.
		Sample
		\[
		\theta_j \mid \mLambda,\delta,\vsigma^2
		\sim
		\mathcal{G}^{-1}\!\left(
		a_\theta+\tfrac{d^j}{2},\;
		b_\theta+\tfrac{1}{2}
		{\Lambda_{\cdot,j}^\delta}^{\top}
		\mB_j^{-1}\Lambda_{\cdot,j}^\delta
		\right).
		\]
		
		\item \textbf{Apply parameter expansion} (see Section~\ref{sec:px}).
	\end{enumerate}
	Derivations of the full conditional posterior distributions are provided in Appendix~\ref{subsection:derive_pos_sparse}.
\end{algorithm} 
A sampler for the sparse PLT model is obtained as a special case of Algorithm~\ref{alg:uglt_pcgs} by fixing $l_j = j$ for all $j$ and omitting Step~3. 

After post-processing, retained draws are grouped according to the number
of active factors $r$. Within each value of $r$, the posterior mode
$\hat{\delta}$ is defined as the most frequently visited loading-indicator
configuration, i.e., the highest probability model
\citep{barbieri2004optimal, fruhwirth2025sparse}. Posterior estimates of
$\mLambda$ are obtained by averaging, for each column $j$, the loading
columns over draws whose $j$th indicator column matches
$\hat{\delta}_{\cdot, j}$, while posterior means are used for the remaining
parameters.

\subsection{Parameter Expansion via the GIG Distribution}
\label{sec:px}

We apply parameter expansion \citep{parmater_expansion, data_aug} to the samplers for all three models to improve mixing. The scheme introduces auxiliary scaling
parameters $\psi_1,\ldots,\psi_q>0$ that allow the latent factors and
corresponding columns of the loading matrix to be jointly rescaled while
preserving their product.

Let $\mPsi=\operatorname{diag}(\psi_1,\ldots,\psi_q)$. The parameter expansion is defined by the transformation
\begin{equation}
  \vf_i^* = \mPsi^{1/2}\vf_i,\qquad
  \mLambda^* = \mLambda\mPsi^{-1/2}.
\end{equation}
Since $\mLambda^*\vf_i^* = \mLambda\vf_i$, the likelihood is
unchanged under this transformation. This additional scaling step
facilitates movement along the posterior dependence between the factor
loadings and latent factors.

We assign independent inverse-gamma priors to the auxiliary scaling
parameters as
\begin{equation}
	\psi_j \overset{\mathrm{iid}}{\sim}
	\mathcal{G}^{-1}(a_\psi,b_\psi),
	\qquad j=1,\ldots,q.
\end{equation}
We set $a_\psi=b_\psi=1.5$ for all three models. 

One iteration of parameter expansion proceeds as follows:

(i)~draw $\psi_j$, for $j=1,\ldots,q$, independently from its prior;

(ii)~transform to the expanded parameterization $(\mF^*,\mLambda^*)$ using
these values;

(iii)~draw $\vpsi_{\dagger}$ from its full conditional posterior
given the expanded parameters, and set
$\mPsi_{\dagger}=\operatorname{diag}(\vpsi_{\dagger})$;

(iv)~transform back to the original parameterization,
$\vf_i^{\dagger} = \mPsi_{\dagger}^{-1/2}\vf_i^*$ and
$\mLambda^{\dagger} = \mLambda^*\mPsi_{\dagger}^{1/2}$.

For the non-sparse PLT model, setting $s_j = v - j + 1$, we have:
\begin{equation}\label{eq:gig_plt}
  \psi_j \mid \mLambda^*, \mF^* \sim
  \mathcal{GIG}\!\left(
    {-}\left(a_\psi + \tfrac{N}{2}\right) + \tfrac{s_j}{2},\;
    2 b_\psi +\bigl(\tilde{\vf}_j^*\bigr)^\top\tilde{\vf}_j^*,\;
    \tfrac{1}{c_0}\bigl(\tilde\Lambda_{\cdot,j}^*\bigr)^\top\tilde\Lambda_{\cdot,j}^*
  \right),
\end{equation}
where $\tilde{\vf}_j^*$ is row $j$ of $\mF^*$ and
$\tilde\Lambda_{\cdot,j}^*$ denotes the vector of unconstrained
loadings in column $j$ of $\mLambda^*$.

For the sparse PLT and sparse UGLT models, with $d^j$ as defined in Step~1 of Algorithm~\ref{alg:uglt_pcgs},
\begin{equation}\label{eq:gig_uglt}
  \psi_j \mid \vsigma^2, \vtheta, \mLambda^*, \mF^*,
  \delta \sim
  \mathcal{GIG}\!\left(
    {-}\left(a_\psi + \tfrac{N}{2}\right) + \tfrac{d^j}{2},\;
    2 b_\psi + \bigl(\tilde{\vf}_j^*\bigr)^\top \tilde{\vf}_j^*, \;
    \tfrac{1}{\theta_j}\bigl(\Lambda_{\cdot,j}^{\delta,*}\bigr)^\top
    \mB_j^{-1}\Lambda_{\cdot,j}^{\delta,*}
  \right),
\end{equation}
where $\Lambda_{\cdot,j}^{\delta,*}=\psi_j^{-1/2}\Lambda_{\cdot,j}^{\delta}$ denotes the vector of nonzero loadings in column $j$ of $\mLambda^*$, and $\mB_j$ is defined in Step~6 of Algorithm~\ref{alg:uglt_pcgs}. Derivations of the full conditional posterior distributions of Eq.~\eqref{eq:gig_plt} and Eq.~\eqref{eq:gig_uglt} are provided in Appendix~\ref{subsubsection:px_plt} and \ref{subsubsection:px_uglt}, respectively. 
Samples from the GIG distribution are obtained using the \texttt{GIGrvg} package
in R \citep{GIG}.


\section{Simulation Studies}
\label{sec:simulations}

\subsection{General Setup}
\label{sec:setup}

We conduct three simulation studies to compare the non-sparse PLT, sparse PLT,
and sparse UGLT models under different data-generating conditions.
Simulation~\ref{sec:sim1} evaluates the post-processing procedure for recovering
the number of active factors when the sparse models are fitted with an
over-specified number of factors.
Simulation~\ref{sec:sim2} examines the behavior of the sparse PLT and UGLT models
when the true loading matrix has a general, non-triangular structure.
Simulation~\ref{sec:sim3} investigates the effect of noisy (irrelevant) variables,
represented by zero rows of the loading matrix, on the recovery of the factor
structure.

Across the simulation studies, we use the weakly informative prior
hyperparameters
$a_\sigma=b_\sigma=a_\theta=b_\theta=1.5$,
$a_\tau=b_\tau=2$, and $c_0=1$, except that $b_\sigma=0.75$ for the non-sparse PLT model.
In all simulation studies, each sampler includes the parameter expansion step described in Section~\ref{sec:px}; its effect on sampling efficiency is assessed in Section~\ref{sec:realdata_px}.
Each simulation setting is replicated over 50 independently generated datasets,
and model performance is summarized across these replicates.
For each setting, MCMC convergence was assessed for the first replicate using
trace and autocorrelation plots of
$$T = \operatorname{tr}(\mLambda\mLambda^\top+\mSigma).$$
For Simulation~\ref{sec:sim1}, we additionally examined the trace and
autocorrelation plots of the number of active factors $r$.

\subsubsection{Performance metrics}
\label{sec:metrics}

We assess model performance using three measures: the continuous ranked
probability score (CRPS), goodness-of-fit (GoF), and noise ratio error.

\textit{CRPS.}
The continuous ranked probability score (CRPS) \citep{gneiting2007strictly}
measures the discrepancy between a predictive cumulative distribution function
$F$ and an observed value $y$:
\begin{equation}\label{eq:crps}
	\operatorname{CRPS}(F,y)
	=
	\int_{-\infty}^{\infty}
	\left(F(x)-\mathbf{1}\{x\geq y\}\right)^2\,dx.
\end{equation}
We compute CRPS element-wise for the loadings, treating the true loading
$\lambda_{kj}$ as the reference value and its posterior draws as the
corresponding posterior distribution, and average the resulting scores over
the loading matrix. Lower values indicate better recovery of the loadings.\\

\textit{Goodness-of-fit (GoF).}
To assess how well the fitted model reproduces the data-generating mechanism, we generate $S=20$ datasets from the true model and from the fitted model and compute
\begin{equation}\label{eq:gof}
	\operatorname{GoF}
	=
	\frac{1}{NSv}
	\sum_{s=1}^{S}\sum_{i=1}^{N}
	\left\|
	\vy_{i}^{(s)}
	-
	\hat{\vy}_{i}^{(s)}
	\right\|^2,
\end{equation}
where $\vy_{i}^{(s)} \sim \mathcal{N}_v(\mLambda\vf_i, \mSigma)$ is generated from the true parameters and $\hat{\vy}_{i}^{(s)} \sim \mathcal{N}_v(\hat{\mLambda}\hat{\vf}_i, \hat{\mSigma})$ from their point estimates, namely the posterior means for the non-sparse PLT model and the estimates based on $\hat{\delta}$ for the sparse models (Section~\ref{sec:uglt_sampler}). Lower GoF values indicate closer agreement between data generated under the fitted and true models.

\textit{Noise ratio error.}
We define the noise ratio as the proportion of total variance attributable to
the factor structure:
\begin{equation}\label{eq:noise_ratio}
\text{Noise Ratio}(\mLambda, \mSigma) =
\frac{\operatorname{tr}(\mLambda\mLambda^\top)}{\operatorname{tr}(\mLambda\mLambda^\top + \mSigma)}.
\end{equation}
We assess recovery of this proportion using the absolute difference between
the true noise ratio and its estimated value, where the total estimated
variance is represented by the sample covariance $\hat{\Omega}$ of $\mathbf{Y}$:
\begin{equation}\label{eq:noise_error}
\text{Noise Error} =
\left|
\frac{\operatorname{tr}(\mLambda\mLambda^\top)}{\operatorname{tr}(\mLambda\mLambda^\top + \mSigma)}
-
\frac{\operatorname{tr}(\mLambda_{\mathrm{est}}\mLambda_{\mathrm{est}}^\top)}
{\operatorname{tr}(\hat\Omega)}
\right|.
\end{equation}
Lower values indicate more accurate recovery of the proportion of total
variance attributable to the factor structure.

\subsection{Simulation 1: Recovering the Number of Factors}
\label{sec:sim1}

\subsubsection{Setup}

The goal of this simulation is to evaluate the post-processing procedure for
recovering the number of active factors when the fitted model is overspecified.
We generate data with $r_0=10$ factors, $N=60$ observations, and $v=180$ variables, and fit the sparse PLT and sparse UGLT models with $q=13$ factors, so that three of the fitted factors are redundant.

We consider two data-generating structures for the loading matrix. Under the
UGLT structure, the pivot rows are sampled uniformly without replacement from
$\{1,\ldots,v-3\}$, whereas under the PLT structure, the pivots are fixed to the
diagonal. In both cases, the idiosyncratic variances and column shrinkage
parameters $\boldsymbol{\theta}$ are set to 1. For each unconstrained index
$(k,j)$ below the pivot of column $j$, the loading is generated according to
\begin{equation}\label{eq:sparse_lambda_sim}
	\lambda_{kj} \sim
	\frac{j}{2r_0+1}\Delta_0
	+
	\left(1-\frac{j}{2r_0+1}\right)\mathcal{N}(0,1),
\end{equation}
so that the probability of a zero loading increases with the column index.
The signs of the loading columns are adjusted so that all pivot loadings are
positive.

For each data-generating structure, we simulate 50 independent datasets.
The sparse PLT and sparse UGLT models are fitted to each dataset using
10\,000 MCMC draws, with the first 5000 discarded as burn-in and every fifth
subsequent draw retained. The post-processing procedure described in
Section~\ref{sec:spurious} is applied to each retained draw. For each replicate,
we then record the posterior mean and posterior mode of the number of active
factors $r$.

\subsubsection{Results}

\begin{table}[pos=htbp]
	\caption{Simulation 1: number of replicates (out of 50) corresponding to each
		posterior mode of the number of active factors $r$. The true number of
		factors is 10, and both models are fitted with 13 factors.}
	\centering
	\begin{tabular}{llcccc}
		\toprule
		Data structure & Model & \multicolumn{4}{c}{Posterior mode of $r$} \\
		& & 10 & 11 & 12 & 13 \\
		\midrule
		UGLT & Sparse PLT  & 0  & 0  & 0  & 50 \\
		& Sparse UGLT & 1  & 19 & 30 & 0  \\
		
		PLT  & Sparse PLT  & 0  & 0  & 0  & 50 \\
		 & Sparse UGLT & 0  & 20 & 30 & 0  \\
		\bottomrule
	\end{tabular}
	\label{tab:sim1_modal_r}
\end{table}

The results are summarized in Table~\ref{tab:sim1_modal_r}. Under both data-generating structures, the sparse PLT model has a posterior mode of $r=13$ in all 50 replicates, indicating that none of the three additional factors is removed as the modal outcome.

In contrast, the sparse UGLT model retains fewer active factors after post-processing. Under the UGLT data-generating structure, the posterior mode is $r=11$ in 19 replicates and $r=12$ in 30 replicates, while the true number of factors, $r=10$, is recovered in one replicate. Under the PLT data-generating structure, the posterior mode is $r=11$ in 20 replicates and $r=12$ in 30 replicates.

These results show that the sparse UGLT model removes more of the additional factors than the sparse PLT model under both data-generating structures. However, it still tends to overestimate the true number of factors.

\subsection{Simulation 2: General Loading Structure}
\label{sec:sim2}

\subsubsection{Setup}

The goal of this simulation is to compare the sparse PLT and sparse UGLT models
when the data are generated from a general loading matrix without an imposed
triangular structure. We generate data with $N=150$ observations, $q=10$
factors, and $v\in\{100,150,200\}$ variables. Each entry of the true loading
matrix is generated independently as $\lambda_{kj} \overset{\mathrm{iid}}{\sim} \mathcal{N}(0,1),$ with no structural zeros or designated pivot rows.

For each value of $v$, we simulate 50 independent datasets and fit the sparse
PLT and sparse UGLT models with the number of factors fixed at the true value,
$q=10$. Each model is fitted using 10\,000 MCMC draws, with the first 5000
discarded as burn-in and every fifth subsequent draw retained.

\subsubsection{Results}

\begin{table}[pos=htbp]
	\caption{Simulation 2: performance metrics averaged over 50 replicates for each
		value of number of observed variables ($v$). The true noise ratio is approximately 0.91 in all three settings.}
	\centering
	\begin{tabular}{llccc}
		\toprule
		$v$ & Model & GoF & CRPS & Noise Error \\
		\midrule
		100 & Sparse UGLT & 3.210 & 0.981 & 0.035 \\
		& Sparse PLT  & 3.795 & 0.950 & 0.027 \\
		150 & Sparse UGLT & 3.178 & 0.972 & 0.027 \\
		& Sparse PLT  & 3.620 & 0.967 & 0.032 \\
		200 & Sparse UGLT & 3.297 & 0.963 & 0.035 \\
		& Sparse PLT  & 3.406 & 0.952 & 0.033 \\
		\bottomrule
	\end{tabular}
	\label{tab:sim2_results}
\end{table}

Table~\ref{tab:sim2_results} summarizes the average performance of the sparse PLT and sparse UGLT models across 50 replicates for each number of observed variables ($v$).  The CRPS values are close to 1 for both models across all three settings, indicating difficulties in recovering the individual loadings. This suggests that when
the data are generated from a dense loading matrix without an imposed sparse
or triangular structure, neither the sparse PLT nor sparse UGLT model
adequately recovers the true loading matrix. The sparse UGLT model has lower
GoF values than the sparse PLT model, while the noise errors are similar
between the two models. Thus, neither model shows consistently better
performance across the three measures.

This simulation provides a baseline in which the data-generating mechanism
does not contain the sparsity assumed by the fitted models. In the next
simulation, we introduce irrelevant variables through zero rows of the loading
matrix to examine model performance when sparsity is present in the true
factor structure.

\subsection{Simulation 3: Noisy Variables}
\label{sec:sim3}

\subsubsection{Setup}
The goal of this simulation is to assess the effect of noisy variables on the
performance of the non-sparse PLT, sparse PLT, and sparse UGLT models. We
define an observed variable as noisy or irrelevant if it is unrelated to all
factors. Thus, if the $k$th variable is noisy, the $k$th row of the loading
matrix $\mLambda$ in Eq.~\eqref{eq:genfactmodel} is entirely zero.

We consider eight simulation settings defined by
$N \in \{100,150\}$ observations, $v \in \{220,320\}$ variables, and the
presence or absence of noisy variables. When noisy variables are present, the
last 40\% of the rows of $\mLambda$ are set to zero. In all settings, the number
of factors is fixed at $q=8$. Table~\ref{tab:sim3_settings} summarizes the
eight simulation settings.

\begin{table}[pos=htbp]
	\caption{Summary of the eight settings considered in Simulation 3. Each
		setting is replicated over 50 independently simulated datasets.}
	\centering
	\begin{tabular}{cccc}
		\hline
		\textbf{Setting} & \textbf{$N$} & \textbf{$v$} & \textbf{Noisy variables} \\
		\hline
		1 & 100 & 220 & No  \\
		2 & 100 & 220 & Yes (40\%) \\
		3 & 100 & 320 & No  \\
		4 & 100 & 320 & Yes (40\%) \\
		5 & 150 & 220 & No  \\
		6 & 150 & 220 & Yes (40\%) \\
		7 & 150 & 320 & No  \\
		8 & 150 & 320 & Yes (40\%) \\
		\hline
	\end{tabular}
	\label{tab:sim3_settings}
\end{table}

For rows that are not set to zero, the off-diagonal loadings are generated as
$\lambda_{kj}\sim\mathcal{N}(0,0.5)$ for $k\neq j$, while the diagonal
(pivot) loadings are generated as $\lambda_{jj}=|X|$, where
$X\sim\mathcal{N}(0,0.5)$. The idiosyncratic variances are set to
$\sigma_k^2=1$ for all $k$. For each setting, we simulate 50 independent
datasets and fit all three models with $q=8$ factors. Each model is fitted
using 7000 MCMC draws, with the first 2000 discarded as burn-in and every
second subsequent draw retained.

\subsubsection{Results}\label{sec:sim3_results}

\begin{table}[pos=htbp]
	\caption{Simulation 3: performance metrics averaged over 50 replicates, without
		noisy variables.}
	\centering
	\begin{tabular}{llccc}
		\hline
		\textbf{Setting} & \textbf{Model} & \textbf{GoF} & \textbf{CRPS} & \textbf{Noise Error} \\
		\hline
		$N=100$, $v=220$ & Non-sparse PLT & 3.189 & 0.435 & 0.119 \\
		& Sparse PLT     & 3.477 & 0.453 & 0.037 \\
		& Sparse UGLT    & 4.212 & 0.389 & 0.047 \\
		\hline
		$N=150$, $v=220$ & Non-sparse PLT & 3.174 & 0.429 & 0.130 \\
		& Sparse PLT     & 3.289 & 0.454 & 0.045 \\
		& Sparse UGLT    & 3.746 & 0.402 & 0.038 \\
		\hline
		$N=100$, $v=320$ & Non-sparse PLT & 3.038 & 0.445 & 0.120 \\
		& Sparse PLT     & 3.687 & 0.448 & 0.050 \\
		& Sparse UGLT    & 4.138 & 0.396 & 0.044 \\
		\hline
		$N=150$, $v=320$ & Non-sparse PLT & 2.894 & 0.483 & 0.109 \\
		& Sparse PLT     & 3.344 & 0.471 & 0.044 \\
		& Sparse UGLT    & 3.754 & 0.407 & 0.031 \\
		\hline
	\end{tabular}
	\label{tab:sim3_results_nonnoisy}
\end{table}

\begin{table}[pos=htbp]
	\caption{Simulation 3: performance metrics averaged over 50 replicates, with
		40\% noisy variables.}
	\centering
	\begin{tabular}{llccc}
		\hline
		\textbf{Setting} & \textbf{Model} & \textbf{GoF} & \textbf{CRPS} & \textbf{Noise Error} \\
		\hline
		$N=100$, $v=220$ & Non-sparse PLT & 2.802 & 0.289 & 0.205 \\
		& Sparse PLT     & 2.795 & 0.338 & 0.049 \\
		& Sparse UGLT    & 3.144 & 0.274 & 0.052 \\
		\hline
		$N=150$, $v=220$ & Non-sparse PLT & 2.669 & 0.287 & 0.196 \\
		& Sparse PLT     & 2.580 & 0.334 & 0.036 \\
		& Sparse UGLT    & 3.053 & 0.281 & 0.047 \\
		\hline
		$N=100$, $v=320$ & Non-sparse PLT & 2.683 & 0.315 & 0.385 \\
		& Sparse PLT     & 2.779 & 0.331 & 0.048 \\
		& Sparse UGLT    & 3.103 & 0.277 & 0.055 \\
		\hline
		$N=150$, $v=320$ & Non-sparse PLT & 2.603 & 0.315 & 0.364 \\
		& Sparse PLT     & 2.703 & 0.336 & 0.039 \\
		& Sparse UGLT    & 3.016 & 0.284 & 0.039 \\
		\hline
	\end{tabular}
	\label{tab:sim3_results_noisy}
\end{table}

Tables~\ref{tab:sim3_results_nonnoisy} and~\ref{tab:sim3_results_noisy}
show different patterns across the three
performance measures. In terms of GoF, the non-sparse PLT model generally has
the lowest values when no noisy variables are present, whereas the sparse PLT
model has similar or slightly lower values in some settings when noisy
variables are present. The sparse UGLT model has the highest GoF values across
all eight settings.

For CRPS, the sparse UGLT model has the lowest values across all settings,
both with and without noisy variables. The differences are relatively small
when no noisy variables are present but become more apparent when 40\% of the
variables are noisy. Thus, among the three models, the sparse UGLT model
provides the most accurate recovery of the individual loadings according to
CRPS under these simulation settings.

The largest differences among the models are observed for noise error. Without
noisy variables, both sparse models have substantially lower noise error than
the non-sparse PLT model. This difference becomes more pronounced when noisy
variables are introduced, particularly for $v=320$. In these settings, the
noise error for the non-sparse PLT model increases to 0.385 for $N=100$ and
0.364 for $N=150$, whereas the noise errors for both sparse models remain below
0.06. These results suggest that sparsity is particularly important for
recovering the proportion of total variance attributable to the factor
structure when irrelevant variables are present.

\subsubsection{Recovery of the Sparsity Structure}
\label{sec:sim3_delta}

\begin{figure}[pos=htbp]
	\centering
	\begin{subfigure}[b]{0.42\linewidth}
		\includegraphics[width=\linewidth]{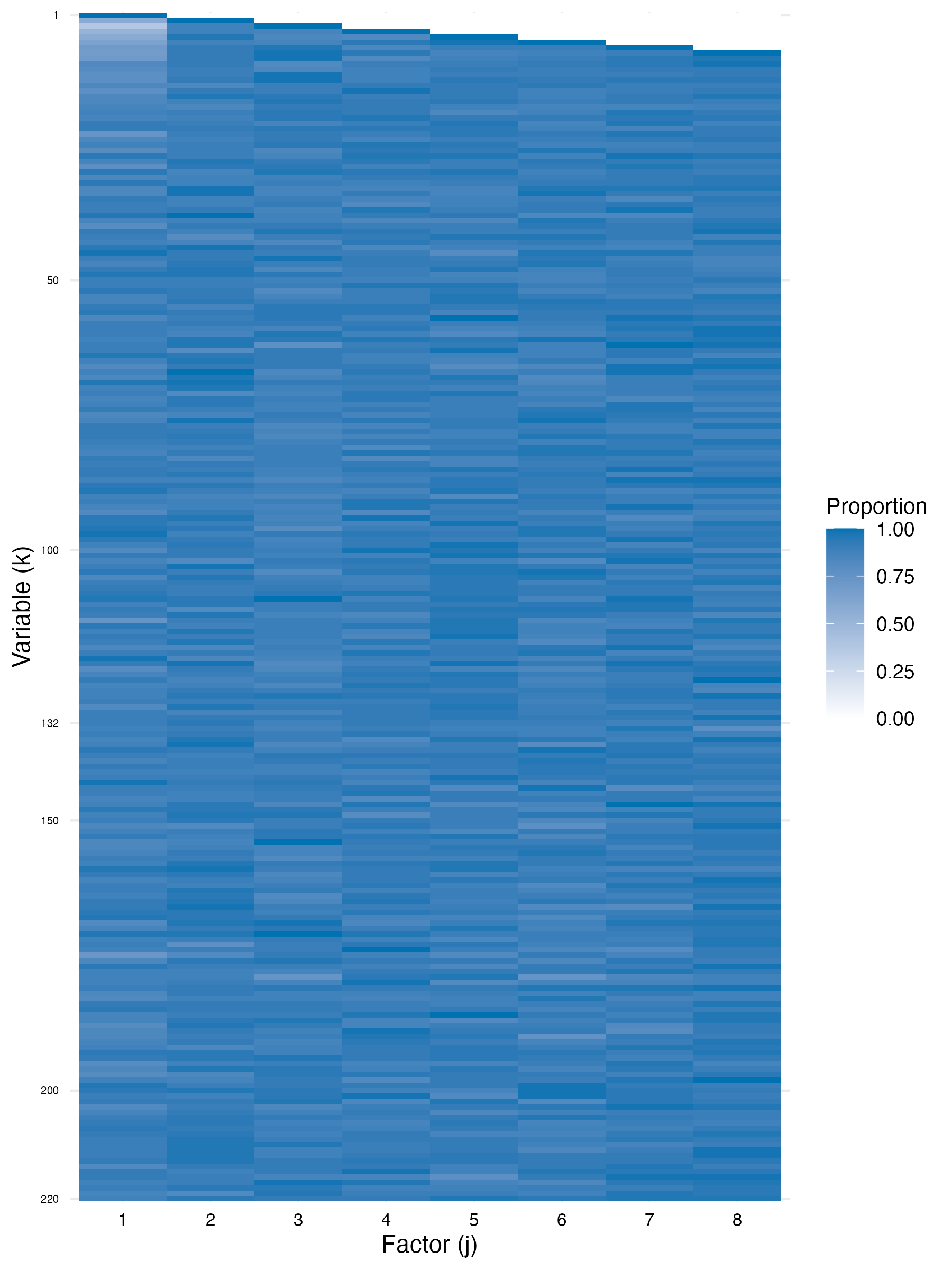}
		\caption{Sparse PLT, no noisy variables.}
	\end{subfigure}\hfill
	\begin{subfigure}[b]{0.42\linewidth}
		\includegraphics[width=\linewidth]{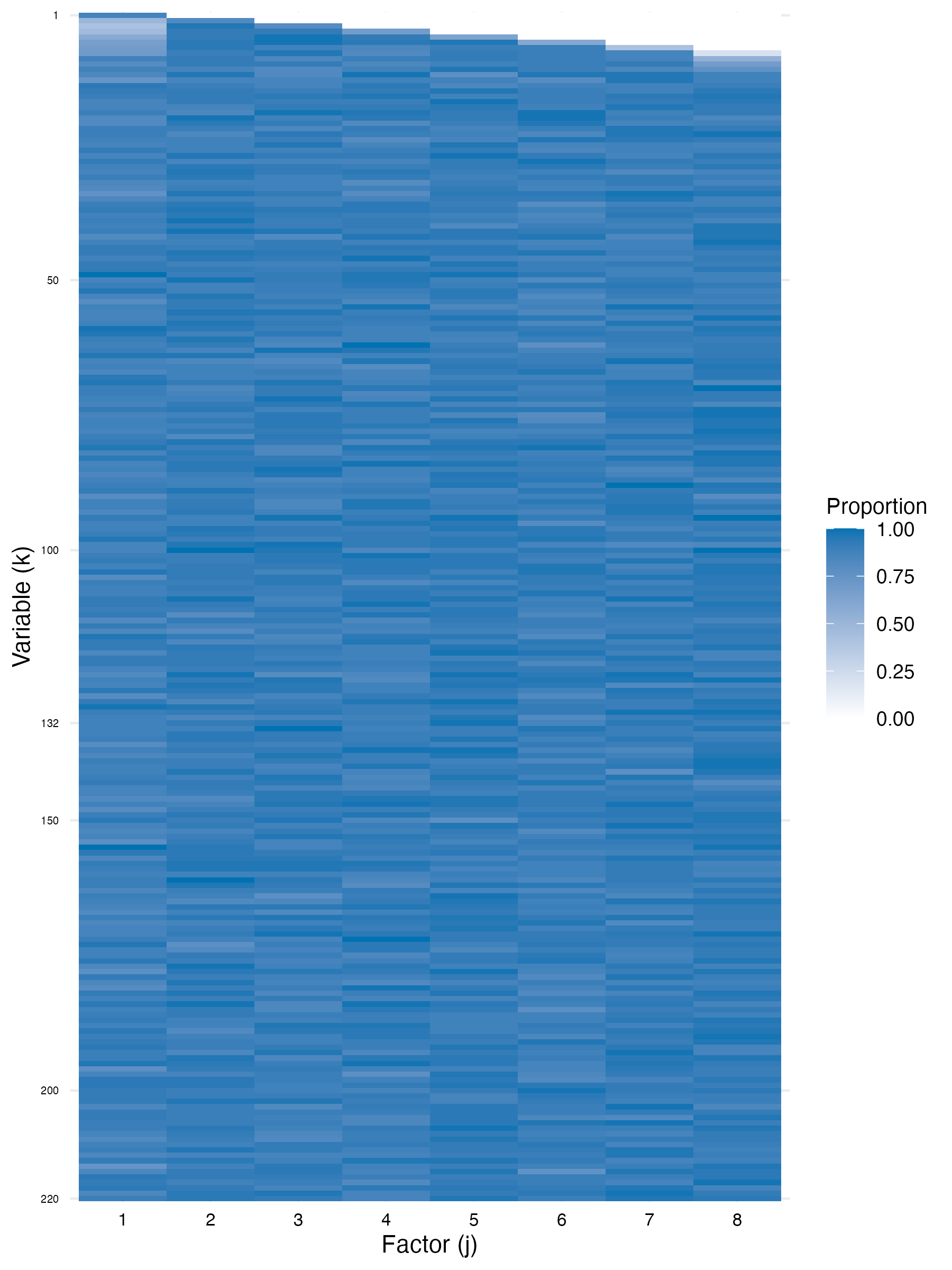}
		\caption{Sparse UGLT, no noisy variables.}
	\end{subfigure}
	
	\vspace{0.6em}
	\begin{subfigure}[b]{0.42\linewidth}
		\includegraphics[width=\linewidth]{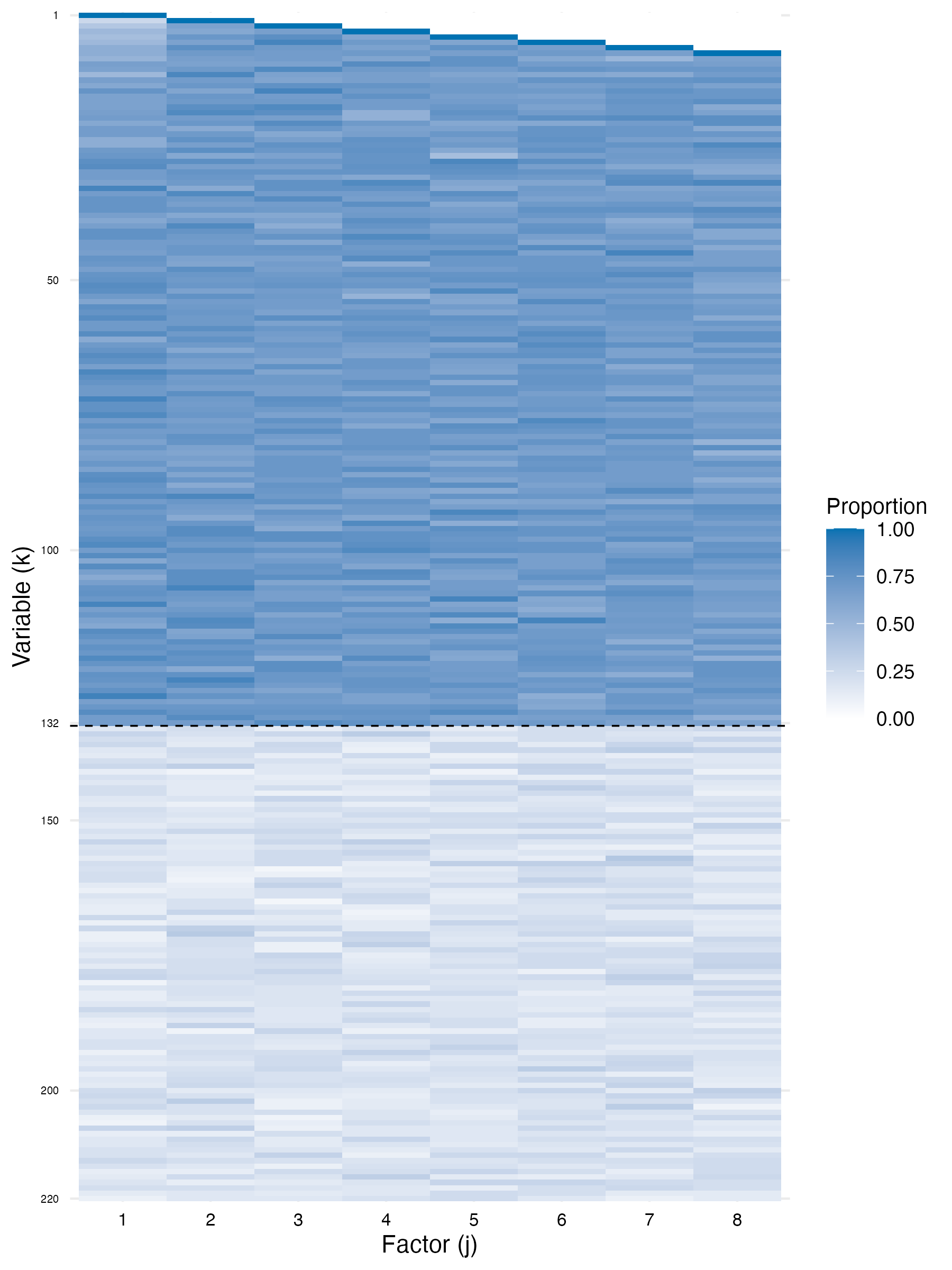}
		\caption{Sparse PLT, 40\% noisy variables.}
	\end{subfigure}\hfill
	\begin{subfigure}[b]{0.42\linewidth}
		\includegraphics[width=\linewidth]{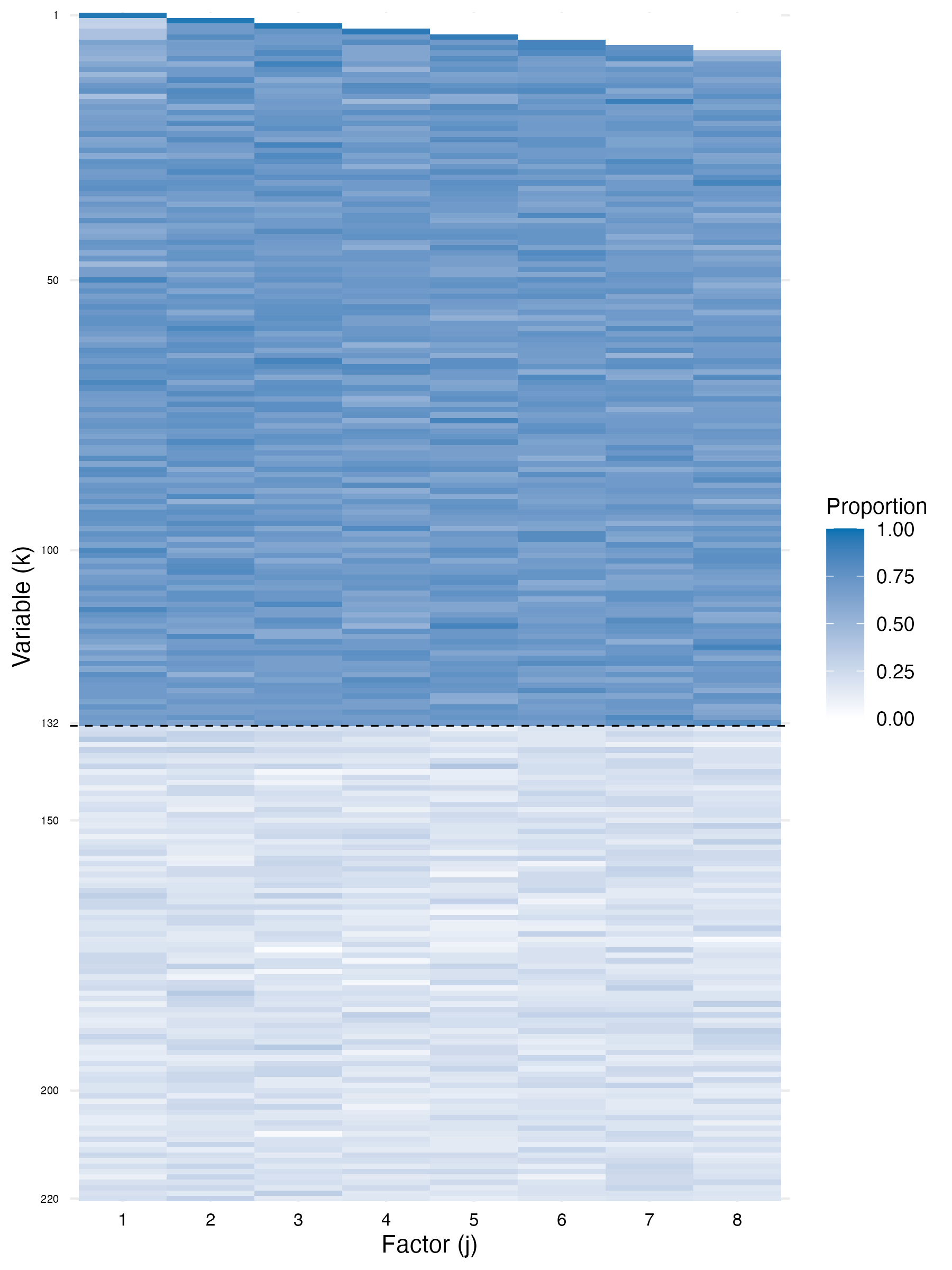}
		\caption{Sparse UGLT, 40\% noisy variables.}
	\end{subfigure}
	
	\caption{Replicate-averaged binary loading indicators $\bar{\delta}$
		for $N=100$ and $v=220$, with and without noisy variables.
		Each cell represents the proportion of 50 independently generated
		datasets in which the corresponding loading is estimated to be
		nonzero, with white corresponding to $0$ and dark blue to $1$.
		When 40\% of the variables are noisy, the last 40\% of rows
		($k>132$) are zero in the true loading matrix. The dashed line
		marks the boundary between relevant and noisy variables.}
	\label{fig:sim3_delta_main}
\end{figure}

To examine how the sparse models represent the loading structure in the
presence of noisy variables, we consider the binary loading indicators
$\delta_{kj}$ for the sparse PLT and sparse UGLT models. The indicators
reflect both the structural restrictions imposed by the PLT or UGLT
identification constraint and the sparsity induced through the
spike-and-slab prior. Figure~\ref{fig:sim3_delta_main} presents
replicate-averaged indicator heatmaps for settings 1 and 2
($N=100$, $v=220$), corresponding to the settings without and with 40\%
noisy variables, respectively. The remaining model-setting combinations
are presented in Appendix~\ref{app:delta_heatmaps}.

The heatmaps are constructed as follows. For each setting, the sparse PLT
and sparse UGLT models are fitted to each of the 50 independently generated
datasets. For each fitted model, we obtain $\hat{\delta}$ as the posterior
mode defined in Section~\ref{sec:uglt_sampler}. The resulting 50
replicate-specific binary matrices are then averaged element-wise,
producing a $v\times q$ matrix $\bar{\delta}$ with entries in $[0,1]$.
Thus, each cell represents the proportion of independently generated
datasets for which the corresponding loading is estimated to be nonzero.
Averaging across replicates allows us to assess the stability of the
recovered loading structure across independently generated datasets. The
non-sparse PLT model is not included because it does not contain the binary
loading indicators $\delta_{kj}$.

Figure~\ref{fig:sim3_delta_main} shows similar patterns for the sparse PLT
and sparse UGLT models. In the absence of noisy variables, nonzero loadings
are recovered throughout much of the loading matrix. When 40\% of the
variables are noisy, both models show substantially lower replicate-averaged
indicator values in the last 40\% of rows, corresponding to the zero rows
of the true loading matrix. The additional settings reported in
Appendix~\ref{app:delta_heatmaps} show a similar pattern. These results
indicate that both sparse models distinguish the irrelevant variables from
variables contributing to the factor structure with similar stability
across independently generated datasets. This is consistent with the
similar noise errors of the sparse PLT and sparse UGLT models observed in
Section~\ref{sec:sim3_results}.

\section{Real Data Application}
\label{sec:realdata}

We illustrate the three Bayesian factor models using the microbiome data
provided in the MOFA2 tutorial \citep{ArgelaguetHaak2020}. The full dataset contains bacterial, fungal, and viral measurements from 59 samples. Here, we consider the bacterial
component, consisting of 180 bacterial features measured across the 59
samples. The data provided by the tutorial have been processed, filtered,
normalized, and transformed using the centered log-ratio transformation.

We fit the non-sparse PLT, sparse PLT, and sparse UGLT models to the
bacterial data. For each model, we set the upper bound on the number of
factors to $q=10$, while allowing redundant factors to be removed through
the post-processing procedure described in Section~\ref{sec:spurious}.
Each model was run for 14,000 MCMC iterations, with the first 2,000
iterations discarded as burn-in and every seventh subsequent draw retained.
For the sparse PLT and sparse UGLT models, we set $a_\sigma=b_\sigma=1$, $a_\theta=b_\theta=1.5$, and $a_\tau=b_\tau=2$; for the non-sparse PLT model, we set $a_\sigma=1.5$, $b_\sigma=0.75$, and $c_0=1$. In all models, $a_\psi=b_\psi=1.5$.

\subsection{Model Comparison}

\begin{figure}[pos=htbp]
	\centering
	\includegraphics[width=0.85\linewidth]{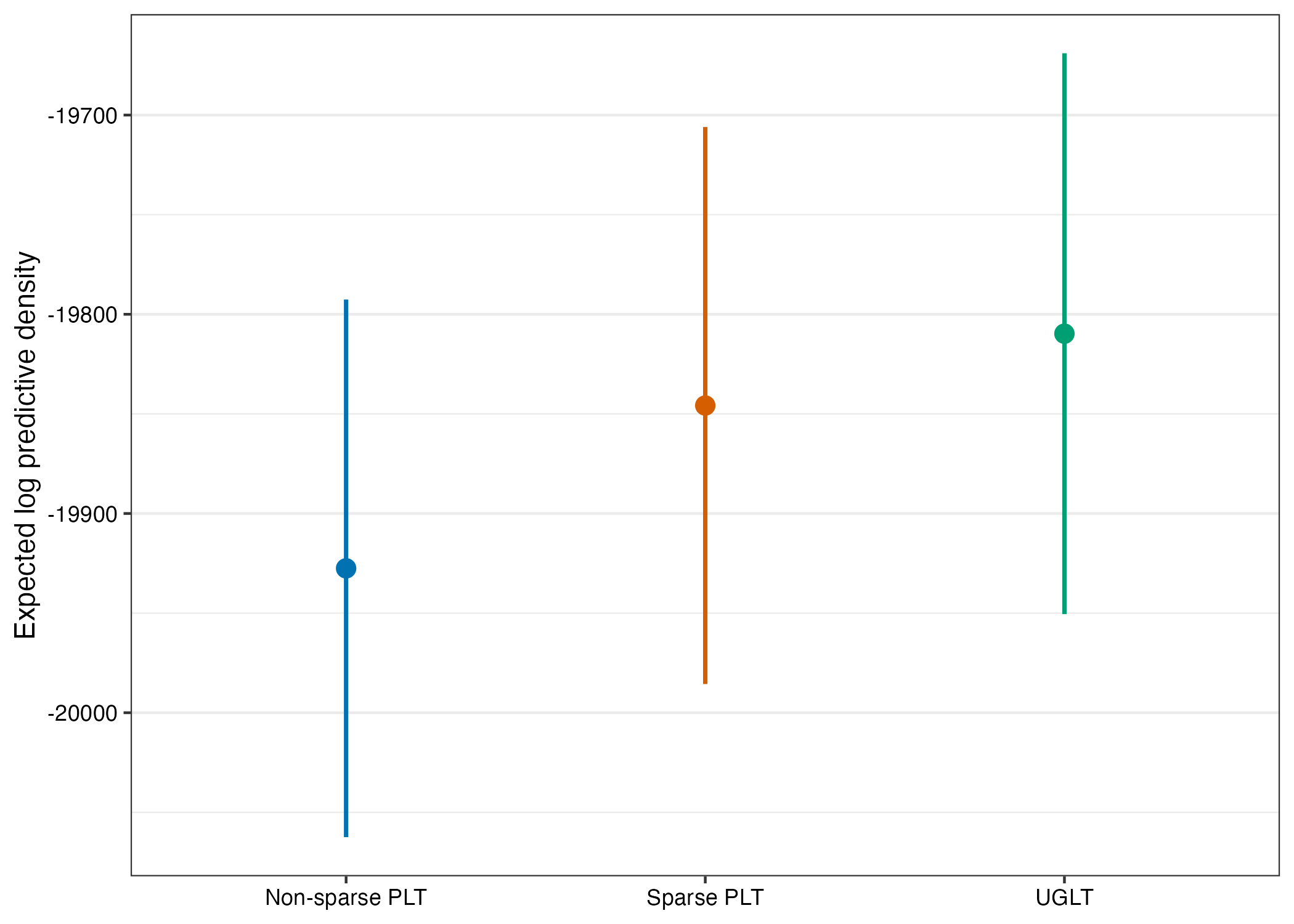}
	\caption{Pareto-smoothed importance sampling leave-one-out cross-validation (PSIS-LOO) expected log predictive density (ELPD) estimates for
		the three fitted factor models for the microbiome data. Points denote the estimated ELPD and vertical bars represent $\pm 1$ standard error. Larger values indicate
		better predictive performance.}
	\label{fig:realdata_elpd}
\end{figure}

We compare the three fitted models using Pareto-smoothed importance sampling
leave-one-out cross-validation (PSIS-LOO), implemented using the
\texttt{loo} package. Figure~\ref{fig:realdata_elpd} reports the estimated
expected log predictive density (ELPD) together with one-standard-error
intervals. Larger ELPD values indicate better out-of-sample predictive
performance.

The sparse UGLT model has the largest estimated ELPD, followed by the sparse
PLT model and then the non-sparse PLT model. Thus, the ordering of the point
estimates favors the sparse UGLT model. However, the uncertainty intervals
are relatively wide and overlap substantially. We therefore interpret this
result as evidence that the sparse UGLT model has the best estimated
predictive performance among the three models, rather than as evidence of a
large separation between the models.

\subsection{Estimated Loading Structure}
\label{sec:realdata_loadings}

\begin{figure}[pos=htbp]
	\centering
	\begin{subfigure}[b]{0.32\linewidth}
		\includegraphics[width=\linewidth]{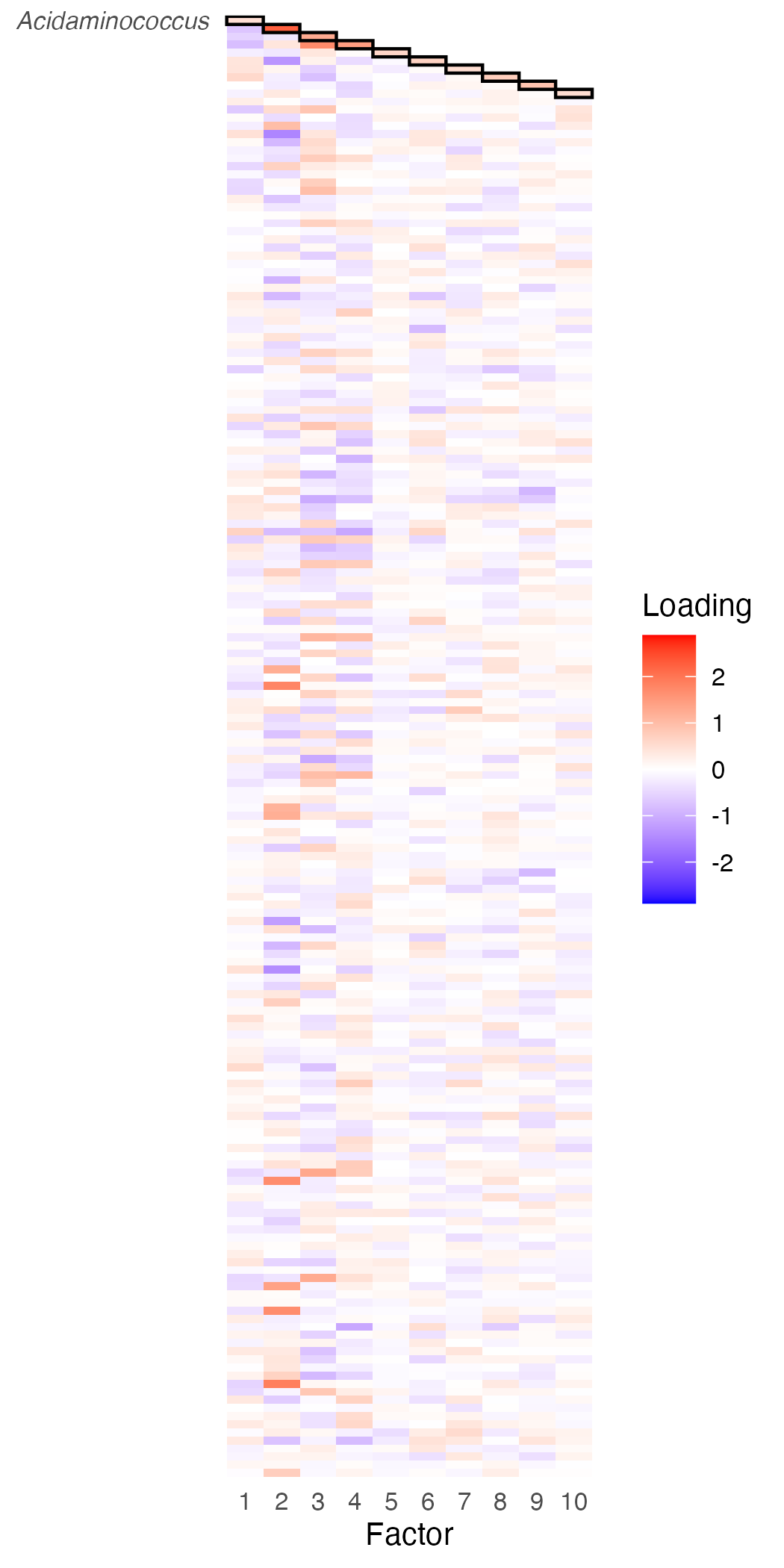}
		\caption{Non-sparse PLT.}
	\end{subfigure}\hfill
	\begin{subfigure}[b]{0.32\linewidth}
		\includegraphics[width=\linewidth]{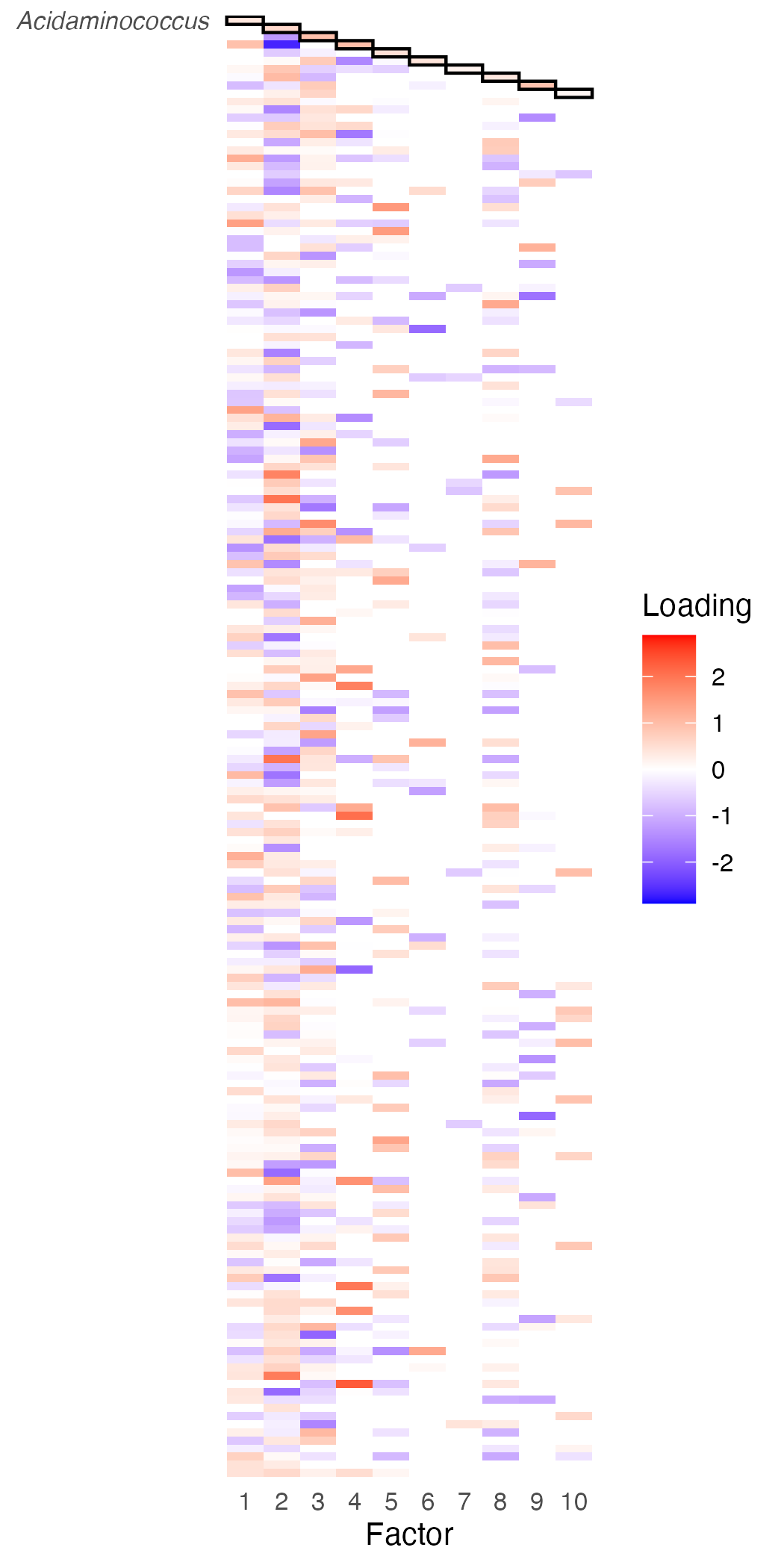}
		\caption{Sparse PLT.}
	\end{subfigure}\hfill
	\begin{subfigure}[b]{0.32\linewidth}
		\includegraphics[width=\linewidth]{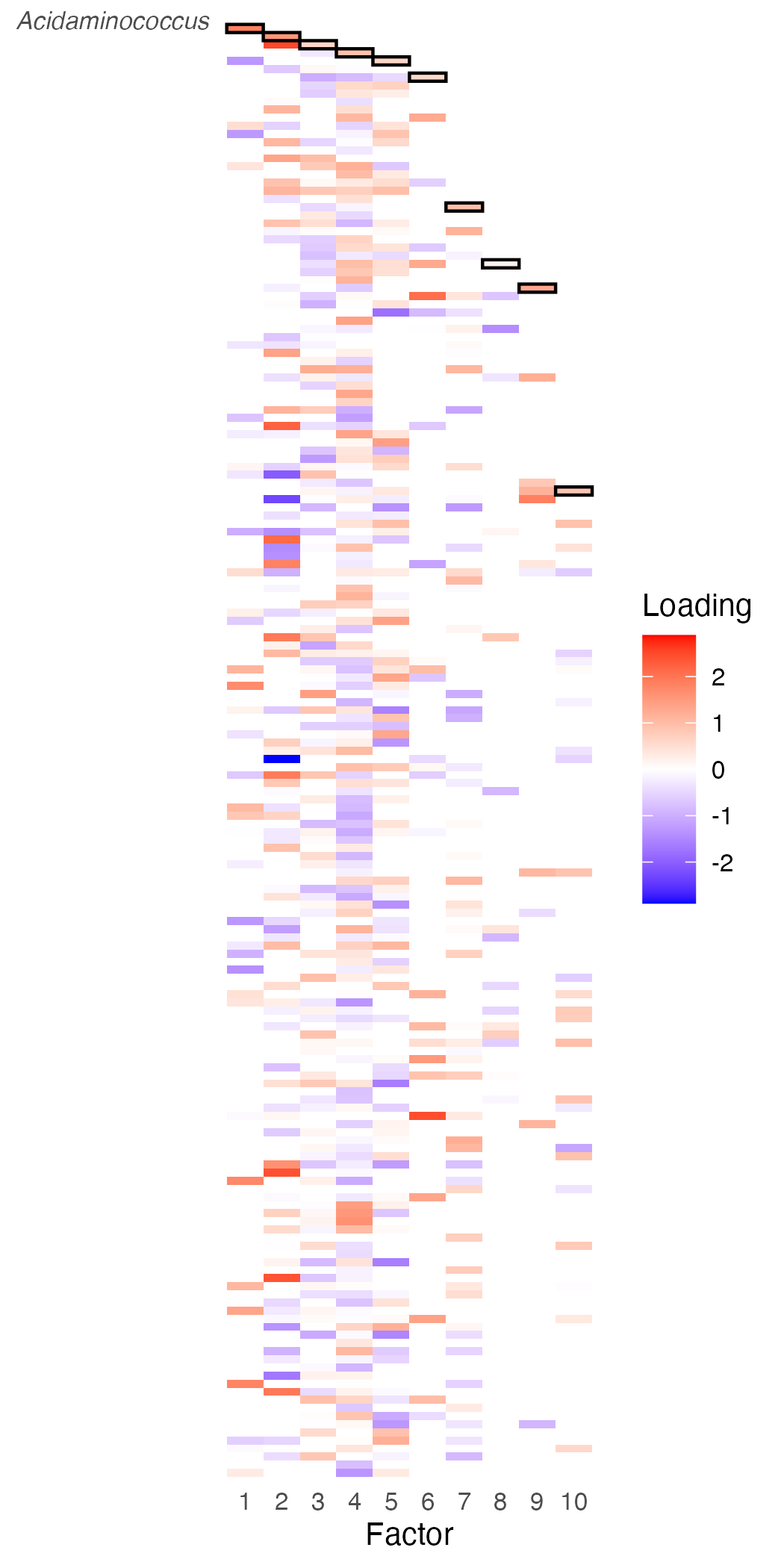}
		\caption{Sparse UGLT.}
	\end{subfigure}
	\caption{Heatmaps of the estimated factor loading matrices for the 180 bacterial features of the microbiome data under (a) the non-sparse PLT, (b) the sparse PLT and (c) the sparse UGLT models. Rows correspond to features in alphabetical order and columns to the $q=10$ factors. For the non-sparse PLT model, the estimate is the posterior mean; for the sparse PLT and sparse UGLT models, it is the estimate based on the posterior mode $\hat{\delta}$ at the modal number of active factors, $r=10$. Black outlines mark the pivot entries, which lie in the first $q$ rows under both PLT models but are not restricted to the first $q$ rows under the sparse UGLT model. \textit{Acidaminococcus}, the first feature in this ordering, is labelled. All panels share the same colour scale, with blue indicating negative and red positive loadings. White cells in the sparse models correspond to $\hat{\delta}_{kj}=0$, whereas white cells in the non-sparse PLT model correspond to loadings close to, but not exactly, zero.}
	\label{fig:realdata_lambda}
\end{figure}

Figure~\ref{fig:realdata_lambda} shows the estimated loading matrices for the three models, with the bacterial features in alphabetical order. Under both PLT models, the pivots are therefore fixed at the first $q=10$ features in this ordering. The non-sparse PLT model yields a dense loading matrix in which no feature has a zero row. Under the sparse PLT model, no feature has a zero row in $\hat{\delta}$, and none of the first $q$ features can have one, since each provides a pivot that is constrained to be nonzero. For example, \textit{Acidaminococcus}, the first feature in this ordering, has a single nonzero loading under the sparse PLT model, namely its pivot. Under the sparse UGLT model, the pivots lie in rows 2, 3, 4, 5, 6, 8, 24, 31, 34 and 59, and \textit{Acidaminococcus} has a zero row. The small number of irrelevant features is consistent with the preprocessing of these data, since the bacterial features had already been filtered before being provided in the MOFA2 tutorial \citep{ArgelaguetHaak2020}.

\subsection{Effect of Parameter Expansion on MCMC Sampling}
\label{sec:realdata_px}

We further examine the effect of the parameter expansion (PX) step on the
sampling efficiency of the sparse UGLT model. To isolate the effect of PX,
we fit the sparse UGLT model to the microbiome data with and without
parameter expansion and monitor the statistic $T$ used for assessing MCMC
mixing.

\begin{figure}[pos=htbp]
	\centering
	\begin{subfigure}[b]{0.48\linewidth}
		\includegraphics[width=\linewidth]{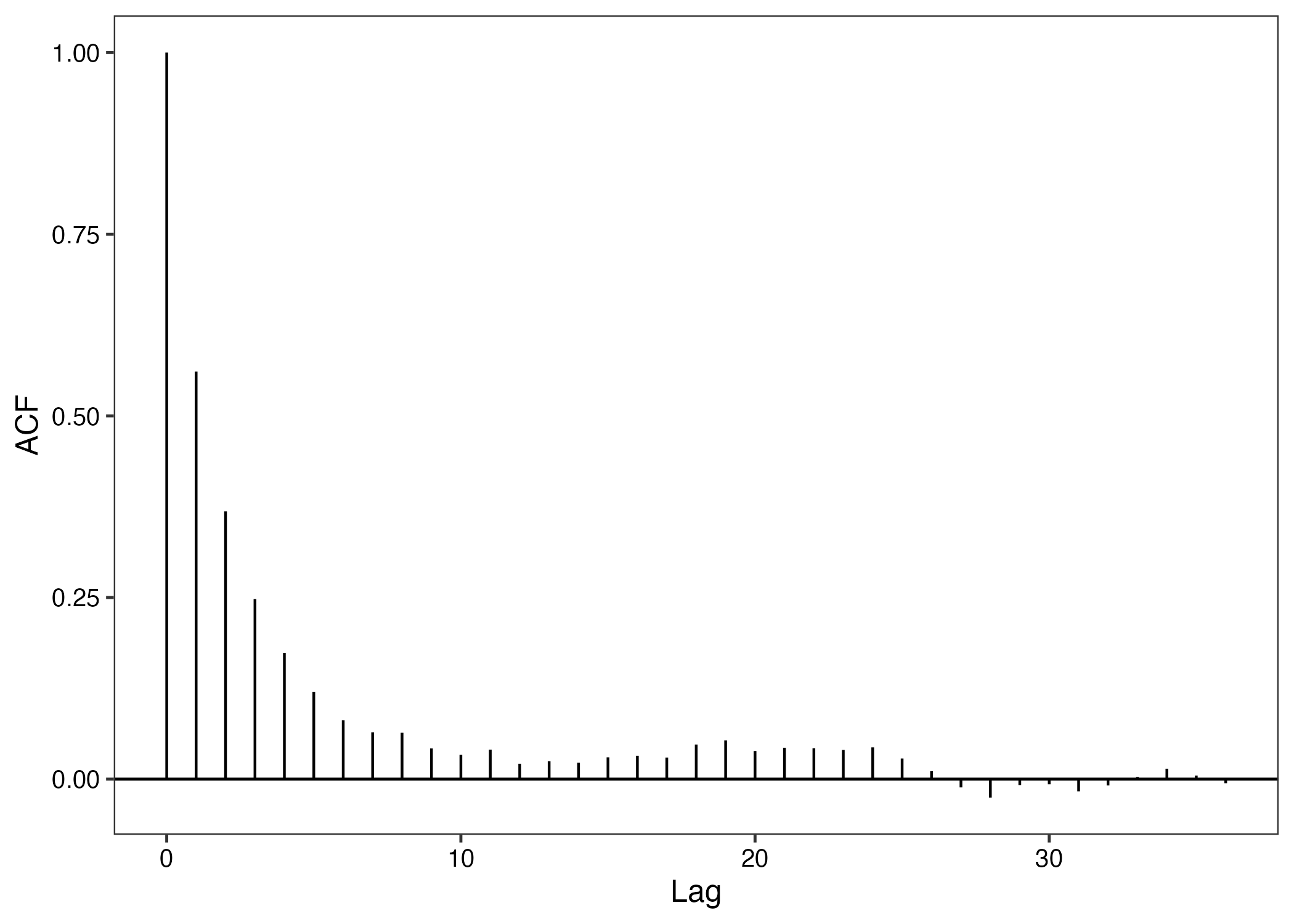}
		\caption{With PX.}
	\end{subfigure}\hfill
	\begin{subfigure}[b]{0.48\linewidth}
		\includegraphics[width=\linewidth]{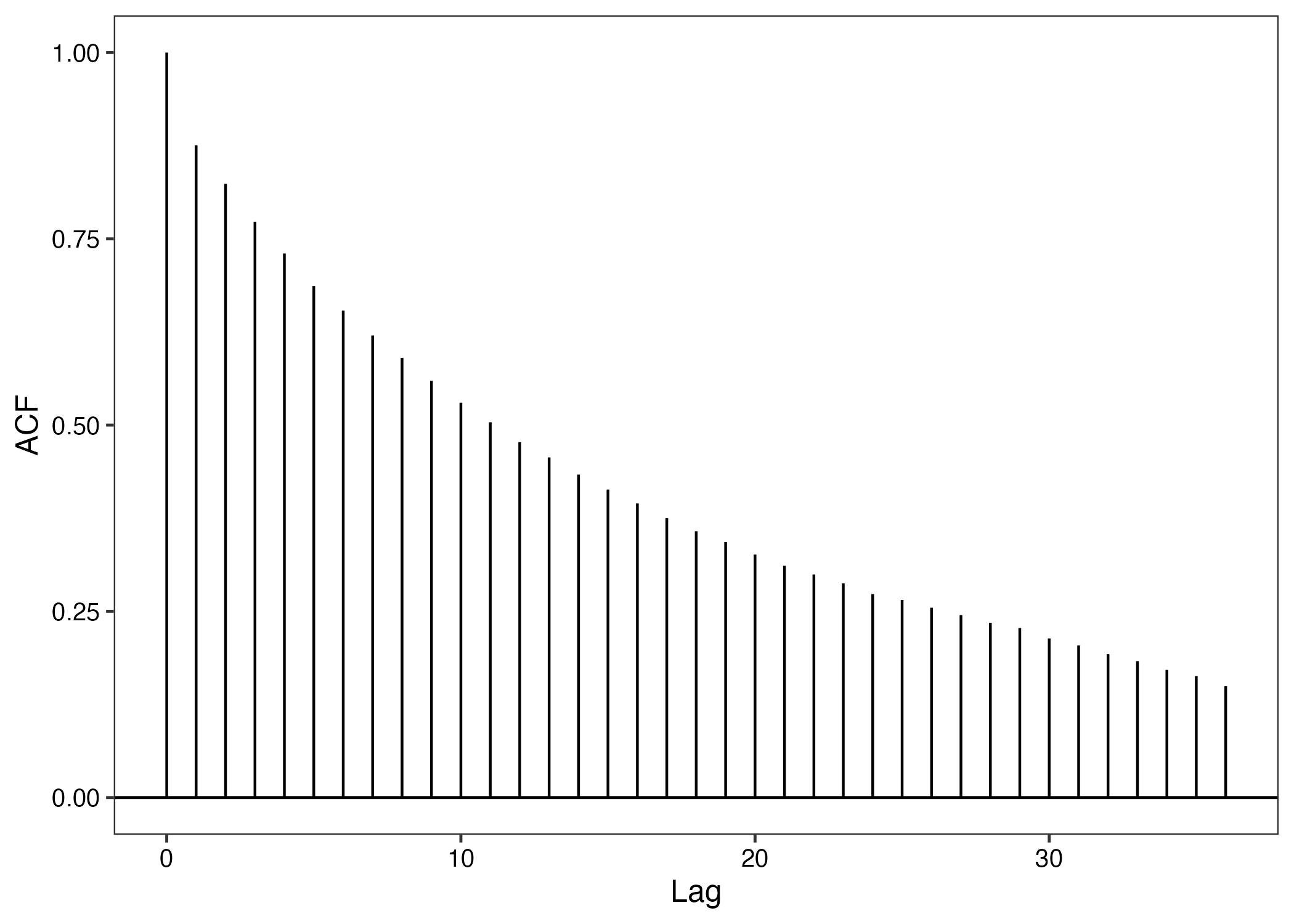}
		\caption{Without PX.}
	\end{subfigure}
	\caption{Autocorrelation functions of the monitored $T = \operatorname{tr}(\mLambda\mLambda^\top+\mSigma)$ statistic for
		the sparse UGLT model fitted with and without parameter expansion.}
	\label{fig:realdata_px_acf}
\end{figure}

Figure~\ref{fig:realdata_px_acf} compares the autocorrelation functions of
the $T$ statistic. Without PX, substantial positive autocorrelation persists
over the displayed lags, whereas the autocorrelation decreases much more
rapidly with PX, indicating improved MCMC mixing. 

\begin{table}[pos=htbp]
	\centering
	\caption{MCMC sampling efficiency for the sparse UGLT model fitted to
		the microbiome data with and without parameter expansion (PX).}
	\label{tab:realdata_px}
	\begin{tabular}{lrrr}
		\hline
		Method & Time (seconds) & ESS & ESS/second \\
		\hline
		With PX    & 137.8 & 960.5 & 6.97 \\
		Without PX & 141.9 & 121.6 & 0.86 \\
		\hline
	\end{tabular}
\end{table}

Table~\ref{tab:realdata_px} compares the computational time and effective
sample size (ESS) of the two implementations. The computational times are
similar, whereas the ESS increases substantially with PX. In particular,
the ESS per second increases from 0.86 without PX to 6.97 with PX,
corresponding to an approximately eight-fold improvement in sampling
efficiency per unit of computation time.


\section{Discussion}\label{sec:discussion}
This paper investigated how structural zeros and zeros induced by sparsity-inducing priors interact in Bayesian factor models, with particular attention to the presence of irrelevant observed variables. We compared a non-sparse PLT model, a sparse PLT model, and a sparse UGLT model across three simulation studies and a real-data application. To compare the three models under a common sampling scheme, we developed a GIG-based parameter expansion step that applies to all three samplers, and we applied the overfitting and post-processing strategy of \citet{fruhwirth2025sparse} to determine the number of active factors in the sparse models.

The simulation results highlight the importance of distinguishing structural zeros from zeros induced by sparsity-inducing priors. In Simulation 1, the sparse PLT model retained all 13 fitted factors in every replicate, whereas the sparse UGLT model removed more redundant factors, although it still tended to overestimate the number of active factors. This suggests that allowing the pivot locations to vary can provide greater flexibility when removing redundant factors, but exact recovery of the number of factors remains challenging. In Simulation 2, where the true loading matrix is dense, neither sparse model recovered the individual loadings well or consistently outperformed the other, illustrating that flexibility in pivot locations alone does not overcome a mismatch between the assumed sparse loading structure and the data-generating mechanism. In Simulation 3, with the number of factors fixed at its true value, both sparse models recovered the proportion of total variance attributable to the factors more accurately than the non-sparse PLT model and selected substantially fewer nonzero loadings for irrelevant variables, and the sparse UGLT model achieved the lowest CRPS, although the non-sparse PLT model generally achieved lower goodness-of-fit values. Thus, the main advantage of sparsity in these settings lies in separating factor-related variation from idiosyncratic variation and identifying irrelevant variables, rather than in improving every measure of fit.

In the microbiome application, the sparse UGLT model had the largest estimated ELPD, although the overlapping uncertainty intervals indicate that the differences among the models should be interpreted cautiously. The estimated loading matrices illustrated the role of the structural zeros: under both PLT models the first $q$ features, in alphabetical order, were constrained to provide the pivots, whereas the sparse UGLT model did not impose this restriction. For the sparse UGLT model, parameter expansion substantially reduced autocorrelation in the monitored total-variance statistic and increased the effective sample size per second by approximately a factor of eight.

Several limitations should be noted. Neither sparse model consistently recovered the true number of factors in Simulation 1, and in the microbiome application the modal number of active factors equalled the upper bound $q=10$, so these results do not provide an estimate of the number of factors. The simulations considered particular loading structures and proportions of irrelevant variables. 

Two extensions follow directly from this work. First, since the parameter expansion step requires only normal loading priors conditional on their scale parameters, it may be possible to combine it with alternative sparsity-inducing priors and to examine whether these improve recovery of the number of factors. Second, the interaction between structural constraints and sparsity-inducing priors could be examined in dynamic factor models, in which the latent factors evolve over time.

Overall, the results indicate that structural constraints and sparsity-inducing priors play distinct but interacting roles in Bayesian factor models. Flexible pivot locations can improve the removal of redundant factors, sparsity-inducing priors are valuable for representing loading structures that contain irrelevant variables, and a common parameter expansion step allows these models to be compared under the same sampling scheme while improving sampling efficiency. Together, these findings support the use of sparsity-inducing priors in structurally constrained BFMs when irrelevant variables are present, without recommending one structural constraint over the other.

\section*{Authors' Contribution}

Conceptualization, P.J. and S.B.; methodology, S.B. and P.J.; software, S.B. and P.J.; validation, S.B. and P.J.; formal analysis, S.B.; investigation, S.B. and P.J.; data curation, S.B.; visualization, S.B. and P.J.; resources, P.J.; writing---original draft preparation, S.B. and P.J.; writing---review and editing, P.J. and S.B.; supervision, P.J.; funding acquisition, P.J.

\section*{Code availability}
Code and saved results reproducing all simulations and the microbiome application are available at \url{https://github.com/PratheepaJ/BayesSFA}.

\section*{Declaration of competing interest}
The authors declare that they have no known competing financial interests or personal relationships that could have appeared to influence the work reported in this paper.

\section*{Declaration of generative AI and AI-assisted technologies in the manuscript preparation process}

During the preparation of this work the authors used Claude (Anthropic) to assist in converting the authors' R implementation of the samplers to C++ to improve computational speed, to check the accuracy of literature citations, to check the consistency of reported hyperparameters with the code, and to suggest edits to the wording of the manuscript. After using this tool/service, the authors reviewed and edited the content as needed and take full responsibility for the content of the published article.

\section*{Acknowledgements}
This work was funded by the Natural Sciences and Engineering Research Council of Canada (NSERC), Discovery Grant RGPIN-2022-05272 (Pratheepa Jeganathan). The funder had no role in the study design, analysis, interpretation, writing of the manuscript, or the decision to submit it for publication. This research was enabled in part by support provided by SHARCNET (sharcnet.ca) and the Digital Research Alliance of Canada (alliancecan.ca).

\newpage
\bibliographystyle{abbrvnat}
\bibliography{references}

\newpage
\appendix

\newpage

\section{Appendix}

\renewcommand{\thefigure}{A.\arabic{figure}}
\setcounter{figure}{0}

\subsection{Deriving conditional posterior distributions for non-sparse PLT model}\label{subsection:derive_pos_plt}

\subsubsection{Derivation for $p(\mF | \vsigma^2, \mLambda, \mY)$}

Conditional on $\mLambda$, $\vsigma^2$, and $\mY$,
the factor vectors $\vf_1,\ldots,\vf_N$ are independent.
Thus, each $\vf_i$ can be sampled from its full conditional
posterior distribution.  By Bayes' theorem,

\begin{equation}
	\begin{aligned}
		&p(\vf_i \mid \mLambda,\vsigma^2,\mY) \propto p\left( \vy_i \mid \vf_i,\mLambda,\vsigma^2 \right) p\left( \vf_i \right) \\
		&\propto \exp \left\{ -\frac{1}{2} \left( \vy_i-\mLambda\vf_i\right) ^{\top} \mSigma ^{-1} \left(\vy_i-\mLambda\vf_i \right)  \right\} \exp \left\{ -\frac{1}{2} \vf_i^\top\vf_i \right\}. \\ 
		\end{aligned}
\end{equation}

Taking logarithms and omitting terms that do not
depend on $\vf_i$, we obtain
\begin{equation}
	\begin{aligned}
		& \log p\left(\vf_i \mid \mLambda,\vsigma^2,\mY \right) \\
		& = -\frac{1}{2}
		(\vy_i-\mLambda\vf_i)^\top
		\mSigma^{-1}(\vy_i-\mLambda\vf_i)
		-\frac{1}{2}\vf_i^\top\vf_i+\mathrm{const}. \\
		&= -\frac{1}{2}\vy_i^\top\mSigma^{-1}\vy_i
		+ \vf_i^\top\mLambda^\top\mSigma^{-1}\vy_i -\frac{1}{2}(\mLambda\vf_i)^\top
		\mSigma^{-1}\mLambda\vf_i
		-\frac{1}{2}\vf_i^\top\vf_i+\mathrm{const}.\\
		&= - \frac{1}{2}\vf_i^\top\left(\mLambda^\top\mSigma^{-1}\mLambda+\mathbf{I}_q\right)\vf_i+\vf_i^\top\mLambda^\top\mSigma^{-1}\vy_i+\mathrm{const}.\\ 
		&= -\frac{1}{2} \vf_i ^{\top} \left( \mLambda ^{\top} \mSigma ^{-1} \mLambda + \mI_q \right) \vf_i + \frac{1}{2} \vf_i ^{\top} \left( \mLambda ^{\top} \mSigma ^{-1} \mLambda + \mI_q \right)\left( \mLambda ^{\top} \mSigma ^{-1} \mLambda + \mI_q \right) ^{-1} \\
		& \quad \mLambda ^{\top} \mSigma ^{-1}\vy_i + \frac{1}{2}\vy_i ^{\top} \mSigma ^{-1} \mLambda \left( \mLambda ^{\top} \mSigma ^{-1} \mLambda + \mI_q \right) ^{-1} \left( \mLambda ^{\top} \mSigma ^{-1} \mLambda + \mI_q \right)  \vf_i + \mathrm{const}. \\
		&= -\frac{1}{2} \left( \vf_i -  \left( \mLambda ^{\top} \mSigma ^{-1} \mLambda + \mI_q \right) ^{-1} \mLambda ^{\top} \mSigma ^{-1} \vy_i \right)^\top \left( \mLambda ^{\top} \mSigma ^{-1} \mLambda + \mI_q \right)\\ 
		& \quad \left( \vf_i -  \left( \mLambda ^{\top} \mSigma ^{-1} \mLambda + \mI_q \right) ^{-1} \mLambda ^{\top} \mSigma ^{-1} \vy_i \right)+\mathrm{const}.  \\
		& \implies p\left(\vf_i \mid \mLambda,\vsigma^2,\mY \right)
		\propto 
		\exp\Bigg\{
		- \frac{1}{2}
		\left( 
		\vf_i - \left( \mLambda^{\top} \mSigma^{-1} \mLambda + \mI_q \right)^{-1} 
		\mLambda^{\top} \mSigma^{-1} \vy_i 
		\right)^\top \\
		&\qquad \times
		\left( \mLambda^{\top} \mSigma^{-1} \mLambda + \mI_q \right)
		\left(\vf_i - \left( \mLambda^{\top} \mSigma^{-1} \mLambda + \mI_q \right)^{-1} 
		\mLambda^{\top} \mSigma^{-1} \vy_i 
		\right)
		\Bigg\}. \label{eq:factor_plt_kernel}
	\end{aligned}
\end{equation}
Recognizing the last line in Eq.~\eqref{eq:factor_plt_kernel} is the kernel of the density of a multivariate normal distribution, we find that
\begin{equation}
	\vf_i \mid \mLambda,\vsigma^2,\mY \sim \mathcal{N}_q \left(\left( \mLambda ^{\top} \mSigma ^{-1} \mLambda + \mI_q \right) ^{-1} \mLambda ^{\top} \mSigma ^{-1} \vy_i,  \left(\left( \mLambda ^{\top} \mSigma ^{-1} \mLambda + \mI_q \right) ^{-1}\right)\right).
\end{equation}

\subsubsection{Derivation for $p(\mLambda \mid \mY, \mF, \vsigma^2)$} \label{subsec:plt_lambda}

Writing Eq.~\eqref{eq:genfactmodel} for all $N$ observations in matrix form gives
\begin{equation}
	\mY = \mLambda \mF + \mE.
\end{equation}

Writing this row-wise yields
\begin{equation} \label{eq:gen_row_mod}
	\tilde{\vy}_k = \mF^\top \Lambda_k + \tilde{\ve}_k,
\end{equation}
where
\begin{itemize}
	\item $\tilde{\vy}_k$ is an $N \times 1$ vector containing the entries of the $k$th row of $\mY$,
	\item $\Lambda_k$ is a $q \times 1$ vector containing the entries of the $k$th row of $\mLambda$,
	\item $\tilde{\ve}_k$ is an $N \times 1$ vector containing the entries of the $k$th row of $\mE$. Since $\ve_i \sim \mathcal{N}_v(0,\mSigma)$ independently for $i=1,\ldots,N$, it follows that $\tilde{\ve}_k \sim \mathcal{N}_N(0,\sigma_k^2\mI_N)$.
	\end{itemize}
This row-wise representation allows us to derive the full conditional posterior of $\mLambda$ row by row.

Since $\mLambda$ has a PLT structure, Eq.~\eqref{eq:gen_row_mod} reduces to
\begin{equation} \label{eq:red_row_mod}
	\tilde{\vy}_k = \mF^k\tilde{\Lambda}_k+\tilde{\ve}_k,
\end{equation} 
where $\tilde{\Lambda}_k$ is a vector containing the nonzero entries of the $k$th row of $\mLambda$. Under the PLT structure, these are the first $\min(k,q)$ entries of that row. Correspondingly, $\mF^k$ is an $N\times\min(k,q)$ matrix formed by the first $\min(k,q)$ columns of $\mF^\top$. As a result,
\begin{equation}\label{eq:row_wise_plt}
\tilde{\vy}_k\mid\mF,\Lambda_k,\sigma_k^2 \sim \mathcal{N}_{N}\left(\mF^k\tilde{\Lambda}_k,\sigma_k^2\mI_N\right).
\end{equation} 
Moreover, since $\lambda_{kj}\overset{\mathrm{iid}}{\sim}\mathcal{N}(0,c_0)$,
\begin{equation}
	\tilde{\Lambda}_k \sim \mathcal{N}_{\min(k,q)}
	\left(0,c_0\mI_{\min(k,q)}\right).
\end{equation}
Thus, the conditional posterior for the nonzero loadings can be obtained as follows:
\begin{equation}
	\begin{aligned}
		&p\left(\tilde{\Lambda}_k\mid\mY,\mF,\vsigma^2\right)=p\left(\tilde{\Lambda}_k\mid\tilde{\vy}_k,\mF^k,\sigma_k^2\right)\\
		 &\propto p\left(\tilde{\vy}_k\mid\mF^k,\sigma_k^2,\tilde{\Lambda}_k\right)p\left(\tilde{\Lambda}_k\right)\quad\text{by Bayes' theorem}\\
		&\propto  \exp\left\{-\frac{1}{2}\left(\tilde{\vy}_k-\mF^k\tilde{\Lambda}_k\right)^\top(\sigma_k^2)^{-1}\left(\tilde{\vy}_k-\mF^k\tilde{\Lambda}_k\right)\right\} \exp\left\{-\frac{1}{2}\tilde{\Lambda}_k^\top c_0^{-1}\tilde{\Lambda}_k\right\}.\\
	\end{aligned}
\end{equation}
Then,
\begin{equation}
	\begin{aligned}
		&\log p\left(\tilde{\Lambda}_k\mid\mY,\mF,\vsigma^2\right)=-\frac{1}{2}\left(\tilde{\vy}_k-\mF^k\tilde{\Lambda}_k\right)^\top(\sigma_k^2)^{-1}\left(\tilde{\vy}_k-\mF^k\tilde{\Lambda}_k\right) -\frac{1}{2}\tilde{\Lambda}_k^\top c_0^{-1}\tilde{\Lambda}_k+\mathrm{const}.\\
		&=-\frac{1}{2}\tilde{\vy}_k^\top(\sigma_k^2)^{-1}\tilde{\vy}_k+\tilde{\Lambda}_k^\top(\mF^k)^\top(\sigma_k^2)^{-1}\tilde{\vy}_k-\frac{1}{2}\tilde{\Lambda}_k^\top(\mF^k)^\top(\sigma_k^2)^{-1}\mF^k\tilde{\Lambda}_k-\frac{1}{2}\tilde{\Lambda}_k^\top c_0^{-1}\tilde{\Lambda}_k+\mathrm{const}.\\
		&=-\frac{1}{2}\tilde{\Lambda}_k^\top\left((\mF^k)^\top(\sigma_k^2)^{-1}\mF^k+c_0^{-1}\mI_{\min(k,q)}\right)\tilde{\Lambda}_k+\tilde{\Lambda}_k^\top(\mF^k)^\top\tilde{\vy}_k(\sigma_k^2)^{-1}+\mathrm{const}.
	\end{aligned}
\end{equation}
Now let
\begin{equation}
	\Xi_k:= (\sigma_k^2)^{-1}(\mF^k)^\top\mF^k+c_0^{-1}\mI_{\min(k,q)}.
\end{equation}
Then, the log posterior of the nonzero loadings is
\begin{equation}
	\begin{aligned}
		&\log p\left(\tilde{\Lambda}_k\mid\tilde{\vy}_k,\sigma_k^2,\mF^k\right)\\
		&=-\frac{1}{2}\tilde{\Lambda}_k^\top\Xi_k\tilde{\Lambda}_k+\frac{1}{2}(\sigma_k^2)^{-1}\tilde{\Lambda}_k^\top\Xi_k\Xi_k^{-1}(\mF^k)^\top\tilde{\vy}_k +\frac{1}{2}(\sigma_k^2)^{-1}\tilde{\vy}_k^\top\mF^k\Xi_k^{-1}\Xi_k\tilde{\Lambda}_k+\mathrm{const}.\\
		&=-\frac{1}{2}\tilde{\Lambda}_k^\top\Xi_k\tilde{\Lambda}_k+\frac{1}{2}(\sigma_k^2)^{-1}\tilde{\Lambda}_k^\top\Xi_k\Xi_k^{-1}(\mF^k)^\top\tilde{\vy}_k+\frac{1}{2}(\sigma_k^2)^{-1}\tilde{\vy}_k^\top\mF^k\Xi_k^{-1}\Xi_k\tilde{\Lambda}_k-\frac{1}{2}(\sigma_k^2)^{-2}\tilde{\vy}_k^\top\mF^k\Xi_k^{-1}(\mF^k)^\top\tilde{\vy}_k+\mathrm{const}.\label{eq:log_lambda_plt}
	\end{aligned}
\end{equation}
To complete the square, we subtract $\frac{1}{2}(\sigma_k^2)^{-2}\tilde{\vy}_k^\top\mF^k\Xi_k^{-1}(\mF^k)^\top\tilde{\vy}_k$ and absorb the corresponding positive term into the constant. 
Define
\begin{equation}\label{eq_def:zeta_plt}
	\zeta_k:=\Xi_k^{-1}(\sigma_k^2)^{-1}(\mF^k)^\top\tilde{\vy}_k.
\end{equation}
Substituting the definition of $\zeta_k$ in Eq.~\eqref{eq_def:zeta_plt} into Eq.~\eqref{eq:log_lambda_plt} gives
\begin{equation}
	\log p\left(\tilde{\Lambda}_k\mid\tilde{\vy}_k,\sigma_k^2,\mF^k\right)=-\frac{1}{2}\tilde{\Lambda}_k^\top\Xi_k\tilde{\Lambda}_k+\frac{1}{2}\tilde{\Lambda}_k^\top\Xi_k\zeta_k+\frac{1}{2}\zeta_k^\top\Xi_k\tilde{\Lambda}_k-\frac{1}{2}\zeta_k^\top\Xi_k\zeta_k+\mathrm{const}.
\end{equation}
Finally,
\begin{equation}
	p\left(\tilde{\Lambda}_k\mid\tilde{\vy}_k,\sigma_k^2,\mF^k\right)
	\propto\exp\left\{-\frac{1}{2}\left(\tilde{\Lambda}_k-\zeta_k\right)^\top\Xi_k\left(\tilde{\Lambda}_k-\zeta_k\right)\right\}.
\end{equation}
We conclude that $\tilde{\Lambda}_k\mid\tilde{\vy}_k,\sigma_k^2,\mF^k\sim\mathcal{N}_{\min(k,q)}(\zeta_k,\Xi_k^{-1})$.

\subsubsection{Derivation for $p(\vsigma^2 | \mY, \mF, \mLambda)$}

Recall from Eq.~\eqref{eq:row_wise_plt} that
\begin{equation}
	\tilde{\vy}_k\mid\vsigma^2,\mF,\mLambda
	\sim\mathcal{N}_N\left(\mF^k\tilde{\Lambda}_k,\sigma_k^2\mI_N\right).
\end{equation}
Note that $\sigma_1^2,\ldots,\sigma_v^2$ are assumed to be independent a priori, and conditional on $\mF$ and $\mLambda$, $\tilde{\vy}_k$ depends only on $\sigma_k^2$. Thus, the conditional posterior factorizes as
\begin{equation}
	p(\vsigma^2\mid\mY,\mF,\mLambda)
	=\prod_{k=1}^v p(\sigma_k^2\mid\mY,\mF,\mLambda).
\end{equation}
Therefore, we sample each $\sigma_k^2$ independently from its full conditional posterior. Recall that the prior is
\begin{equation}
	\sigma_k^2\sim\mathcal{G}^{-1}(a_\sigma,b_\sigma),
	\qquad k=1,\ldots,v.
\end{equation}
We derive $p(\sigma_k^2\mid\mLambda,\mF,\tilde{\vy}_k)$ as follows:
\begin{equation}
	\begin{aligned}
		&p\left(\sigma_k^2\mid\mLambda,\mF,\mY\right)
		\propto p\left(\tilde{\vy}_k\mid\mF,\mLambda,\sigma_k^2\right)p\left(\sigma_k^2\right)
		\quad\text{by Bayes' theorem}\\
		&\propto(\sigma_k^2)^{-\frac{N}{2}}
		\exp\left\{-\frac{1}{2\sigma_k^2}
		\left(\tilde{\vy}_k-\mF^\top\Lambda_k\right)^\top
		\left(\tilde{\vy}_k-\mF^\top\Lambda_k\right)\right\}
		(\sigma_k^2)^{-a_\sigma-1} \exp\left\{-\frac{b_\sigma}{\sigma_k^2}\right\}\\
		&=(\sigma_k^2)^{-\left(\frac{N}{2}+a_\sigma\right)-1}
		\exp\left\{-\frac{
			b_\sigma+\frac{1}{2}
			\left(\tilde{\vy}_k-\mF^\top\Lambda_k\right)^\top
			\left(\tilde{\vy}_k-\mF^\top\Lambda_k\right)
		}{\sigma_k^2}\right\}.
	\end{aligned}
	\label{eq:sigma_plt_kernel}
\end{equation}
Recognizing Eq.~\eqref{eq:sigma_plt_kernel} as the kernel of an inverse-gamma distribution, we conclude that
\begin{equation}
	\sigma_k^2\mid\tilde{\vy}_k,\Lambda_k,\mF
	\sim\mathcal{G}^{-1}\left(
	a_\sigma+\frac{N}{2},
	b_\sigma+\frac{1}{2}
	\left(\tilde{\vy}_k-\mF^\top\Lambda_k\right)^\top
	\left(\tilde{\vy}_k-\mF^\top\Lambda_k\right)
	\right).
\end{equation}

\subsubsection{Parameter Expansion}\label{subsubsection:px_plt}

We implement a parameter expansion scheme by treating $\mLambda$ and $\mF$ as latent variables. This allows us to define a family of transformations that leave the likelihood $p(\mY\mid\mLambda,\vsigma^2,\mF)$ invariant. The scheme is implemented as follows:
\begin{enumerate}\label{eq:exp_scheme}
	\item Sample $\psi_j\sim\mathcal{G}^{-1}(a_\psi, b_\psi)$ independently for $j=1,\ldots,q$, and let $\mPsi=\operatorname{diag}(\psi_1,\ldots,\psi_q)$ and $\vpsi=(\psi_1,\ldots,\psi_q)^\top$.
	\item Transform the original model in Eq.~\eqref{eq:genfactmodel} into an expanded model by defining, for $i=1,\ldots,N$,
	\begin{equation}
		\begin{aligned}
			\vf_i^*&=\mPsi^{1/2}\vf_i,\\
			\mLambda^*&=\mLambda\mPsi^{-1/2}.
		\end{aligned}
	\end{equation}
	\item Draw $\vpsi_{\dagger}$ from
	$p(\vpsi\mid\mY,\mF^*,\mLambda^*)$
	and define $\mPsi_{\dagger}=\operatorname{diag}(\vpsi_{\dagger})$.
	\item Transform back by defining, for $i=1,\ldots,N$,
	\begin{equation}
		\begin{aligned}
			\vf_i^{\dagger}&=\mPsi_{\dagger}^{-1/2}\vf_i^*,\\
			\mLambda^{\dagger}&=\mLambda^*\mPsi_{\dagger}^{1/2}.
		\end{aligned}
	\end{equation}
	\end{enumerate}

We now derive $p(\vpsi\mid\mY,\mF^*,\mLambda^*)$ in order to implement Step 4 of Algorithm~\ref{alg:plt_gibbs}. Under the transformed model,
\begin{equation}
	\begin{aligned}
		\mLambda^*\vf_i^*+\ve_i
		&=\mLambda\mPsi^{-1/2}\mPsi^{1/2}\vf_i+\ve_i\\
		&=\mLambda\vf_i+\ve_i\\
		&=\vY_i.
	\end{aligned}
	\label{eq:invar_trans}
\end{equation}

Thus, the conditional likelihood of $\vY_i$ given $\vf_i$, $\mLambda$, and $\vsigma^2$ is identical to that of $\vY_i$ given $\vf_i^*$, $\mLambda^*$, and $\vsigma^2$ under the expanded model. Consequently, $\mY$ is conditionally independent of $\vpsi$ given $\mF^*$, $\mLambda^*$, and $\vsigma^2$. Therefore,
\begin{equation}
	\begin{aligned}
		p(\vpsi\mid\mY,\mF^*,\mLambda^*,\vsigma^2)
		&=p(\vpsi\mid\mF^*,\mLambda^*,\vsigma^2)\\
		&\propto p(\mLambda^*,\mF^*\mid\vpsi,\vsigma^2)
		p(\vpsi\mid\vsigma^2)
		\quad\text{by Bayes' theorem}.
	\end{aligned}
\end{equation}
Since $\mLambda$, $\mF$, and $\vsigma^2$ are independent a priori, and $\vpsi$ is sampled independently of these parameters, the transformed quantities $\mLambda^*=\mLambda\mPsi^{-1/2}$ and $\mF^*=\mPsi^{1/2}\mF$ are conditionally independent of each other and of $\vsigma^2$ given $\vpsi$. Thus,
\begin{equation}
	\begin{aligned}
		&p(\mLambda^*,\mF^*\mid\vpsi,\vsigma^2)
		p(\vpsi\mid\vsigma^2)\\
		&=p(\mLambda^*\mid\vpsi,\vsigma^2)
		p(\mF^*\mid\vpsi,\vsigma^2)
		p(\vpsi\mid\vsigma^2)\\
		&=p(\mLambda^*\mid\vpsi)
		p(\mF^*\mid\vpsi)
		p(\vpsi).
	\end{aligned}
\end{equation}

Let $\tilde{\vf}_j$ be an $N\times 1$ vector containing the entries of the $j$th row of $\mF$. Since $\vf_i\overset{\mathrm{iid}}{\sim}\mathcal{N}_q(0,\mI_q)$ for $i=1,\ldots,N$, it follows that
\begin{equation}
	\tilde{\vf}_j\sim\mathcal{N}_N(0,\mI_N).
\end{equation}
Similarly, let $\tilde{\vf}_j^*$ be an $N\times 1$ vector containing the entries of the $j$th row of $\mF^*$. Since $\tilde{\vf}_j^*=\psi_j^{1/2}\tilde{\vf}_j$, we have
\begin{equation}\label{eq:dist_transformed_factors}
	\tilde{\vf}_j^*\mid\psi_j
	\sim\mathcal{N}_N(0,\psi_j\mI_N).
\end{equation}
Moreover, since $\mLambda^*=\mLambda\mPsi^{-1/2}$, we have
$\Lambda^*_{\cdot,j}=\psi_j^{-1/2}\Lambda_{\cdot,j}$,
where $\Lambda_{\cdot,j}$ denotes the $j$th column of $\mLambda$.
Let $\tilde{\Lambda}_{\cdot,j}$ be the vector containing the nonzero
entries of $\Lambda_{\cdot,j}$. Since $\mLambda$ has a PLT structure,
these are the entries from row $j$ through row $v$. Therefore,
$\tilde{\Lambda}_{\cdot,j}$ is a $(v-j+1)$-dimensional vector, and
\begin{equation}
	\tilde{\Lambda}_{\cdot,j}
	\sim\mathcal{N}_{v-j+1}(0,c_0\mI_{v-j+1})
	\implies
	\tilde{\Lambda}^*_{\cdot,j}\mid\psi_j
	\sim\mathcal{N}_{v-j+1}
	(0,c_0\psi_j^{-1}\mI_{v-j+1}).
\end{equation}
Let $s_j=v-j+1$. We now derive the conditional distribution as follows:
\begin{equation}
	\begin{aligned}
		&p(\mLambda^*\mid\vpsi)p(\mF^*\mid\vpsi)p(\vpsi)\\
		&=\prod_{j=1}^{q}
		p(\tilde{\Lambda}_{\cdot,j}^*\mid\psi_j)
		p(\tilde{\vf}_j^*\mid\psi_j)p(\psi_j)\\
		&\propto\prod_{j=1}^{q}
		c_0^{-s_j/2}\psi_j^{s_j/2}
		\exp\left\{-\frac{\psi_j}{2c_0}
		(\tilde{\Lambda}_{\cdot,j}^*)^\top
		\tilde{\Lambda}_{\cdot,j}^*\right\} \psi_j^{-N/2}
		\exp\left\{-\frac{1}{2\psi_j}
		(\tilde{\vf}_j^*)^\top\tilde{\vf}_j^*\right\}
		\psi_j^{-a_\psi-1}
		\exp\left\{-\frac{b_\psi}{\psi_j}\right\}\\
		&=\prod_{j=1}^{q}
		\psi_j^{-(a_\psi+N/2)+s_j/2-1}\exp\left\{-\frac12\left[
		\frac{2 b_\psi+
			(\tilde{\vf}_j^*)^\top\tilde{\vf}_j^*}{\psi_j}
		+\frac{\psi_j}{c_0}
		(\tilde{\Lambda}_{\cdot,j}^*)^\top
		\tilde{\Lambda}_{\cdot,j}^*
		\right]\right\}.
	\end{aligned}
\end{equation}
Thus,
\begin{equation}
	\begin{aligned}
		\psi_j\mid\mF^*,\mLambda^*
		\sim\mathcal{GIG}\Bigg(
		&-a_\psi-\frac{N}{2}+\frac{s_j}{2},  \quad 2 b_\psi+
		(\tilde{\vf}_j^*)^\top\tilde{\vf}_j^*, \quad \frac{1}{c_0}
		(\tilde{\Lambda}_{\cdot,j}^*)^\top
		\tilde{\Lambda}_{\cdot,j}^*
		\Bigg).
	\end{aligned}
\end{equation}
The parameterization used for the GIG distribution in this paper follows \citet{GIG}, with density kernel
\begin{equation}
	p(x)\propto x^{\gamma-1}
	\exp\left\{-\frac{1}{2}\left(\frac{\chi}{x}+\omega x\right)\right\},
	\qquad x>0,
\end{equation}
where $(\gamma,\chi,\omega)$ denote the three GIG parameters, corresponding to the arguments \texttt{lambda}, \texttt{chi} and \texttt{psi} of \texttt{rgig} in \texttt{GIGrvg}.

\subsection{Deriving conditional posterior distribution for sparse PLT and UGLT}
\label{subsection:derive_pos_sparse}

\subsubsection{Sampling the Sparsity Probabilities}

Note that, conditional on $\delta$, $\mF$, $\vsigma^2$, $\mLambda$, and $\vtheta$, the data $\mY$ are independent of the sparsity probabilities $\vtau$. That is,
\begin{equation}
	p(\mY\mid\mF,\vsigma^2,\mLambda,\delta,\vtau,\vtheta)
	=
	p(\mY\mid\mF,\vsigma^2,\mLambda,\delta,\vtheta).
\end{equation}
Thus,
\begin{equation}
	p(\vtau \mid\mY,\mF,\vsigma^2,\mLambda,\delta,\vtheta)
	=
	p(\vtau \mid\mF,\vsigma^2,\mLambda,\delta,\vtheta).
\end{equation}

Since $\vtau$ is conditionally independent of $\mF$, $\vsigma^2$, $\mLambda$, and $\vtheta$ given $\delta$, we conclude that
\begin{equation}
	p(\vtau\mid\mF,\vsigma^2,\mLambda,\delta,\vtheta)
	=p(\vtau\mid\delta).
\end{equation}
It remains to derive the closed-form expression for $p(\vtau\mid\delta)$. Note that the components of $\vtau=(\tau_1,\ldots,\tau_q)^\top$ are independent a priori. Since $\tau_j$ governs the sparsity of the unconstrained entries in column $j$ of $\delta$, its conditional posterior depends only on $\delta_{\cdot,j}$. Specifically,
\begin{equation}
	p(\vtau\mid\delta)
	=\prod_{j=1}^{q}p(\tau_j\mid\delta_{\cdot,j}).
\end{equation}

Moreover, for the unconstrained entries in column $j$,
corresponding to row indices $k>l_j$ under the UGLT
structure, we have
$\Pr(\delta_{kj}=1\mid\tau_j)=\tau_j$ and
$\Pr(\delta_{kj}=0\mid\tau_j)=1-\tau_j$.
Conditional on $\tau_j$, the indicators
$\delta_{l_j+1,j},\ldots,\delta_{v,j}$ are therefore
independent Bernoulli random variables with success
probability $\tau_j$.


Recall that, a priori, $\tau_j\sim\mathcal B(a_\tau,b_\tau)$.
Let $d^j$ be as defined in Step~1 of Algorithm~\ref{alg:uglt_pcgs}. Since $\delta_{l_j j}=1$ and
$\delta_{kj}=0$ for $k<l_j$, column $j$ contains $d^j-1$ active and
$v-l_j-d^j+1$ inactive unconstrained indicators. By Beta--Bernoulli conjugacy,
\begin{equation}
	\tau_j\mid\delta_{\cdot,j}
	\sim\mathcal B\left(
	a_\tau+d^j-1,\;
	b_\tau+v-l_j-d^j+1
	\right),
\end{equation}
where $\delta_{\cdot,j}$ denotes the $j$th column of $\delta$.

\subsubsection{Sampling the Sparsity Matrix}

To sample each indicator $\delta_{kj}$, we compute the conditional posterior odds of $\delta_{kj}=1$ versus $\delta_{kj}=0$, given the other indicators, and sample accordingly. Recall from Eq.~\eqref{eq:gen_row_mod} that $\tilde{\vy}_k$ depends only on the $k$th row of $\mLambda$. Consequently, under the UGLT structure, its likelihood depends on the sparsity indicators in the $k$th row of $\delta$. Marginalizing over the loadings in that row and the corresponding idiosyncratic variance gives
\begin{equation}
	\begin{aligned}
		&p(\delta_{kj}\mid\delta_{k,-j},\mF,\tau_j,\mY,\vtheta)\\
		&\quad\propto p(\delta_{kj}\mid\tau_j)
		\int_0^\infty\int
		p(\tilde{\vy}_k\mid\mF,\delta_{k,\cdot},\Lambda_k,\sigma_k^2)
		p(\Lambda_k\mid\vtheta,\delta_{k,\cdot},\sigma_k^2)
		p(\sigma_k^2)\,
		d\Lambda_k\,d\sigma_k^2.
	\end{aligned}
	\label{eq:Mhdelta}
\end{equation}

Let $\Lambda_k^\delta$ denote the vector of nonzero loadings in the $k$th row of $\mLambda$, that is, the entries $\lambda_{kj}$ with $\delta_{kj}=1$. Let $\mathrm X_k^\delta$ be the submatrix of $\mF^\top$ formed by selecting the columns indexed by $o$ for which $\delta_{ko}=1$. Then,
\begin{equation}\label{eq:row_wise_lik_uglt}
	\tilde{\vy}_k\mid\mathrm X_k^\delta,\Lambda_k^\delta,\sigma_k^2
	\sim\mathcal N_N\left(
	\mathrm X_k^\delta\Lambda_k^\delta,\sigma_k^2\mI_N
	\right).
\end{equation}
Since $\lambda_{kj}\mid\delta_{kj}=1,\sigma_k^2,\theta_j
\sim\mathcal N(0,\sigma_k^2\theta_j)$, the prior distribution
of the nonzero loadings in row $k$ is
\begin{equation}\label{eq:prior_UGLT_Lambda}
	\Lambda_k^\delta\mid\delta,\sigma_k^2,\vtheta
	\sim\mathcal N_{d_k}(0,\sigma_k^2\mathrm L_{k0}),
\end{equation}
where $\mathrm L_{k0}$ is the $d_k\times d_k$ diagonal matrix
containing $\theta_j$ for those indices $j$ satisfying
$\delta_{kj}=1$, and $d_k=\sum_{j=1}^{q}\delta_{kj}$.

We first marginalize over $\Lambda_k^\delta$:
\begin{equation}
	\begin{aligned}
		&p(\tilde{\vy}_k\mid\mathrm X_k^\delta,\sigma_k^2,\vtheta)\\
		&=\int
		p(\tilde{\vy}_k\mid\mathrm X_k^\delta,\Lambda_k^\delta,\sigma_k^2)
		p(\Lambda_k^\delta\mid\delta,\sigma_k^2,\vtheta)
		\,d\Lambda_k^\delta\\
		&=(2\pi)^{-\frac{N+d_k}{2}}
		(\sigma_k^2)^{-\frac{N+d_k}{2}}
		|\mathrm L_{k0}|^{-\frac12} \times\int
		\exp\left\{
		-\frac{1}{2\sigma_k^2}
		(\tilde{\vy}_k-\mathrm X_k^\delta\Lambda_k^\delta)^\top
		(\tilde{\vy}_k-\mathrm X_k^\delta\Lambda_k^\delta)
		\right\}\\
		&\qquad \times
		\exp\left\{
		-\frac12(\Lambda_k^\delta)^\top
		(\sigma_k^2\mathrm L_{k0})^{-1}\Lambda_k^\delta
		\right\}
		\,d\Lambda_k^\delta\\
		&=(2\pi)^{-\frac{N+d_k}{2}}
		(\sigma_k^2)^{-\frac{N+d_k}{2}}
		|\mathrm L_{k0}|^{-\frac12}
		\exp\left\{
		-\frac{\tilde{\vy}_k^\top\tilde{\vy}_k}{2\sigma_k^2}
		\right\}\\
		&\quad\times\int
		\exp\left\{
		-\frac12\left[
		(\Lambda_k^\delta)^\top
		\left(
		\sigma_k^{-2}(\mathrm X_k^\delta)^\top\mathrm X_k^\delta
		+(\sigma_k^2\mathrm L_{k0})^{-1}
		\right)\Lambda_k^\delta
		-2\sigma_k^{-2}(\Lambda_k^\delta)^\top
		(\mathrm X_k^\delta)^\top\tilde{\vy}_k
		\right]\right\}
		\,d\Lambda_k^\delta.
		\label{eq:4.2.9}
	\end{aligned}
\end{equation}
Define
\begin{equation}\label{eq:Q_k}
	\mathrm Q_k^{-1}
	=\sigma_k^{-2}(\mathrm X_k^\delta)^\top\mathrm X_k^\delta
	+(\sigma_k^2\mathrm L_{k0})^{-1}.
\end{equation}
Substituting Eq.~\eqref{eq:Q_k} into Eq.~\eqref{eq:4.2.9} gives
\begin{equation}\label{eq:next_aft_Qi}
	\begin{aligned}
		&(2\pi)^{-\frac{N+d_k}{2}}
		(\sigma_k^2)^{-\frac{N+d_k}{2}}
		|\mathrm L_{k0}|^{-\frac12}
		\exp\left\{
		-\frac{\tilde{\vy}_k^\top\tilde{\vy}_k}{2\sigma_k^2}
		\right\}\\
		&\quad\times\int
		\exp\left\{
		-\frac12
		\left[
		(\Lambda_k^\delta)^\top\mathrm Q_k^{-1}\Lambda_k^\delta
		-2(\Lambda_k^\delta)^\top\mathrm Q_k^{-1}
		\mathrm Q_k(\mathrm X_k^\delta)^\top
		\sigma_k^{-2}\tilde{\vy}_k
		\right]
		\right\}
		\,d\Lambda_k^\delta.
	\end{aligned}
\end{equation}
Let
\begin{equation}
	\mathrm M_k
	=\mathrm Q_k(\mathrm X_k^\delta)^\top
	\sigma_k^{-2}\tilde{\vy}_k.
\end{equation}
Substituting $\mathrm M_k$ into Eq.~\eqref{eq:next_aft_Qi}
and completing the square gives
\begin{equation}
	\begin{aligned}
		&(2\pi)^{-\frac{N+d_k}{2}}
		(\sigma_k^2)^{-\frac{N+d_k}{2}}
		|\mathrm L_{k0}|^{-\frac12}
		\exp\left\{
		-\frac{\tilde{\vy}_k^\top\tilde{\vy}_k}{2\sigma_k^2}
		+\frac12\mathrm M_k^\top\mathrm Q_k^{-1}\mathrm M_k
		\right\}\\
		&\quad\times
		\int
		\exp\left\{
		-\frac12
		(\Lambda_k^\delta-\mathrm M_k)^\top
		\mathrm Q_k^{-1}
		(\Lambda_k^\delta-\mathrm M_k)
		\right\}
		\,d\Lambda_k^\delta\\
		&=(2\pi)^{-\frac N2}
		(\sigma_k^2)^{-\frac{N+d_k}{2}}
		|\mathrm L_{k0}|^{-\frac12}
		|\mathrm Q_k|^{\frac12}
		\exp\left\{
		-\frac{\tilde{\vy}_k^\top\tilde{\vy}_k}{2\sigma_k^2}
		+\frac12\mathrm M_k^\top\mathrm Q_k^{-1}\mathrm M_k
		\right\}.
	\end{aligned}
\end{equation}
Note that
\begin{equation}
	\begin{aligned}
		\mathrm Q_k
		&=\left[
		\sigma_k^{-2}(\mathrm X_k^\delta)^\top\mathrm X_k^\delta
		+(\sigma_k^2\mathrm L_{k0})^{-1}
		\right]^{-1}\\
		&=\sigma_k^2
		\underbrace{
			\left[
			(\mathrm X_k^\delta)^\top\mathrm X_k^\delta
			+\mathrm L_{k0}^{-1}
			\right]^{-1}
		}_{:=\mathrm L_{kN}}\\
		&=\sigma_k^2\mathrm L_{kN}.
	\end{aligned}
\end{equation}
Therefore,
\begin{equation}
	|\mathrm Q_k|
	=(\sigma_k^2)^{d_k}|\mathrm L_{kN}|.
\end{equation}
Thus,
\begin{equation}
	\begin{aligned}
		&p(\tilde{\vy}_k\mid\mF,\delta,\sigma_k^2,\vtheta)\\
		&=(2\pi)^{-\frac N2}
		(\sigma_k^2)^{-\frac{N+d_k}{2}}
		|\mathrm L_{k0}|^{-\frac12}
		|\mathrm Q_k|^{\frac12}
		\exp\left\{
		-\frac{\tilde{\vy}_k^\top\tilde{\vy}_k}{2\sigma_k^2}
		+\frac12\mathrm M_k^\top\mathrm Q_k^{-1}\mathrm M_k
		\right\}\\
		&=(2\pi)^{-\frac N2}
		(\sigma_k^2)^{-\frac N2}
		\left(
		\frac{|\mathrm L_{kN}|}{|\mathrm L_{k0}|}
		\right)^{\frac12}
		\exp\left\{
		-\frac{1}{2\sigma_k^2}
		\left[
		\tilde{\vy}_k^\top\tilde{\vy}_k
		-\mathrm M_k^\top\mathrm L_{kN}^{-1}\mathrm M_k
		\right]
		\right\}.
		\label{eq:marginal_Lambda}
	\end{aligned}
\end{equation}
We now integrate out $\sigma_k^2$ in Eq.~\eqref{eq:marginal_Lambda}.
Since $\mathrm Q_k=\sigma_k^2\mathrm L_{kN}$, we have
$\mathrm M_k=\mathrm L_{kN}(\mathrm X_k^\delta)^\top\tilde{\vy}_k$.
Therefore,
\begin{equation}
	\begin{aligned}
		&p(\tilde{\vy}_k\mid\vtheta,\mF,\delta)\\
		&=(2\pi)^{-\frac N2}
		\left(\frac{|\mathrm L_{kN}|}{|\mathrm L_{k0}|}\right)^{\frac12}
		\frac{b_\sigma^{a_\sigma}}{\Gamma(a_\sigma)}
		\int_0^\infty
		(\sigma_k^2)^{-\frac N2}
		\exp\left\{
		-\frac{1}{2\sigma_k^2}
		\left(
		\tilde{\vy}_k^\top\tilde{\vy}_k
		-\mathrm M_k^\top\mathrm L_{kN}^{-1}\mathrm M_k
		\right)
		\right\} \times
		(\sigma_k^2)^{-a_\sigma-1}
		\exp\left(-\frac{b_\sigma}{\sigma_k^2}\right)
		\,d\sigma_k^2\\
		&=(2\pi)^{-\frac N2}
		\left(\frac{|\mathrm L_{kN}|}{|\mathrm L_{k0}|}\right)^{\frac12}
		\frac{b_\sigma^{a_\sigma}}{\Gamma(a_\sigma)}
		\int_0^\infty
		(\sigma_k^2)^{-\left(a_\sigma+\frac N2\right)-1}
		\exp\left\{
		-\frac{
			b_\sigma+\frac12\left(
			\tilde{\vy}_k^\top\tilde{\vy}_k
			-\mathrm M_k^\top\mathrm L_{kN}^{-1}\mathrm M_k
			\right)
		}{\sigma_k^2}
		\right\}
		\,d\sigma_k^2.
		\label{eq:kernel_inv_gamma_marginal_likelihood}
	\end{aligned}
\end{equation}
The integrand in the last line of
Eq.~\eqref{eq:kernel_inv_gamma_marginal_likelihood}
is the kernel of
$\mathcal G^{-1}\left(
a_\sigma+\frac N2,\,
b_\sigma+\frac12\left(
\tilde{\vy}_k^\top\tilde{\vy}_k
-\mathrm M_k^\top\mathrm L_{kN}^{-1}\mathrm M_k
\right)\right)$.
Evaluating this integral gives
\begin{equation}
	\begin{aligned}
		&p(\tilde{\vy}_k\mid\vtheta,\mF,\delta)\\
		&=(2\pi)^{-\frac N2}
		\left(\frac{|\mathrm L_{kN}|}{|\mathrm L_{k0}|}\right)^{\frac12}
		\frac{b_\sigma^{a_\sigma}}{\Gamma(a_\sigma)}
		\frac{\Gamma\left(a_\sigma+\frac N2\right)}
		{\left[
			b_\sigma+\frac12\left(
			\tilde{\vy}_k^\top\tilde{\vy}_k
			-\mathrm M_k^\top\mathrm L_{kN}^{-1}\mathrm M_k
			\right)
			\right]^{a_\sigma+\frac N2}}.
	\end{aligned}
\end{equation}

If $\delta_{kj}=0$ for all $j$, the row-wise model contains
no selected loadings. Hence,
\begin{equation}
	\begin{aligned}
		&p(\tilde{\vy}_k\mid\delta_{kj}=0
		\text{ for all }j)\\
		&=(2\pi)^{-\frac N2}
		\frac{b_\sigma^{a_\sigma}}{\Gamma(a_\sigma)}
		\frac{\Gamma\left(a_\sigma+\frac N2\right)}
		{\left(
			b_\sigma+\frac12\tilde{\vy}_k^\top\tilde{\vy}_k
			\right)^{a_\sigma+\frac N2}}.
	\end{aligned}
\end{equation}

\subsubsection{Sampling the Pivots}
To sample the pivots, \citet{fruhwirth2025sparse} use a Metropolis Hastings algorithm with a proposal distribution $g(\cdot \mid \delta)$ that ensures proposals correspond to a UGLT structure. The proposal distribution randomly chooses from three possible move (i.e., proposal) types, being a shift move, a switch move, or an add/delete move. Equivalently, proposal distribution can be expressed as a mixture:
\begin{equation}
	g(\cdot | \delta) = p_{\text{shift}} g_{\text{shift}}(\cdot | \delta) + p_{\text{switch}} g_{\text{switch}}(\cdot | \delta) + (1 - p_{\text{shift}} - p_{\text{switch}})g_{\text{add/delete}}(\cdot | \delta)
\end{equation}

As noted in Algorithm~\ref{alg:uglt_pcgs}, the columns in $\delta$ are randomly chosen in order, and for each column a move is proposed. Details for proposal distributions are provided in the supplementary materials for~\citet{fruhwirth2025sparse}.

\subsubsection{Sampling from $p(\mLambda, \vsigma^2 \mid \delta, \mF, \mY)$}

Note that
\begin{equation}
	\begin{aligned}
		&p(\mLambda,\vsigma^2\mid\mY,\mF,\delta,\vtau,\vtheta)\\
		&\quad=
		p(\mLambda\mid\vsigma^2,\mY,\mF,\delta,\vtau,\vtheta)
		p(\vsigma^2\mid\mY,\mF,\delta,\vtau,\vtheta).
	\end{aligned}
\end{equation}
Thus, to draw a sample from the joint posterior distribution,
we may first sample $\vsigma^2$ from its marginal posterior
and then sample $\mLambda$ from its conditional posterior.
We first derive
$p(\vsigma^2\mid\mY,\mF,\delta,\vtau,\vtheta)$.

Conditionally on $\delta$, $\mY$ is independent of $\vtau$.
Moreover, from Eq.~\eqref{eq:row_wise_lik_uglt},
\[
\tilde{\vy}_k\mid\mF,\Lambda_k,\sigma_k^2
\sim\mathcal N_N\left(
\mF^\top\Lambda_k,\sigma_k^2\mI_N
\right).
\]
Thus, conditionally on the loadings and factors,
$\tilde{\vy}_k$ does not depend on $\sigma_j^2$
for $j\neq k$. Furthermore, the idiosyncratic
variances are a priori independent across rows,
and the loading priors factorize across rows
conditionally on $\vsigma^2$, $\delta$, and $\vtheta$.
Consequently, integrating out the loadings gives
\begin{equation}
	p(\vsigma^2\mid\mY,\mF,\delta,\vtau,\vtheta)
	=
	\prod_{k=1}^{v}
	p(\sigma_k^2\mid\tilde{\vy}_k,\mF,\delta,\vtheta).
\end{equation}
Thus, we derive
$p(\sigma_k^2\mid\tilde{\vy}_k,\mF,\delta,\vtheta)$.
By Bayes' theorem,
\begin{equation}
	p(\sigma_k^2\mid\tilde{\vy}_k,\mF,\delta,\vtheta)
	\propto
	p(\tilde{\vy}_k\mid\sigma_k^2,\mF,\delta,\vtheta)
	p(\sigma_k^2).
\end{equation}
Substituting Eq.~\eqref{eq:marginal_Lambda}
and the inverse-gamma prior, we obtain
\begin{equation}
	\begin{aligned}
		&p(\sigma_k^2\mid\tilde{\vy}_k,\mF,\delta,\vtheta)\\
		&\propto
		(\sigma_k^2)^{-\frac N2}
		\exp\left\{
		-\frac{1}{2\sigma_k^2}
		\left(
		\tilde{\vy}_k^\top\tilde{\vy}_k
		-\mathrm M_k^\top\mathrm L_{kN}^{-1}\mathrm M_k
		\right)
		\right\}
		(\sigma_k^2)^{-a_\sigma-1}
		\exp\left(-\frac{b_\sigma}{\sigma_k^2}\right)\\
		&\propto
		(\sigma_k^2)^{-\left(a_\sigma+\frac N2\right)-1}
		\exp\left\{
		-\frac{
			b_\sigma+\frac12\left(
			\tilde{\vy}_k^\top\tilde{\vy}_k
			-\mathrm M_k^\top\mathrm L_{kN}^{-1}\mathrm M_k
			\right)
		}{\sigma_k^2}
		\right\}.
	\end{aligned}
\end{equation}
Hence,
\begin{equation}
	\begin{aligned}
		&\sigma_k^2\mid\tilde{\vy}_k,\mF,\delta,\vtheta \sim
		\mathcal G^{-1}\left(
		a_\sigma+\frac N2,\,
		b_\sigma+\frac12\left(
		\tilde{\vy}_k^\top\tilde{\vy}_k
		-\mathrm M_k^\top\mathrm L_{kN}^{-1}\mathrm M_k
		\right)
		\right).
	\end{aligned}
\end{equation}

To derive
$p(\mLambda\mid\vsigma^2,\mY,\mF,\vtheta,\delta)$,
we can use steps similar to those used to obtain the
conditional posterior of the loadings in the PLT model.
Recall from Eq.~\eqref{eq:row_wise_lik_uglt} that
\begin{equation}\label{eq:row_wise_dist_uglt}
	\tilde{\vy}_k\mid\mF,\Lambda_k^\delta,\sigma_k^2,\delta
	\sim\mathcal N_N\left(
	\mathrm X_k^\delta\Lambda_k^\delta,
	\sigma_k^2\mI_N
	\right).
\end{equation}
Moreover,
\begin{equation}\label{eq:row_wise_prior_uglt}
	\Lambda_k^\delta\mid\sigma_k^2,\vtheta,\delta
	\sim\mathcal N_{d_k}(0,\sigma_k^2\mathrm L_{k0}).
\end{equation}

By Bayes' theorem,
$p(\Lambda_k^\delta\mid\sigma_k^2,\vtheta,\mF,
\tilde{\vy}_k,\delta)$
is proportional to the product of the likelihood
in Eq.~\eqref{eq:row_wise_dist_uglt} and the prior
in Eq.~\eqref{eq:row_wise_prior_uglt}.
Following steps similar to those in
Section~\ref{subsec:plt_lambda}, we obtain
\begin{equation}
	\Lambda_k^\delta\mid
	\sigma_k^2,\vtheta,\mF,\tilde{\vy}_k,\delta
	\sim
	\mathcal N_{d_k}
	\left(\mathrm M_k,\sigma_k^2\mathrm L_{kN}\right),
\end{equation}
where
\begin{equation}
	\mathrm L_{kN}
	=
	\left[
	(\mathrm X_k^\delta)^\top\mathrm X_k^\delta
	+\mathrm L_{k0}^{-1}
	\right]^{-1},
\end{equation}
and
\begin{equation}
	\mathrm M_k
	=
	\mathrm L_{kN}(\mathrm X_k^\delta)^\top\tilde{\vy}_k.
\end{equation}

\subsubsection{Column Shrinkage}

Since $\mY$ is conditionally independent of $\vtheta$
given $\mLambda$, $\mF$, and $\vsigma^2$,
\begin{equation}
	p(\vtheta\mid\mY,\mF,\mLambda,\delta,\vsigma^2,\vtau)
	=
	p(\vtheta\mid\mLambda,\delta,\vsigma^2).
\end{equation}
Let $\Lambda_{\cdot,j}^\delta$ denote the vector
containing the nonzero loadings in column $j$ of
$\mLambda$, including the pivot, so that $\Lambda_{\cdot,j}^\delta$ has length $d^j$. Under the Gaussian
slab prior,
\begin{equation}
	\Lambda_{\cdot,j}^\delta
	\mid\delta,\vsigma^2,\theta_j
	\sim\mathcal N_{d^j}(0,\theta_j \mB_j),
\end{equation}
where $\mB_j$ is defined in Step~6 of Algorithm~\ref{alg:uglt_pcgs}.

By Bayes' theorem and the conditional independence
of the column-wise loading priors,
\begin{equation}
	\begin{aligned}
		&p(\vtheta\mid\mLambda,\delta,\vsigma^2)\\
		&\quad\propto
		p(\mLambda\mid\delta,\vsigma^2,\vtheta)
		p(\vtheta)\\
		&\quad=
		\prod_{j=1}^q
		p(\Lambda_{\cdot,j}^\delta
		\mid\delta,\vsigma^2,\theta_j)
		p(\theta_j).
	\end{aligned}
\end{equation}
Since $\theta_j\sim\mathcal G^{-1}(a_\theta,b_\theta)$,
Normal--Inverse-Gamma conjugacy gives
\begin{equation}
	\begin{aligned}
		&\theta_j\mid\mY,\mF,\mLambda,\delta,\vsigma^2,\vtau\\
		&\quad\sim
		\mathcal G^{-1}\left(
		a_\theta+\frac{d^j}{2},\,
		b_\theta+\frac12
		(\Lambda_{\cdot,j}^\delta)^\top
		\mB_j^{-1}\Lambda_{\cdot,j}^\delta
		\right).
	\end{aligned}
\end{equation}

\subsubsection{Parameter Expansion for the UGLT Model}
\label{subsubsection:px_uglt}

Parameter expansion for the UGLT model follows the same scheme
as that for the PLT model in Section~\ref{subsubsection:px_plt}.
The main difference is in the conditional posterior of
$\vpsi$, which we derive below.

By the likelihood invariance established in
Eq.~\eqref{eq:invar_trans}, $\mY$ is conditionally
independent of $\vpsi$ given $\mF^*$, $\mLambda^*$,
and $\vsigma^2$. Therefore,
\begin{equation}
	\begin{aligned}
		&p(\vpsi\mid\mY,\mF^*,\mLambda^*,
		\vsigma^2,\vtheta,\vtau,\delta)\\
		&\quad=
		p(\vpsi\mid\mF^*,\mLambda^*,
		\vsigma^2,\vtheta,\vtau,\delta).
	\end{aligned}
\end{equation}
By Bayes' theorem and the prior independence of
$\vpsi$ from the remaining model parameters,
\begin{equation}
	\begin{aligned}
		&p(\vpsi\mid\mF^*,\mLambda^*,
		\vsigma^2,\vtheta,\vtau,\delta)\\
		&\quad\propto
		p(\mLambda^*,\mF^*\mid
		\vpsi,\vsigma^2,\vtheta,\vtau,\delta)p(\vpsi)\\
		&\quad=
		p(\mLambda^*\mid
		\vpsi,\vsigma^2,\vtheta,\delta)
		p(\mF^*\mid\vpsi)p(\vpsi).
	\end{aligned}
\end{equation}
Let $\Lambda_{\cdot,j}^\delta$ denote the vector
containing the nonzero loadings in column $j$,
with length $d^j$ as defined in Step~1 of Algorithm~\ref{alg:uglt_pcgs}.
Under the Gaussian slab prior,
\begin{equation}
	\Lambda_{\cdot,j}^\delta
	\mid\delta,\theta_j,\vsigma^2
	\sim\mathcal N_{d^j}(0,\theta_j\mB_j),
\end{equation}
where $\mB_j$ is defined in Step~6 of Algorithm~\ref{alg:uglt_pcgs}.

Under the transformation
$\mLambda^*=\mLambda\mPsi^{-1/2}$,
the corresponding transformed loading vector is
$\Lambda_{\cdot,j}^{\delta,*}
=\psi_j^{-1/2}\Lambda_{\cdot,j}^\delta$.
Hence,
\begin{equation}
	\Lambda_{\cdot,j}^{\delta,*}
	\mid\psi_j,\delta,\theta_j,\vsigma^2
	\sim\mathcal N_{d^j}
	\left(0,\psi_j^{-1}\theta_j\mB_j\right).
\end{equation}
Furthermore, from Eq.~\eqref{eq:dist_transformed_factors},
\begin{equation}
	\tilde{\vf}_j^*\mid\psi_j
	\sim\mathcal N_N(0,\psi_j\mI_N).
\end{equation}
Using the conditional independence across columns
and the prior
$\psi_j\sim\mathcal G^{-1}(a_\psi, b_\psi)$,
we obtain
\begin{equation}
	\begin{aligned}
		&p(\vpsi\mid\mF^*,\mLambda^*,
		\vsigma^2,\vtheta,\vtau,\delta)\\
		&\quad\propto
		\prod_{j=1}^q
		p(\Lambda_{\cdot,j}^{\delta,*}\mid
		\psi_j,\vsigma^2,\theta_j,\delta)
		p(\tilde{\vf}_j^*\mid\psi_j)p(\psi_j)\\
		&\quad\propto
		\prod_{j=1}^q
		\psi_j^{\frac{d^j}{2}}
		\exp\left\{
		-\frac{\psi_j}{2\theta_j}
		(\Lambda_{\cdot,j}^{\delta,*})^\top
		\mB_j^{-1}\Lambda_{\cdot,j}^{\delta,*}
		\right\}\\
		&\qquad\times
		\psi_j^{-\frac N2}
		\exp\left\{
		-\frac{(\tilde{\vf}_j^*)^\top
			\tilde{\vf}_j^*}{2\psi_j}
		\right\}
		\psi_j^{-a_\psi-1}
		\exp\left(-\frac{b_\psi}{\psi_j}\right)\\
		&\quad\propto
		\prod_{j=1}^q
		\psi_j^{-a_\psi-\frac N2+\frac{d^j}{2}-1}
		\exp\left\{
		-\frac12\left[
		\frac{2 b_\psi+
			(\tilde{\vf}_j^*)^\top\tilde{\vf}_j^*}{\psi_j}
		+\frac{\psi_j}{\theta_j}
		(\Lambda_{\cdot,j}^{\delta,*})^\top
		\mB_j^{-1}\Lambda_{\cdot,j}^{\delta,*}
		\right]
		\right\}.
	\end{aligned}
\end{equation}
Therefore, under the GIG parameterization used
in the PLT derivation,
\begin{equation}
	\begin{aligned}
		&\psi_j\mid\mY,\mF^*,\mLambda^*,
		\vsigma^2,\vtheta,\vtau,\delta\\
		&\quad\sim\mathcal{GIG}\left(
		-a_\psi-\frac N2+\frac{d^j}{2},\,
		2 b_\psi+
		(\tilde{\vf}_j^*)^\top\tilde{\vf}_j^*,\,
		\frac{1}{\theta_j}
		(\Lambda_{\cdot,j}^{\delta,*})^\top
		\mB_j^{-1}\Lambda_{\cdot,j}^{\delta,*}
		\right).
	\end{aligned}
\end{equation}

\subsection{Additional loading structure heatmaps for Simulation 3} \label{app:delta_heatmaps}
This appendix presents the additional replicate-averaged binary loading
indicator heatmaps for Simulation~\ref{sec:sim3} that are not shown in
Figure~\ref{fig:sim3_delta_main}. The indicators $\delta_{kj}$ reflect both
the structural restrictions imposed by the PLT or UGLT identification
constraint and the sparsity induced through the spike-and-slab prior.

The heatmaps are constructed as described in
Section~\ref{sec:sim3_delta}. For each of the 50 independently generated
datasets, $\hat{\delta}$ is obtained as the posterior mode defined in
Section~\ref{sec:uglt_sampler}. The resulting 50 replicate-specific binary
matrices are then averaged element-wise to give $\bar{\delta}$. Thus, each
cell represents the proportion of independently generated datasets for which the corresponding
loading is estimated to be nonzero. Cells are shaded from white ($0$) to
dark blue ($1$), with variable index $k$ on the vertical axis (top to bottom) and
factor index $j$ on the horizontal axis. When noisy variables are present,
the last 40\% of rows ($k>\lfloor 0.6v\rfloor$) are zero in the true loading
matrix.


\begin{figure}[p]
	\centering
	\begin{subfigure}[b]{0.42\linewidth}
		\includegraphics[width=\linewidth]{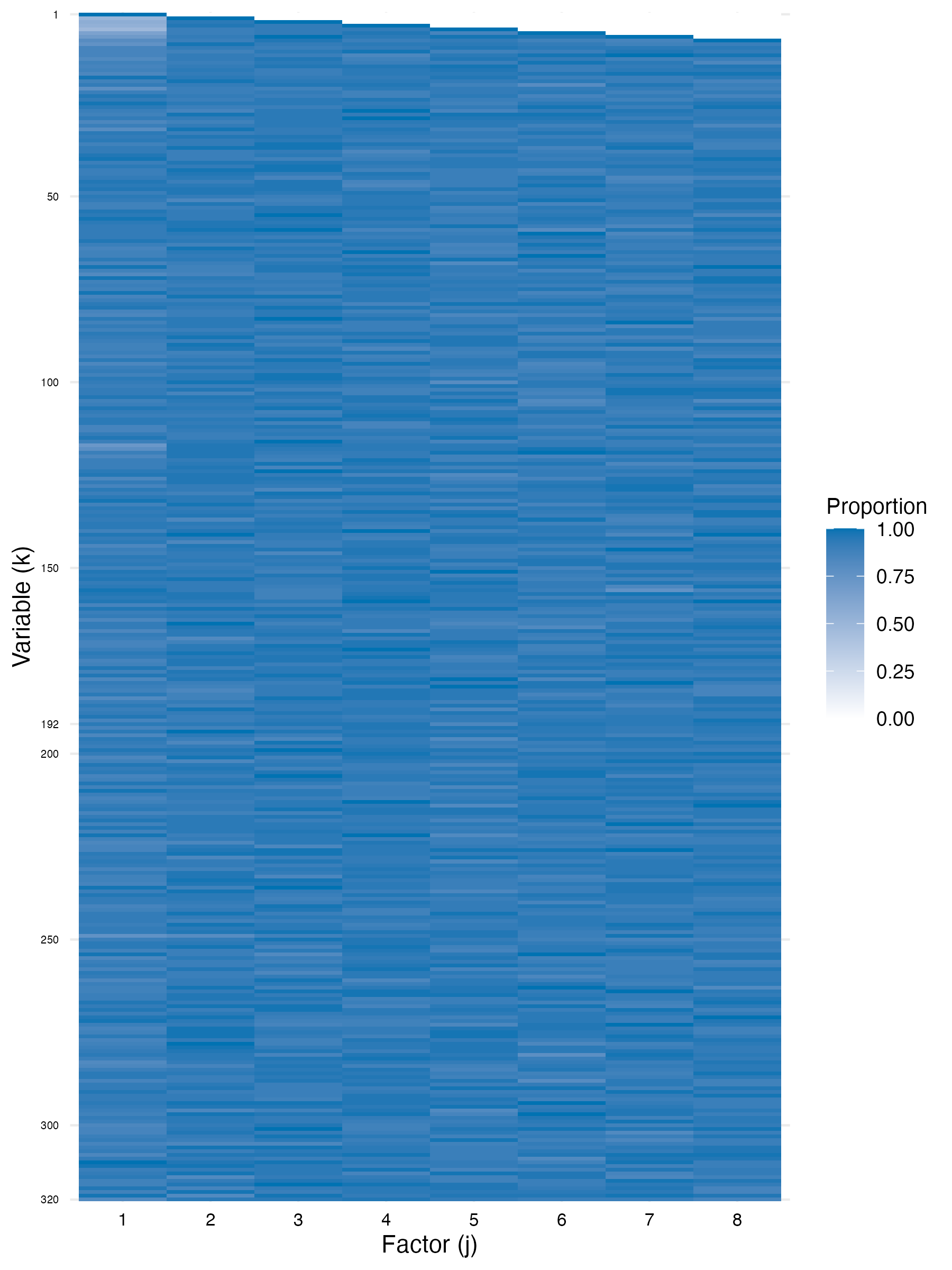}
		\caption{Sparse PLT, no noisy variables (setting 3).}
	\end{subfigure}\hfill
	\begin{subfigure}[b]{0.42\linewidth}
		\includegraphics[width=\linewidth]{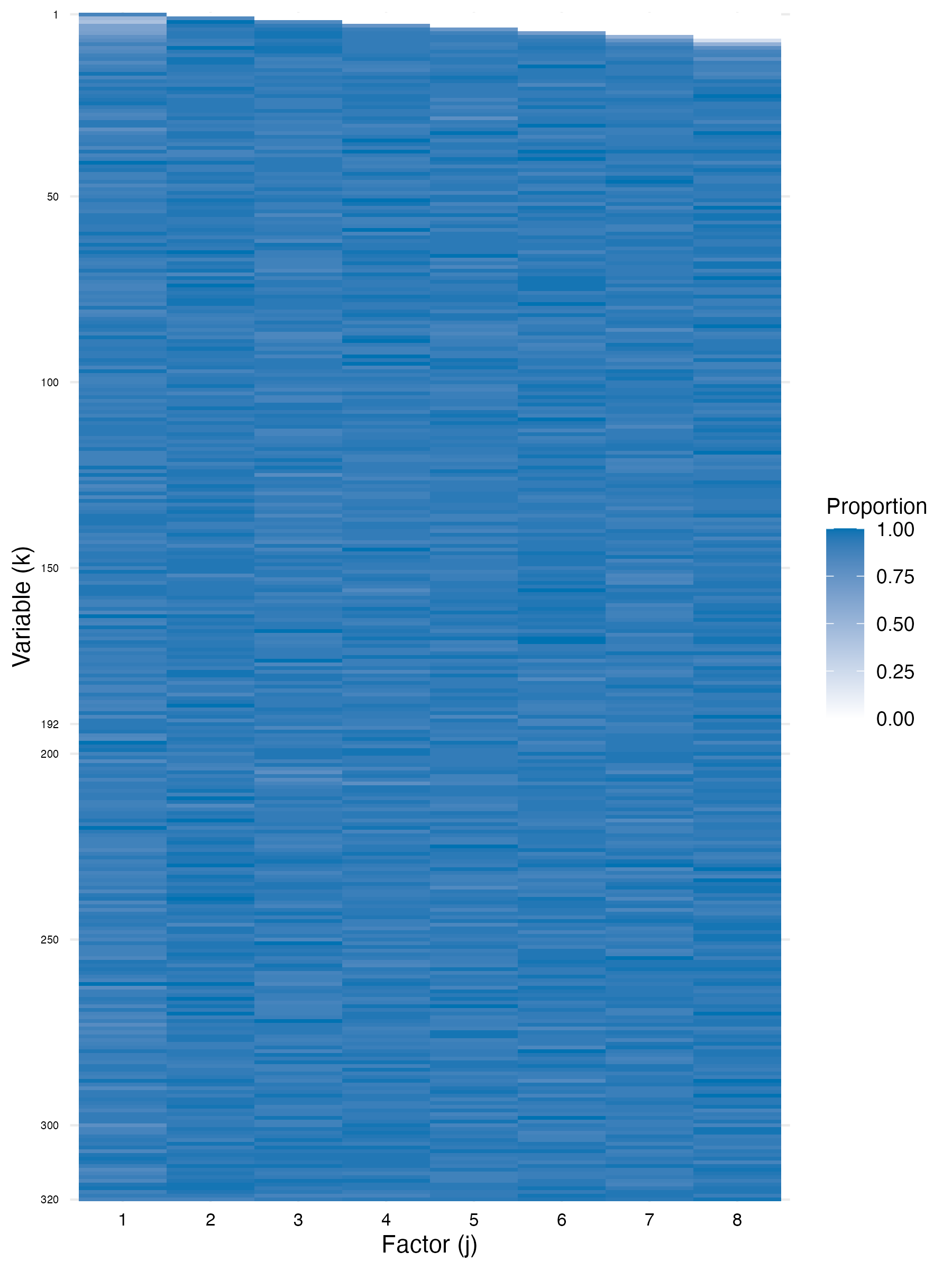}
		\caption{Sparse UGLT, no noisy variables (setting 3).}
	\end{subfigure}
	
	\vspace{0.6em}
	\begin{subfigure}[b]{0.42\linewidth}
		\includegraphics[width=\linewidth]{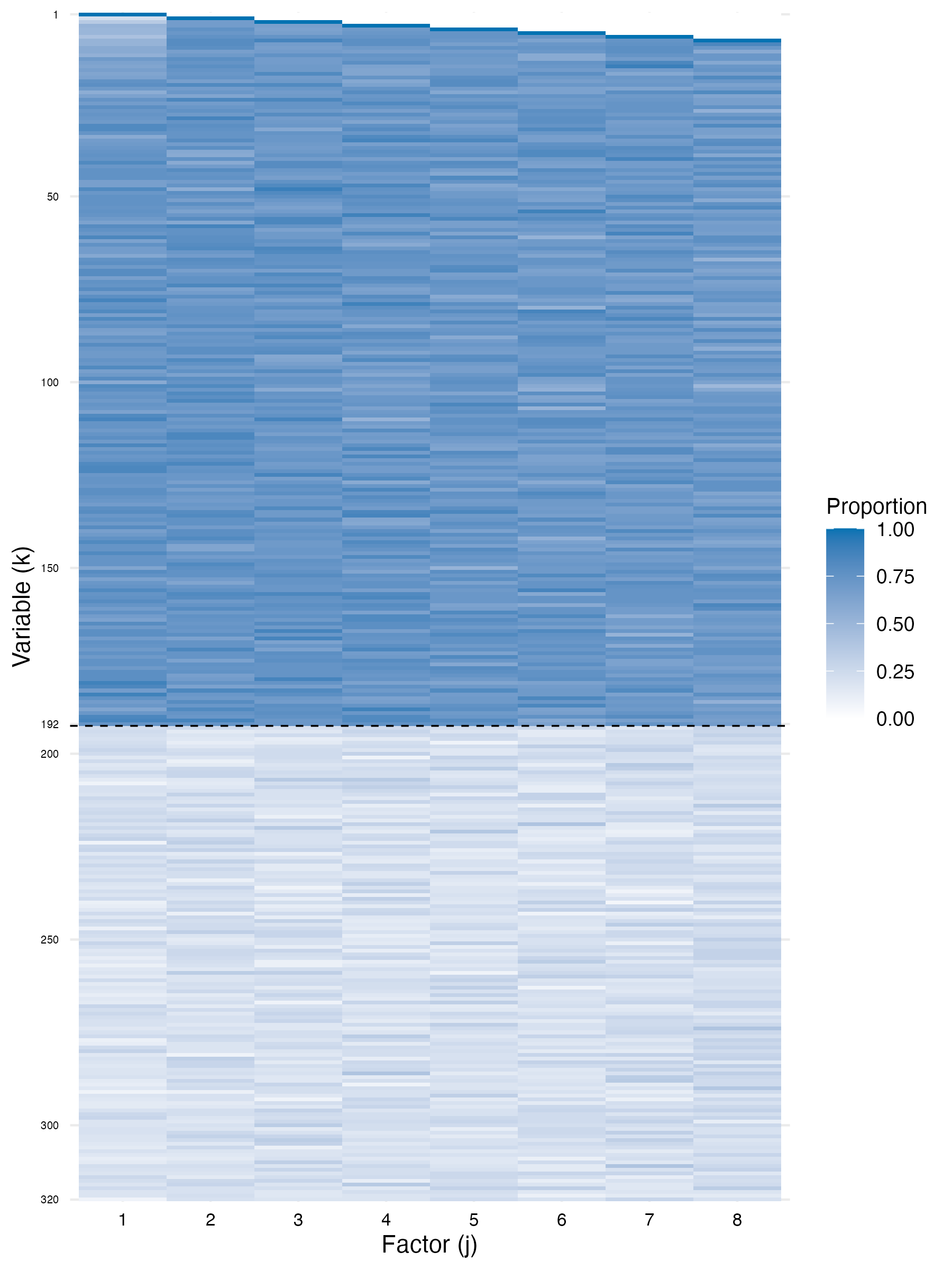}
		\caption{Sparse PLT, 40\% noisy variables (setting 4).}
	\end{subfigure}\hfill
	\begin{subfigure}[b]{0.42\linewidth}
		\includegraphics[width=\linewidth]{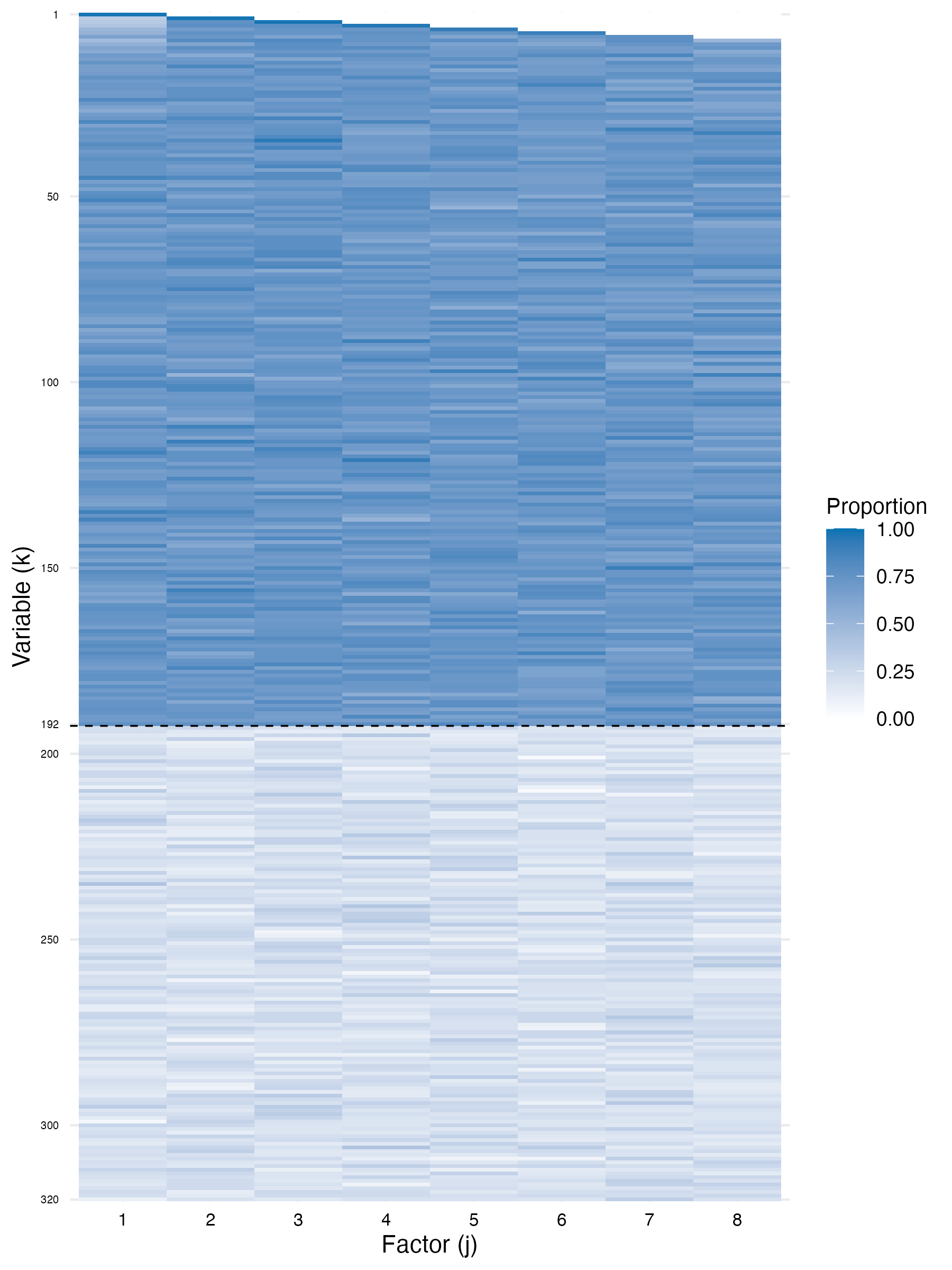}
		\caption{Sparse UGLT, 40\% noisy variables (setting 4).}
	\end{subfigure}
	
	\caption{Replicate-averaged binary loading indicator $\bar{\delta}$ for
		$N=100$ and $v=320$. Each cell represents the proportion of the 50
		independently generated datasets for which the corresponding loading is
		estimated to be nonzero. When noisy variables are present, the last 40\%
		of rows are zero in the true loading matrix, with the boundary at $k=192$. The dashed line marks the boundary between relevant and noisy variables.}
	\label{fig:app_delta_N100_V320}
\end{figure}

\begin{figure}[p]
	\centering
	\begin{subfigure}[b]{0.42\linewidth}
		\includegraphics[width=\linewidth]{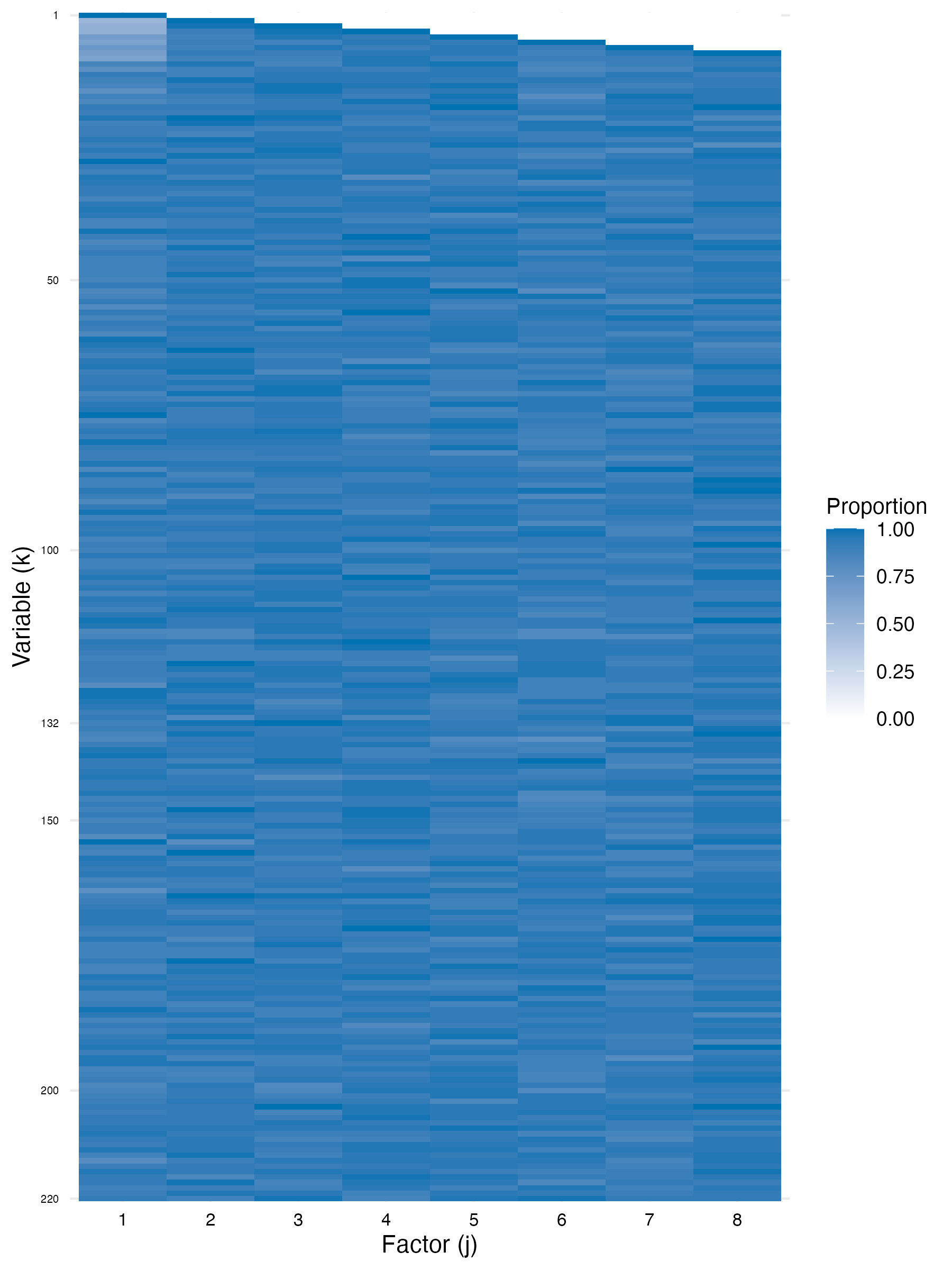}
		\caption{Sparse PLT, no noisy variables (setting 5).}
	\end{subfigure}\hfill
	\begin{subfigure}[b]{0.42\linewidth}
		\includegraphics[width=\linewidth]{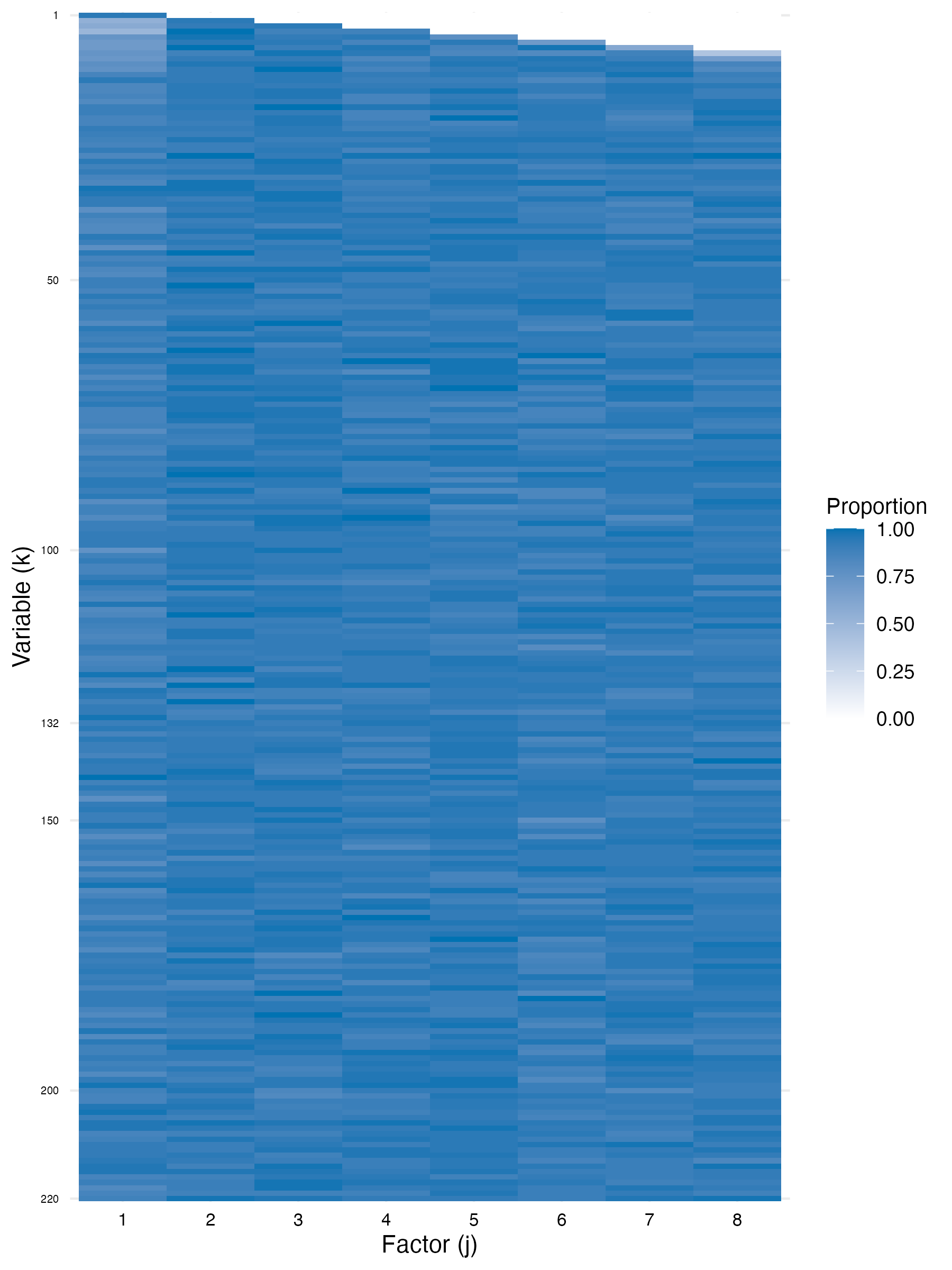}
		\caption{Sparse UGLT, no noisy variables (setting 5).}
	\end{subfigure}
	
	\vspace{0.6em}
	\begin{subfigure}[b]{0.42\linewidth}
		\includegraphics[width=\linewidth]{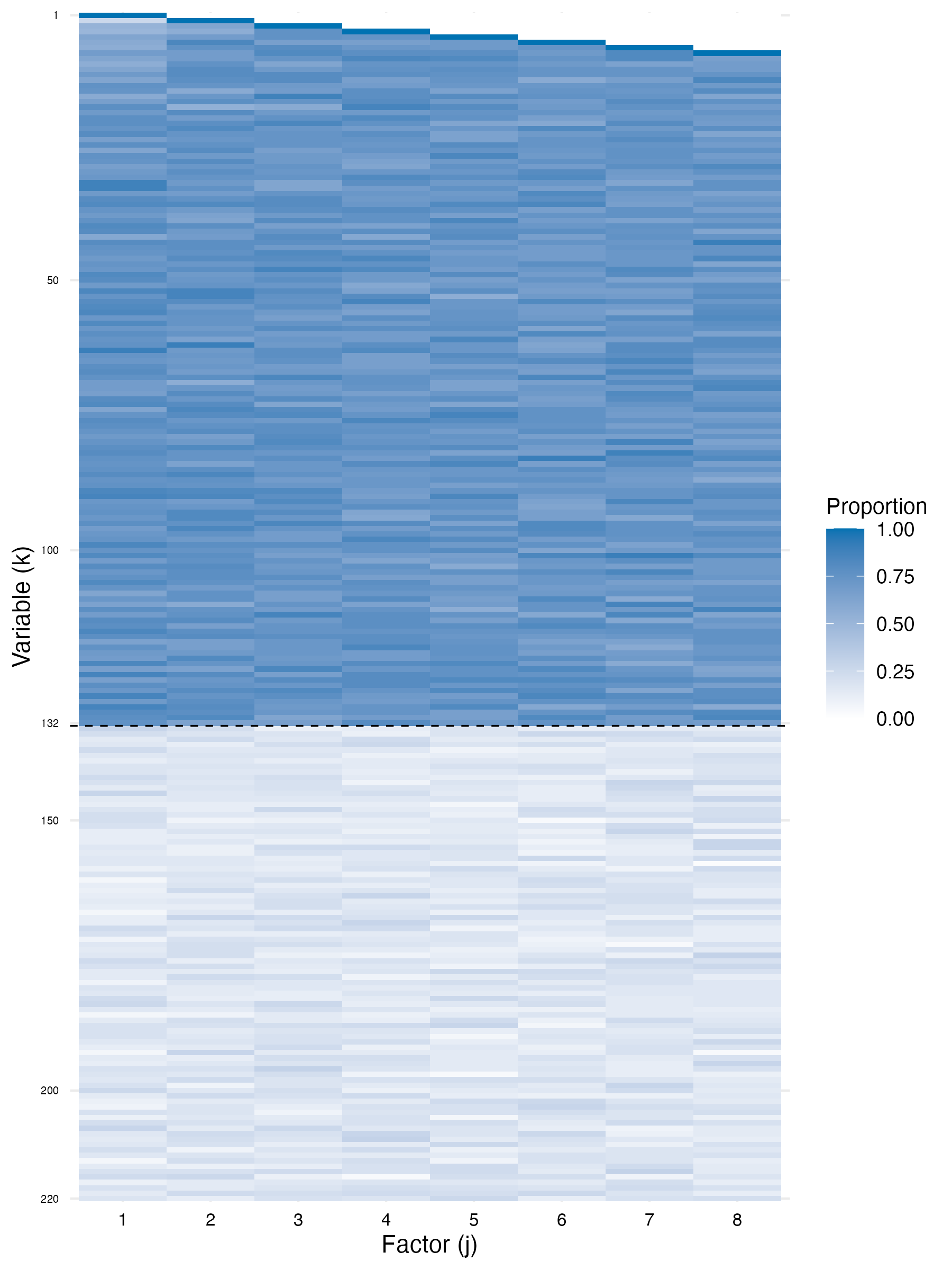}
		\caption{Sparse PLT, 40\% noisy variables (setting 6).}
	\end{subfigure}\hfill
	\begin{subfigure}[b]{0.42\linewidth}
		\includegraphics[width=\linewidth]{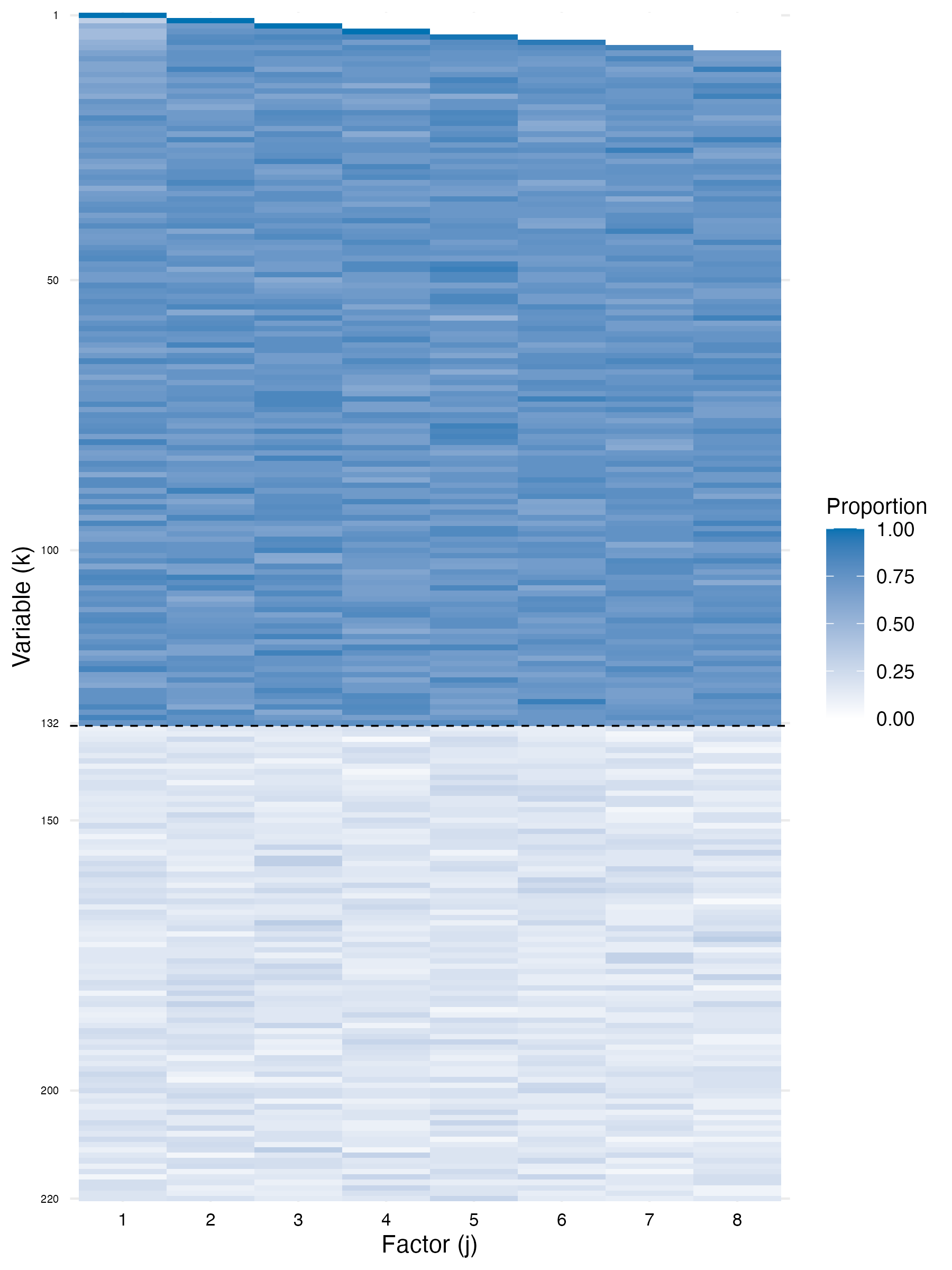}
		\caption{Sparse UGLT, 40\% noisy variables (setting 6).}
	\end{subfigure}
	
	\caption{Replicate-averaged binary loading indicator $\bar{\delta}$ for
		$N=150$ and $v=220$. Each cell represents the proportion of the 50
		independently generated datasets for which the corresponding loading is
		estimated to be nonzero. When noisy variables are present, the last 40\%
		of rows are zero in the true loading matrix, with the boundary at $k=132$. The dashed line marks the boundary between relevant and noisy variables.}
	\label{fig:app_delta_N150_V220}
\end{figure}

\begin{figure}[p]
	\centering
	\begin{subfigure}[b]{0.42\linewidth}
		\includegraphics[width=\linewidth]{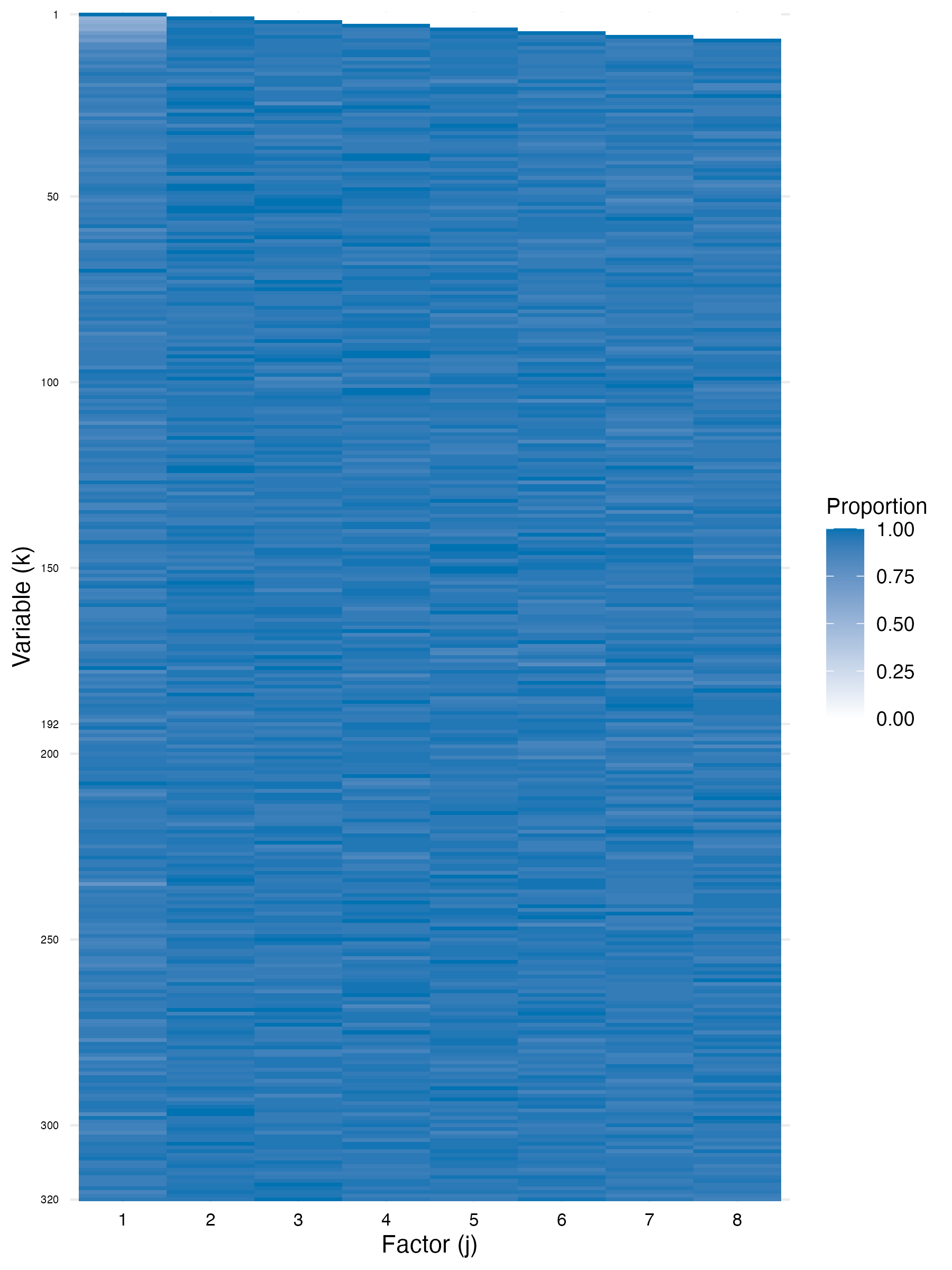}
		\caption{Sparse PLT, no noisy variables (setting 7).}
	\end{subfigure}\hfill
	\begin{subfigure}[b]{0.42\linewidth}
		\includegraphics[width=\linewidth]{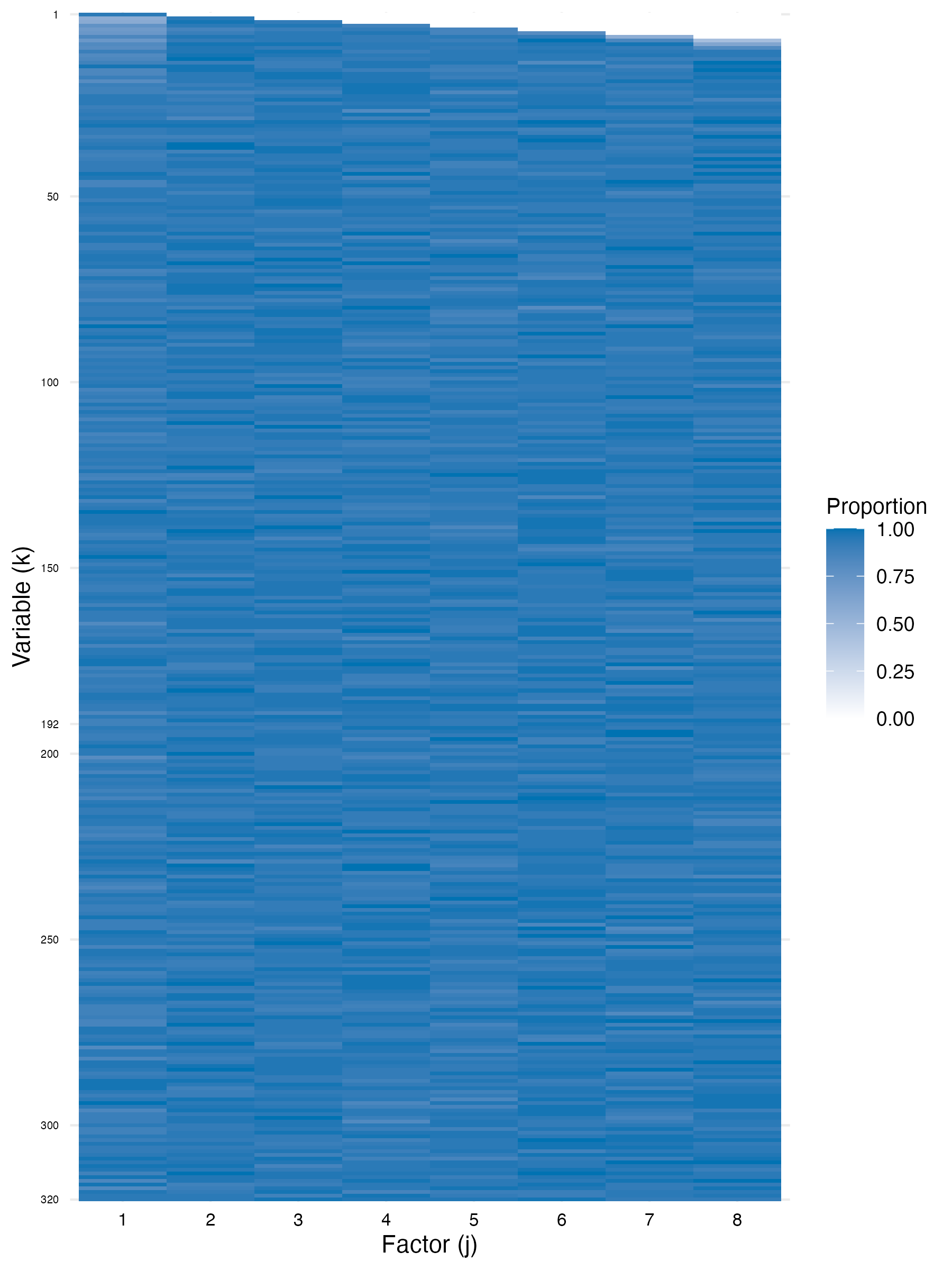}
		\caption{Sparse UGLT, no noisy variables (setting 7).}
	\end{subfigure}
	
	\vspace{0.6em}
	\begin{subfigure}[b]{0.42\linewidth}
		\includegraphics[width=\linewidth]{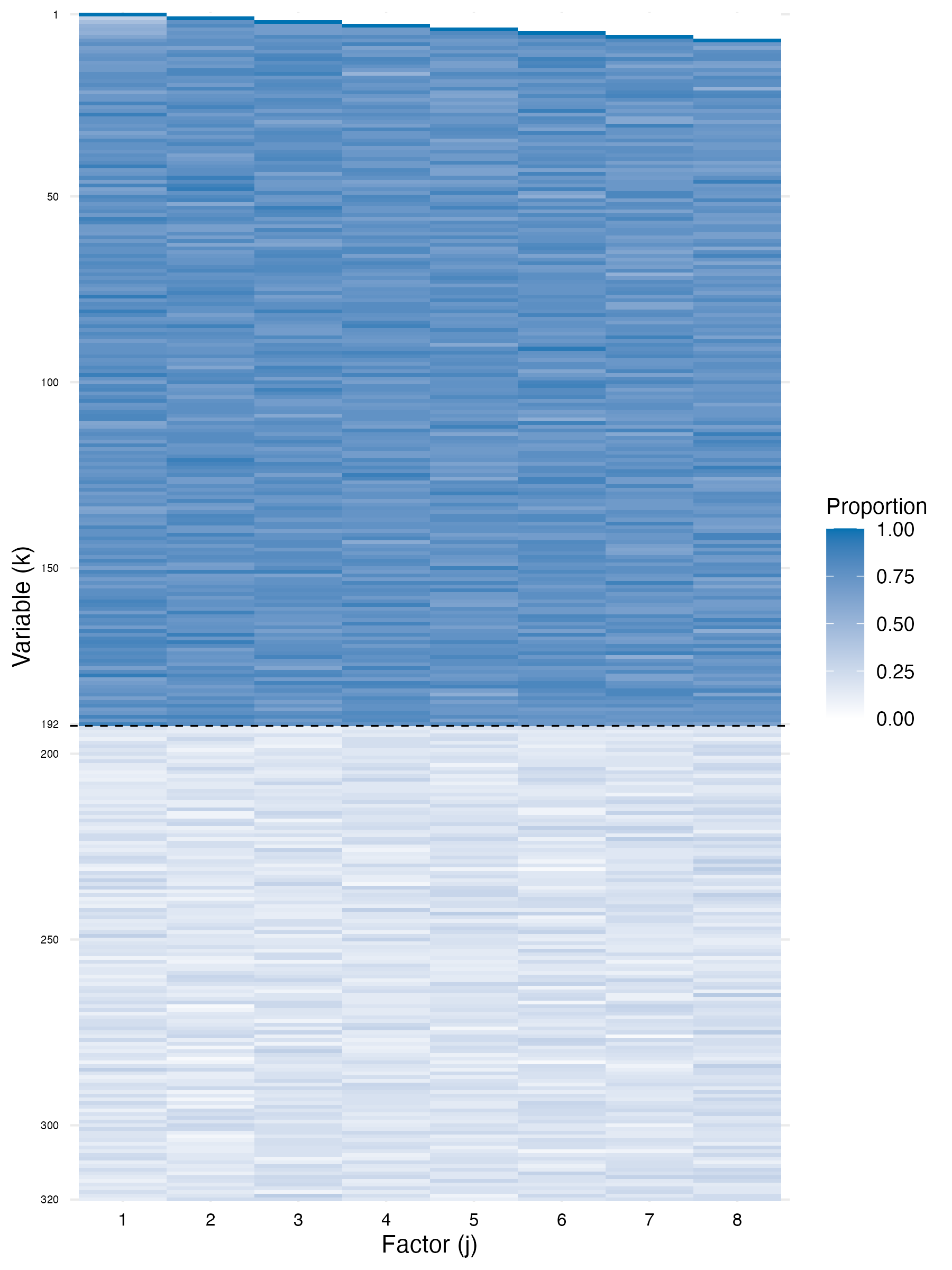}
		\caption{Sparse PLT, 40\% noisy variables (setting 8).}
	\end{subfigure}\hfill
	\begin{subfigure}[b]{0.42\linewidth}
		\includegraphics[width=\linewidth]{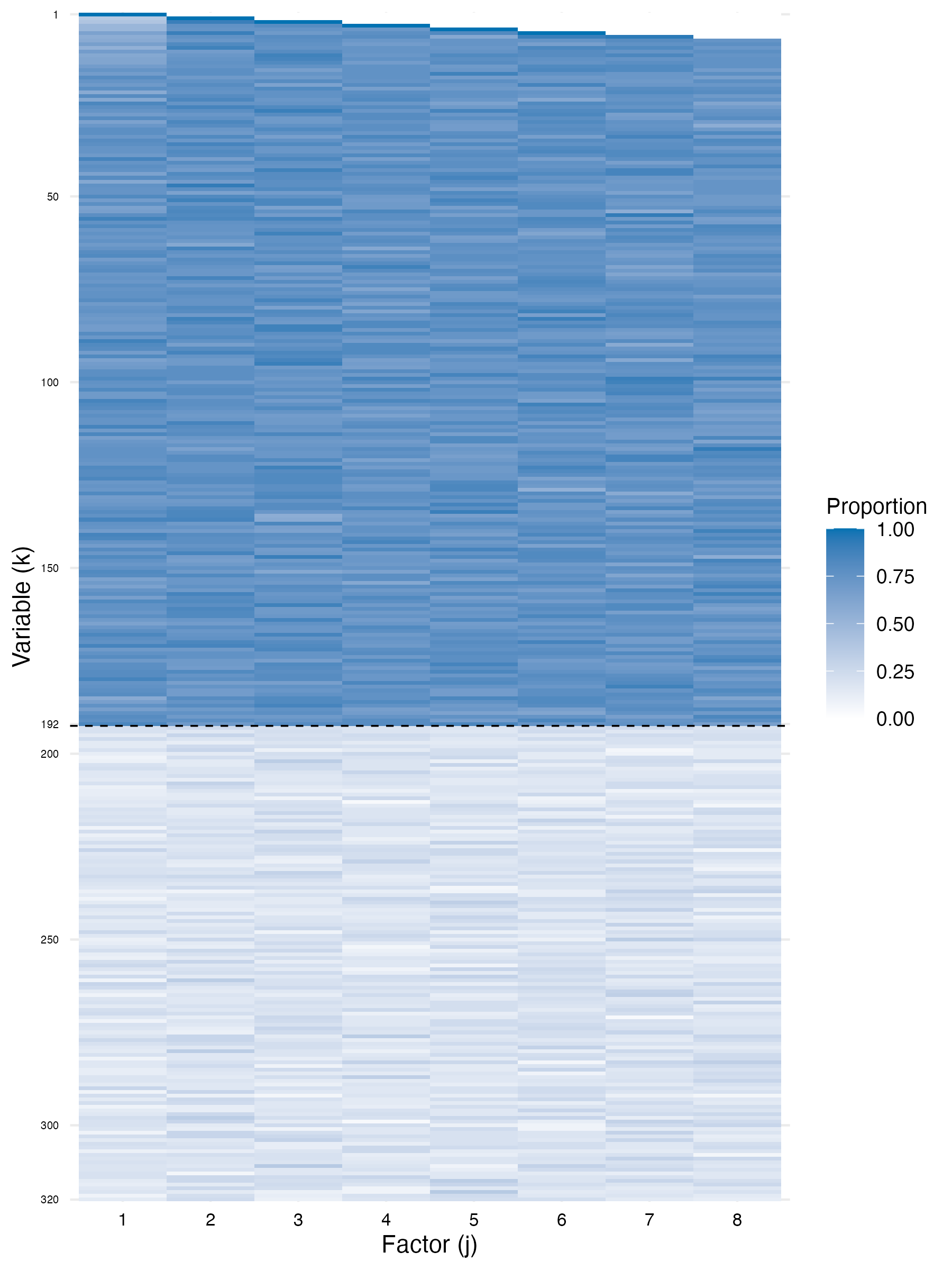}
		\caption{Sparse UGLT, 40\% noisy variables (setting 8).}
	\end{subfigure}
	
	\caption{Replicate-averaged binary loading indicator $\bar{\delta}$ for
		$N=150$ and $v=320$. Each cell represents the proportion of the 50
		independently generated datasets for which the corresponding loading is
		estimated to be nonzero. When noisy variables are present, the last 40\%
		of rows are zero in the true loading matrix, with the boundary at $k=192$. The dashed line marks the boundary between relevant and noisy variables.}
	\label{fig:app_delta_N150_V320}
\end{figure}

\end{document}